\documentclass[12pt]{article}

\usepackage[a4paper,margin=0.9in]{geometry}
\usepackage[authoryear,round]{natbib}
\usepackage{amsmath,amssymb,amsbsy,amsfonts,amsthm,mathtools,mathrsfs}
\usepackage[T1]{fontenc}
\usepackage[utf8]{inputenc}
\usepackage{microtype}
\usepackage{graphicx}
\usepackage{booktabs,multirow,array,calc}
\usepackage{caption}
\usepackage{subcaption}
\usepackage{algorithm}
\usepackage{algorithmic}
\usepackage{adjustbox}
\usepackage[hidelinks]{hyperref}
\usepackage{xurl}

\hypersetup{
  pdftitle={Minimax-Optimal Estimation and Online Inference for Varying-Coefficient Quantile Regression},
  pdfauthor={Haojie Dong; Xiaoqian Zheng; Xinyuan Song; Xinghui Wang},
  pdfkeywords={quantile regression; online learning; stochastic subgradient descent; multiplier bootstrap; minimax optimality}
}

\allowdisplaybreaks

\ifPDFTeX
\DeclareUnicodeCharacter{2011}{-}
\DeclareUnicodeCharacter{2013}{--}
\DeclareUnicodeCharacter{2014}{---}
\DeclareUnicodeCharacter{2018}{`}
\DeclareUnicodeCharacter{2019}{'}
\DeclareUnicodeCharacter{201C}{``}
\DeclareUnicodeCharacter{201D}{''}
\fi

\newtheorem{theorem}{Theorem}
\newtheorem{lemma}[theorem]{Lemma}
\newtheorem{corollary}[theorem]{Corollary}

\newtheorem{assumption}{Assumption}
\theoremstyle{definition}

\theoremstyle{remark}
\newtheorem{remark}{Remark}

\title{Minimax-Optimal Estimation and Online Inference for Varying-Coefficient Quantile Regression}

\author{
Haojie Dong\textsuperscript{1},
Xiaoqian Zheng\textsuperscript{1},
Xinyuan Song\textsuperscript{2}, and
Xinghui Wang\textsuperscript{1}\thanks{Corresponding author. Email: \texttt{wangxinghui@ahu.edu.cn}.}\\[2ex]
\smallskip
\textsuperscript{1}School of Big Data and Statistics, Anhui University\\
\textsuperscript{2}Department of Statistics and Data Science, The Chinese University\\
 of Hong Kong
}

\date{}

\begin{document}

\maketitle

\begin{abstract}
Nonparametric quantile regression has attracted considerable interest and faces new challenges, including the increasing availability of data in a streaming manner. In this paper, we develop a one-pass projected stochastic subgradient descent method for varying-coefficient quantile regression models. The method uses a truncated orthonormal basis expansion to approximate coefficient functions, with the truncation dimension allowed to grow with the sample size. The basis coefficients are updated by stochastic approximation and then projected onto a constraint set to stabilize the online procedure. The method uses only the newly arrived data and the current estimate, and stores neither historical observations nor summary statistics. We establish non-asymptotic bounds on the $L_2$ estimation error and cumulative regret, together with matching minimax lower bounds. We further establish pointwise asymptotic normality of the estimator and a uniform Gaussian approximation to the estimator process. Moreover, we propose an online uncertainty quantification method based on the multiplier bootstrap. We also prove the bootstrap consistency, thereby establishing the asymptotic validity of the proposed online pointwise and simultaneous inference procedures. Simulation studies and a real-data application demonstrate the finite-sample performance and utility of the method.
\end{abstract}


\linespread{1.5}\selectfont

\section{Introduction}

Quantile regression (QR) (\cite{koenker1978regression}) characterizes the entire conditional distribution of an outcome and reveals dependence between the outcome and features that conditional mean methods fail to capture. %Moreover, QR imposes no distributional assumptions on the random error, making it broadly applicable and particularly suited to skewed or heterogeneous data. 
Traditional QR research mainly addresses static-data settings (commonly referred to as offline or batch methods; for details, see \cite{koenker2005quantile}, \cite{kim2007varying}, \cite{li2007kernel}, and \cite{HQR2017}), where the complete dataset is available before analysis and must be retained for model fitting.

With the rapid advancement of data collection technologies, data are increasingly collected as streams rather than in batches. This poses severe challenges to offline QR methods. In addition, popular distributed QR methods (e.g., \cite{volgushev2019distributed} and \cite{pan2022distributed}) typically require that the number or size of partitioned blocks grow suitably and that all data remain accessible, rendering them unsuitable for data streams. These limitations motivate online learning methods, which process observations sequentially and update promptly as new data arrive, avoiding repeated fitting and reliance on the full dataset while reducing storage and computational cost. In this paper, we consider the problem of online learning for nonparametric QR under the following varying-coefficient QR model:
\begin{equation}
Q_\tau(Y\mid X,\mathbf{Z}) = \mathbf{Z}^\top \boldsymbol{\beta}_{\tau}^*(X) = \beta_{0,\tau}^*(X) + \sum_{k=1}^p Z_{k} \beta_{k,\tau}^*(X),
\label{model}
\end{equation}
where $Y$ is the response, $X\in[0,1]$ is a random-design variable, $\mathbf{Z}=(Z_0, Z_1,\ldots, Z_p)^{\top}\in\mathbb{R}^{p+1}$ is the covariate vector with $Z_0\equiv1$, and $\boldsymbol{\beta}_{\tau}^*(\cdot)=\left(\beta_{0,\tau}^*(\cdot),\ldots,\beta_{p,\tau}^*(\cdot)\right)^{\top}$ is the unknown true coefficient function vector at a fixed quantile level $\tau\in(0,1)$. The corresponding check loss is defined as $\rho_\tau(u)=u\left(\tau- I(u<0)\right)$, where $I(\cdot)$ is the indicator function.

Much of the existing online QR literature focuses on linear QR models. The main challenge is that the check loss is nonsmooth, and the empirical QR problem usually has no closed-form minimizer. To enable efficient online updating, a common strategy is to approximate the check loss with a smooth surrogate. For example, \cite{horowitz1998bootstrap} replaces the indicator function with a kernel distribution function. Although this method provides smoothness, it generally does not preserve convexity and may complicate optimization, as discussed by \cite{he2023smoothed}. To avoid directly solving this nonconvex objective, \cite{chen2019quantile} construct a linear QR estimator from the first-order condition of the smoothed QR objective under memory constraints. \cite{sun2023online} augment Horowitz-type smoothing with a correction term to obtain a convex loss for online linear QR estimation. Another approach, proposed by \cite{fernandes2021smoothing}, convolves the check loss with a nonnegative kernel, yielding a globally convex and twice continuously differentiable smoothed loss. This approach has been widely used in online smoothed QR. Examples include the renewable linear QR estimators of \cite{jiang2022renewable} and \cite{wang2025real}, and the online estimation and debiased inference of \cite{xie2025statistical} for high-dimensional linear QR. In addition, \cite{chen2026online} uses an adaptive smoothing bandwidth in convolution-type smoothing that enables online simultaneous inference across coordinates and quantile levels, including a local-constant conditional extension. However, these online smoothed QR methods approximate the exact check loss with a smoothed surrogate, so the resulting estimator targets a smoothed approximation rather than the exact conditional quantile. This introduces an inherent smoothing bias, which is asymptotically negligible only when the additional smoothing parameters are chosen to decay at an appropriate rate.

Beyond smoothing, online linear QR methods adopt alternative constructions. For example, \cite{wang2022renewable} derives a weighted least-squares update from a Gaussian approximate likelihood based on the asymptotic normality of local QR estimators, while \cite{fan2025sequential} derives sequential least-squares updates from the asymmetric Laplace scale-mixture representation of Bayesian linear QR. \cite{chen2024renewable} fit linear QR models batch by batch and recursively combine the local fits via a quadratic summary of historical information. These approaches, however, retain summary statistics across batches at additional storage cost. This cost is much lower than storing raw data, yet may still be undesirable in fully streaming environments where one-pass and minimal memory are preferred.

Motivated by these considerations, we turn to stochastic approximation methods, which offer a compelling alternative. Stochastic subgradient descent (SsGD) naturally extends stochastic gradient descent (SGD, \cite{robbins1951stochastic}) to nonsmooth convex optimization, and thus provides a highly scalable optimization method. Regarding the stochastic (sub)gradient-based online learning, we refer readers to \cite{duchi2011adaptive}, \cite{dieuleveut2016nonparametric} and \cite{zhang2022sieve}. SsGD directly works with the nonsmooth check loss, thereby preserving the exact quantile interpretation and requiring only one-pass over the data, making it naturally suited to streaming data. Recently, \cite{shen2025online} studied online linear QR using SsGD, achieving near-optimal regret and estimation error bounds. \cite{zhan2026online} investigated online additive QR based on SsGD and established an optimal estimation error rate. However, neither work proposes valid online inference procedures.

For online statistical inference based on stochastic approximation methods, \cite{fang2018online} proposed a multiplier bootstrap for SGD estimators in a general parametric M-estimation framework. Recently, \cite{xie2026scalable} extended the approach of \cite{fang2018online} to functional SGD and studied online pointwise inference for functional linear models; similarly, \cite{liu2026scalable} developed an online simultaneous inference procedure for nonparametric models. However, both works focus on least squares regression. Although their methodologies enjoy many appealing theoretical properties, they cannot be directly extended to nonparametric QR models, such as varying-coefficient QR models.

In this paper, we develop an online projected SsGD (On-PSsGD) method for estimation and inference in the varying-coefficient QR model \eqref{model}. The online estimation procedure adopts a truncated orthonormal basis expansion for each coefficient function. Since the target coefficient functions are infinite-dimensional, any fixed finite-dimensional basis incurs a nonnegligible approximation bias; we therefore let the truncation dimension grow with the sample size to balance approximation bias against stochastic error. When the truncation dimension increases, the algorithm pads the current coefficient vector with zeros and then performs an SsGD update. The resulting core difficulty is that the newly activated basis coefficients have no accumulated information; if their SsGD updates are left uncontrolled, the basis coefficient vector may be inflated, potentially destabilizing the online recursion. To address this, we project each SsGD iterate onto a fixed $\ell_1$ constraint set, thereby bounding the total basis coefficient magnitude and preventing unbounded growth; this yields the On-PSsGD estimator. For the online inference procedure, we further develop an uncertainty quantification method for the On-PSsGD estimator based on the multiplier bootstrap. As new data arrive, for each bootstrap replicate we multiply the stochastic subgradient by an independent random multiplier and update the perturbed SsGD in parallel along the same recursion paths as the On-PSsGD estimator. The resulting bootstrap deviations approximate the sampling distribution of the bias-corrected error process and yield pointwise confidence intervals (PCIs) and simultaneous confidence bands (SCBs) for the coefficient functions. The proposed online procedure operates in a strictly one-pass manner and retains neither historical observations nor summary statistics.

For the proposed online method, we establish the minimax optimality of estimation and the asymptotic validity of pointwise and simultaneous inference, which is novel for online nonparametric QR. We summarize our main contributions as follows.
\begin{itemize}
  \item \textbf{Estimation error and cumulative regret.} For general polynomial truncation dimensions, we derive non-asymptotic upper bounds for the $L_2$ estimation error and cumulative regret, both with explicit stochastic and approximation error components. We also establish matching information-theoretic lower bounds, thereby showing that the proposed online estimation procedure attains the nonparametric minimax optimal rates for both the $L_2$ estimation error and cumulative regret.
  \item \textbf{Distributional convergence.} To conduct the asymptotic analysis, we construct a function-valued linearization of the On-PSsGD recursion. Its deterministic component determines the bias, while its stochastic component captures the leading covariance structure of the estimation error process. This linearization yields a functional Bahadur-type representation, uniformly approximating the bias-corrected error process by the linearized score process up to a remainder negligible in the supremum norm. We further establish pointwise asymptotic normality of the bias-corrected error sequence and the uniform Gaussian approximation to the bias-corrected error process.
  \item \textbf{Uncertainty quantification.} For the multiplier bootstrap procedure, we establish conditional consistency by showing that the conditional distribution functions of the pointwise bootstrap deviation and the supremum norm bootstrap statistic converge uniformly in probability to those of the bias-corrected error sequence and the supremum of the bias-corrected error process, respectively. Under the undersmoothing condition, the resulting online PCIs and SCBs attain the nominal asymptotic coverage level.
\end{itemize}

The remainder of this paper is organized as follows. Section \ref{S2} introduces the online estimation method. Section \ref{S3} develops the online inference procedure. Section \ref{S4} establishes the theoretical results. Section \ref{S5} reports simulation studies to evaluate the finite-sample performance of the proposed methods. Section \ref{S6} presents an application to Seoul bike-sharing demand data, and Section \ref{S7} concludes the paper. Additional numerical results and all technical proofs are provided in the supplementary material.

\section{Online Estimation via Projected SsGD}\label{S2}
Throughout this paper, we consider the varying-coefficient QR model \eqref{model} at a fixed quantile level $\tau\in(0,1)$, so we omit $\tau$ in some subsequent notation.

\subsection{\texorpdfstring{$L_2$}{L2} Orthogonal Basis, Sobolev Space, and
\texorpdfstring{$\ell_1$}{L1} Constraint Set}

We first introduce the function spaces and the orthogonal basis used throughout the paper. Let $L_2=L_2[0,1]$ denote the space of square-integrable functions on $[0,1]$ with respect to the Lebesgue measure, equipped with the inner product $\langle f,g\rangle_{L_2}=\int_0^1 f(x)g(x) dx$ and the induced norm $\|\cdot\|_{L_2}$. For function vertor $\boldsymbol{h}:=(h_0,\ldots,h_p)^{\top}$, denote $\|\boldsymbol{h}\|_{L_2}^2=\sum_{k=0}^{p}\|h_k\|_{L_2}^2$. Define the supremum norm $\|f\|_\infty=\sup_{x\in[0,1]}|f(x)|$ with $\|\boldsymbol{h}\|_{\infty}=\max_{0\leq k\leq p}\|h_k\|_{\infty}$. For $q\in\{1,2\}$, let $\ell_q$ denote the space of $\mathbb{R}$-valued sequences $\boldsymbol{v}=(\boldsymbol{v}_m)_{m=1}^{\infty}$ satisfying $\|\boldsymbol{v}\|_q<\infty$, where $\|\boldsymbol{v}\|_1=\sum_{m=1}^{\infty}|v_{m}|$ and $\|\boldsymbol{v}\|_2=\left(\sum_{m=1}^{\infty}v_{m}^2\right)^{1/2}.$ Let $\{\varphi_m\}_{m=1}^\infty$ be a complete orthonormal basis of $L_2$, such that $\langle\varphi_j,\varphi_m\rangle_{L_2}=\delta_{jm}$, where $\delta_{jm}$ is the Kronecker delta (i.e., $\delta_{jm}=1$ if $j=m$, and $0$ otherwise). A standard example is the trigonometric basis ($\varphi_1(x)=1$, $\varphi_{2 m}(x)=\sqrt{2}\sin(2\pi m x)$, $\varphi_{2 m+1}(x)=\sqrt{2}\cos(2\pi m x)$ for $m \geq 1$). By the completeness of orthonormal basis, any function $f\in L_2$ admits the unique expansion $f=\sum_{m=1}^\infty f_m\varphi_m$, where the basis coefficients are given by $f_m=\langle f,\varphi_m\rangle_{L_2}$.

For a smoothness parameter $s>1/2$, we define the Sobolev space 
$$
\mathcal{W}_s=\left\{f\in L_2:\sum_{m=1}^\infty m^{2s}f_m^2<\infty\right\}.
$$ 
The associated inner product is $\langle f,g\rangle_{\mathcal{W}_s}=\sum_{m=1}^\infty m^{2s}f_m g_m$, where $f_m=\langle f,\varphi_m\rangle_{L_2}$ and $g_m=\langle g,\varphi_m\rangle_{L_2}$. This inner product induces the norm $\|\cdot\|_{\mathcal{W}_s}$. Next, we define the product Sobolev space $\mathcal{W}_s^{p+1}=\left\{\boldsymbol{\beta}=(\beta_0,\ldots, \beta_p)^{\top}: \beta_k\in\mathcal{W}_s \text{ for } k=0,\ldots,p \right\}$, equipped with the inner product $\langle\boldsymbol{\beta},\boldsymbol{\eta}\rangle_{\mathcal{W}_s^{p+1}} =\sum_{k=0}^{p}\langle \beta_k, \eta_k\rangle_{\mathcal{W}_s}$ for any function vectors $\boldsymbol{\beta},\boldsymbol{\eta}\in\mathcal{W}_s^{p+1}$, and this inner product induces the norm $\|\cdot\|_{\mathcal{W}_s^{p+1}}$. Suppose that the true coefficient function vector satisfies $\boldsymbol{\beta}^*\in\mathcal{W}_s^{p+1}$. Since $s>1/2$, there exists a finite $\ell_1$ constraint radius $R>0$ such that
\begin{align*}
\sum_{k=0}^{p}\sum_{m=1}^{\infty} |\langle\beta_k^*,\varphi_m\rangle_{L_2}| %&\leq \sum_{k=0}^{p} \left(\sum_{m=1}^{\infty}m^{2s} \langle\beta_k^*,\varphi_m\rangle_{L_2}^2\right)^{1/2} \left(\sum_{m=1}^{\infty}m^{-2s}\right)^{1/2}\\
&\leq \sqrt{p+1}\left\|\boldsymbol{\beta}^*\right\|_{\mathcal{W}_s^{p+1}} \left(\sum_{m=1}^{\infty}m^{-2s}\right)^{1/2}= C_{p,s}\left\|\boldsymbol{\beta}^*\right\|_{\mathcal{W}_s^{p+1}}\leq R. 
\end{align*}
Moreover, any function vector $\boldsymbol{\beta}\in\mathcal{W}_s^{p+1}$ admits the orthonormal basis expansion $\boldsymbol{\beta}(x)=\sum_{m=1}^{\infty}\boldsymbol{\theta}_m\varphi_m(x)$ with $\boldsymbol{\theta}_m=(\theta_{0,m},\ldots,\theta_{p,m})^{\top}\in\mathbb{R}^{p+1},$ where $\theta_{k,m}=\langle \beta_k,\varphi_m\rangle_{L_2}$. Let
$$
\ell_1^{p+1}=\left\{(\boldsymbol{\theta}_m)_{m\geq1}: \boldsymbol{\theta}_m\in\mathbb{R}^{p+1}, \sum_{m=1}^{\infty}\|\boldsymbol{\theta}_m\|_1<\infty\right\}.
$$
Accordingly, we define the $\ell_1$ constraint set for any $\boldsymbol{\beta}\in\mathcal{W}_s^{p+1}$ as 
$$
\mathcal{B}_{\ell_1}(R) = \left\{ \boldsymbol{\beta}\in\mathcal{W}_s^{p+1}: (\boldsymbol{\theta}_m)_{m=1}^{\infty}\in\ell_1^{p+1}, \sum_{m=1}^{\infty}\|\boldsymbol{\theta}_m\|_1\leq R \right\}.
$$

For any $M\geq 1$, define the truncation basis space $\mathcal{A}_M^{p+1}=\left(\operatorname{span}\{\varphi_1,\ldots,\varphi_M\}\right)^{p+1}$ equipped with the componentwise $L_2$ inner product. For each vector $\boldsymbol{\theta}=(\boldsymbol{\theta}_1^{\top},\ldots,\boldsymbol{\theta}_M^{\top})^{\top}\in\mathbb{R}^{(p+1)M}$, let $\boldsymbol{\beta}_{\boldsymbol{\theta}}(\cdot)=\sum_{m=1}^M\boldsymbol{\theta}_m\varphi_m(\cdot)\in\mathcal{A}_M^{p+1}$ be the corresponding unique basis representation function vector. Define the $\ell_1$ ball with radius $R$ for the basis coefficient vector
\begin{equation}\label{def-B-ball}
\mathcal{B}_{\ell_1,M}(R) = \left\{ \boldsymbol{\theta}\in\mathbb{R}^{(p+1)M}: \|\boldsymbol{\theta}\|_1:= \sum_{k=0}^{p}\sum_{m=1}^{M}|\theta_{k,m}| \leq R \right\}.
\end{equation}
For any $\boldsymbol{\theta}\in\mathbb{R}^{(p+1)M}$, let $\mathcal{P}_{\mathcal{B},M}(\boldsymbol{\theta})$ denote its Euclidean projection onto $\mathcal{B}_{\ell_1,M}(R)$:
\begin{equation*}
\mathcal{P}_{\mathcal{B},M}(\boldsymbol{\theta}) = \operatorname*{arg min}_{\boldsymbol{\zeta}\in\mathcal{B}_{\ell_1,M}(R)} \left\|\boldsymbol{\zeta}-\boldsymbol{\theta}\right\|_2^2.
\end{equation*}

The proposed online estimation procedure retains the first $M$ basis functions to approximate $\boldsymbol{\beta}^*$ and projects each basis coefficient vector onto the $\ell_1$ ball $\mathcal{B}_{\ell_1, M}(R)$ with radius $R$. This constraint set provides a uniform supremum norm envelope and stabilizes the online recursion by controlling the newly activated basis coefficients as $M$ increases. The truncation dimension $M$ controls the approximation error for $\boldsymbol{\beta}^*$.

\subsection{Subgradient in the Approximation Space}

In this subsection, we derive the subgradient in the approximation space, which then leads to the On-PSsGD estimator. Define $\mathbf{v}_{m}(X,\mathbf{Z})=\mathbf{Z}\varphi_m(X)\in\mathbb{R}^{p+1}$ and $\mathbf{V}_M(X,\mathbf{Z})=(\mathbf{v}_{1}^{\top},\ldots,\mathbf{v}_{M}^{\top})^{\top}\in\mathbb{R}^{(p+1)M}$. Using the basis representation, we identify $\mathcal{A}_M^{p+1}$ with $\mathbb{R}^{(p+1)M}$ and define the expected check loss objective $\mathcal{E}_M:\mathbb{R}^{(p+1)M}\to\mathbb{R}$ by
$$
\mathcal{E}_M(\boldsymbol{\theta})=\mathbb{E}\left[\rho_\tau\left(Y-\mathbf{Z}^{\top}\boldsymbol{\beta}_{\boldsymbol{\theta}}(X)\right)\right]=\mathbb{E}\left[\rho_\tau\left(Y-\mathbf{V}^{\top}_M(X,\mathbf{Z})\boldsymbol{\theta}\right)\right].
$$
Let $\partial\mathcal{E}_M(\boldsymbol{\theta})\subseteq\mathbb{R}^{(p+1)M}$ denote the set of subgradients of $\mathcal{E}_M(\cdot)$ at $\boldsymbol{\theta}$. Without loss of generality, we fix the right-continuous subgradient selection $\psi_\tau(u)=\tau-I(u<0)\in\partial\rho_\tau(u)$. By the subgradient inequality, for any $u, v \in \mathbb{R}$, we have $\rho_\tau(v)-\rho_\tau(u) \geq \psi_\tau(u)(v-u)$. For notational simplicity, write $\mathbf{V}_M=\mathbf{V}_{M}(X,\mathbf{Z})$. For any vectors $\boldsymbol{\theta},\boldsymbol{\zeta}\in\mathbb{R}^{(p+1)M}$, let $u=Y-\mathbf{V}^{\top}_M\boldsymbol{\theta}$ and $v=Y-\mathbf{V}^{\top}_M\boldsymbol{\zeta}$. Then, we can obtain
\begin{equation}
\rho_\tau\left(Y-\mathbf{V}^{\top}_M \boldsymbol{\zeta}\right) - \rho_\tau\left(Y-\mathbf{V}^{\top}_M \boldsymbol{\theta}\right) \geq -\psi_\tau\left(Y-\mathbf{V}^{\top}_M \boldsymbol{\theta}\right) \mathbf{V}^{\top}_M (\boldsymbol{\zeta}-\boldsymbol{\theta}).
\label{subgineq1}
\end{equation}
By the basis representation, for any $\boldsymbol{\beta}_{\boldsymbol{\theta}},\boldsymbol{\beta}_{\boldsymbol{\zeta}}\in\mathcal{A}_M^{p+1}$, we have $\mathbf{V}^{\top}_M(\boldsymbol{\zeta}-\boldsymbol{\theta}) = \mathbf{Z}^{\top}\left(\boldsymbol{\beta}_{\boldsymbol{\zeta}}-\boldsymbol{\beta}_{\boldsymbol{\theta}}\right)(X)$. Then from \eqref{subgineq1}, we obtain
\begin{equation}
\rho_\tau\left(Y-\mathbf{V}^{\top}_M\boldsymbol{\zeta}\right) - \rho_\tau\left(Y-\mathbf{V}^{\top}_M\boldsymbol{\theta}\right) \geq \left\langle \boldsymbol{\zeta}-\boldsymbol{\theta}, -\psi_\tau\left(Y-\mathbf{V}^{\top}_M\boldsymbol{\theta}\right)\mathbf{V}_M \right\rangle.
\label{subgineq3}
\end{equation}
Taking the expectation of \eqref{subgineq3}, we obtain
\begin{align}
\mathcal{E}_M(\boldsymbol{\zeta})-\mathcal{E}_M(\boldsymbol{\theta}) %&\geq \mathbb{E}\left[ \left\langle \boldsymbol{\zeta}-\boldsymbol{\theta}, -\psi_\tau\left(Y-\mathbf{V}^{\top}_M\boldsymbol{\theta}\right)\mathbf{V}_M \right\rangle \right]\notag\\
\geq \left\langle \boldsymbol{\zeta}-\boldsymbol{\theta}, -\mathbb{E}\left[ \psi_\tau\left(Y-\mathbf{V}^{\top}_M\boldsymbol{\theta}\right) \mathbf{V}_M \right] \right\rangle.
\label{subgineq4}
\end{align}
The expectation is well defined since $\psi_\tau$ is bounded, together with Assumptions \ref{A2} and \ref{A4}. Consequently, from \eqref{subgineq4}, a subgradient of $\mathcal{E}_M$ at $\boldsymbol{\theta}$ is $\mathbf{g}(\boldsymbol{\theta}) = -\mathbb{E}\left[ \psi_\tau\left(Y-\mathbf{V}^{\top}_M\boldsymbol{\theta}\right) \mathbf{V}_M\right]$ with $\mathbf{g}(\boldsymbol{\theta})\in\partial\mathcal{E}_M(\boldsymbol{\theta})$. In stochastic approximation, the SsGD algorithm replaces the population subgradient with an unbiased estimator constructed from one observation $(Y_i, X_i, \mathbf{Z}_i)$. Accordingly, let $\{M_i\}_{i=1,2,\ldots}$ be a nondecreasing sequence of truncation dimensions such that $M_i\to\infty$ as $i\to\infty$. The resulting stochastic subgradient is
\begin{equation}
\mathbf{g}_i(\boldsymbol{\theta}) = - \psi_\tau\left(Y_i-\mathbf{V}^{\top}_{M_i}(X_i,\mathbf{Z}_i)\boldsymbol{\theta}\right) \mathbf{V}_{M_i}(X_i,\mathbf{Z}_i),
\label{fsubg}
\end{equation}
which is used in the iterative update rule for online estimation.

\subsection{On-PSsGD Estimator}

Let $\{(Y_i, X_i, \mathbf{Z}_i)\}_{i=1,2,\ldots}$ be streaming data observed sequentially and independently drawn from model \eqref{model}. Upon receiving the $i$-th observation, the instantaneous check loss at a basis coefficient vector $\boldsymbol{\theta}\in\mathbb{R}^{(p+1)M_i}$ is $\rho_\tau\left(Y_i-\mathbf{V}_{M_i}^{\top}(X_i,\mathbf{Z}_i)\boldsymbol{\theta}\right)$. Since the truncation dimension may increase between successive updates, we need to embed the current estimate into the larger space. We adopt the zero initialization $\widehat{\boldsymbol{\theta}}_0=\mathbf{0}\in\mathbb{R}^{(p+1)M_1}$. Let $\iota_{i-1,i}:\mathbb{R}^{(p+1)M_{i-1}}\to\mathbb{R}^{(p+1)M_i}$ denote the zero-padding map defined, for $k=0,\ldots,p$ and $m=1,\ldots,M_i$, by
\begin{equation*}
\left[\iota_{i-1,i}(\boldsymbol{\theta})\right]_{k,m} =
\begin{cases}
\theta_{k,m}, & 1\leq m\leq M_{i-1},\\
0, & M_{i-1}<m\leq M_i.
\end{cases}
\end{equation*}
According to \eqref{fsubg}, we construct $\mathbf{g}_i(\iota_{i-1, i}(\widehat{\boldsymbol{\theta}}_{i-1}))$ as an unbiased stochastic estimator of a subgradient of the population objective $\mathcal{E}_{M_i}(\cdot)$ at the current estimate $\widehat{\boldsymbol{\theta}}_{i-1}\in\mathbb{R}^{(p+1)M_{i-1}}$. Then, SsGD updates the estimate along the negative gradient direction:
\begin{equation}
\widetilde{\boldsymbol{\theta}}_i =\iota_{i-1,i}(\widehat{\boldsymbol{\theta}}_{i-1}) -\gamma_i\mathbf{g}_i\left(\iota_{i-1,i}(\widehat{\boldsymbol{\theta}}_{i-1})\right),
\label{unprojected}
\end{equation}
where $\{\gamma_i\}_{i=1,2,\ldots}$ is a sequence of positive step sizes, also referred to as learning rates. 

The update in \eqref{unprojected} is a stochastic subgradient step with respect to the Euclidean inner product on the basis coefficient space. Under Assumption \ref{A2}, the corresponding basis representation satisfies $\left\|\boldsymbol{\beta}_{\widetilde{\boldsymbol{\theta}}_i}\right\|_\infty \leq c_\varphi\|\widetilde{\boldsymbol{\theta}}_i\|_1$. As the truncation dimension $M_i$ increases, it can produce basis coefficient vectors whose total magnitude grows rapidly; consequently, $\|\widetilde{\boldsymbol{\theta}}_i\|_1$ may diverge, especially since newly activated basis coefficients have not accumulated information from historical observations. To control this source of instability, we project the unconstrained update onto the $\ell_1$ constraint set $\mathcal{B}_{\ell_1, M_i}(R)$. Accordingly, we define the On-PSsGD recursion to estimate the basis coefficient vector as
\begin{equation*}
\widehat{\boldsymbol{\theta}}_i = \mathcal{P}_{\mathcal{B},M_i}(\widetilde{\boldsymbol{\theta}}_i) = \mathcal{P}_{\mathcal{B},M_i}\left( \iota_{i-1,i}(\widehat{\boldsymbol{\theta}}_{i-1}) -\gamma_i\mathbf{g}_i\left(\iota_{i-1,i}(\widehat{\boldsymbol{\theta}}_{i-1})\right) \right),
\end{equation*}
where $\widehat{\boldsymbol{\theta}}_{i}^{\top}=(\widehat{\boldsymbol{\theta}}_{i,1}^{\top},\ldots,\widehat{\boldsymbol{\theta}}_{i,M_i}^{\top})\in\mathbb{R}^{(p+1)M_i}$ with $\widehat{\boldsymbol{\theta}}_{i,m}=(\widehat{\theta}_{i,0,m},\ldots,\widehat{\theta}_{i,p,m})^{\top}\in\mathbb{R}^{p+1}$. The corresponding projected basis representation therefore satisfies $\left\|\boldsymbol{\beta}_{\widehat{\boldsymbol{\theta}}_i}\right\|_\infty\leq c_\varphi\|\widehat{\boldsymbol{\theta}}_i\|_1 \leq c_\varphi R$. Further, the On-PSsGD estimator of the coefficient function is given by
\begin{equation}
\widehat{\boldsymbol{\beta}}_i(x)=\boldsymbol{\beta}_{\widehat{\boldsymbol{\theta}}_i}(x)=\left(\widehat{\beta}_{i,0}(x),\ldots,\widehat{\beta}_{i,p}(x)\right)^{\top} \quad \text{with} \quad \widehat{\beta}_{i,k}(x)=\sum_{m=1}^{M_i}\widehat{\theta}_{i,k,m}\varphi_m(x).\label{festi}
\end{equation}
The On-PSsGD estimation algorithm is summarized in Algorithm \ref{alg1}.

\begin{algorithm}[!t]
\caption{On-PSsGD Estimation for Varying-Coefficient QR}
\label{alg1}
\begin{algorithmic}
\REQUIRE Quantile level $\tau$; smoothness $s$; radius $R$; step-sizes $\{\gamma_i\}_{i=1}^n$; truncation dimensions $\{M_i\}_{i=1}^n$; orthonormal basis $\{\varphi_m\}_{m=1}^{M_n}$; zero initialization $\widehat{\boldsymbol{\theta}}_0\in\mathbb{R}^{(p+1)M_1}$.
\ENSURE On-PSsGD estimator $\widehat{\boldsymbol{\beta}}_n$.
\FOR{$i=1,\ldots,n$}
\STATE Receive $(Y_i,X_i,\mathbf{Z}_i)$;
\STATE Compute $\mathbf{g}_i(\iota_{i-1,i}(\widehat{\boldsymbol{\theta}}_{i-1})) =-\psi_\tau\left(Y_i-\mathbf{V}_{M_i}^{\top}(X_i,\mathbf{Z}_i) \iota_{i-1,i}(\widehat{\boldsymbol{\theta}}_{i-1})\right) \mathbf{V}_{M_i}(X_i,\mathbf{Z}_i)$;
\STATE Update $\widehat{\boldsymbol{\theta}}_i=\mathcal{P}_{\mathcal{B},M_i}(\iota_{i-1,i}(\widehat{\boldsymbol{\theta}}_{i-1}) -\gamma_i\mathbf{g}_i(\iota_{i-1,i}(\widehat{\boldsymbol{\theta}}_{i-1})))$;
\ENDFOR
\RETURN $\widehat{\boldsymbol{\beta}}_{n}(x)= \sum_{m=1}^{M_n} \widehat{\boldsymbol{\theta}}_{n,m}\varphi_m(x)$.
\end{algorithmic}
\end{algorithm}

\begin{remark}[Computational complexity]
Since $\{M_i\}$ is nondecreasing, the basis coefficient dimension at each update of Algorithm \ref{alg1} is at most $(p+1)M_n$. Therefore, the subgradient update costs $O\left((p+1)M_n\right)$. The $\ell_1$ projection can be implemented by sorting the absolute values of the $(p+1)M_n$ basis coefficients, which costs $O\left((p+1)M_n\log((p+1)M_n)\right)$. Consequently, the worst-case time complexity is $O\left(n(p+1)M_n\log \left((p+1)M_n\right)\right)$, and space complexity is $O\left((p+1)M_n\right)$. For comparison, consider an offline fit with sample size $n$, which constructs an $n\times(p+1)M_n$ design matrix and performs a single linear-programming fit. Constructing and storing the design matrix require a cost of $O\left(n(p+1)M_n\right)$ in time and space, respectively. The exact runtime of the linear program depends on the solver, while the time and space complexities are typically $O(n^2(p+1)M_n)$ and $O(n(p+1)M_n)$, respectively.
\end{remark}

\section{Online Inference via Multiplier Bootstrap}\label{S3}

In this section, we consider online pointwise and simultaneous inference based on the multiplier bootstrap. Denote the accumulated dataset $\mathcal{D}_n=\{(Y_i, X_i, \mathbf{Z}_i)\}_{i=1}^n$.

\subsection{Online Multiplier Bootstrap}

Let $\{w_{i,b}: i=1,\ldots,n, b=1,\ldots, B\}$ be independent multiplier weights with unit mean that are independent of the data, where the number of bootstrap replicates $B$ may depend on $n$. For the $i$-th observation and the $b$-th bootstrap iterate, the multiplier-perturbed stochastic subgradient is defined as $\widetilde{\mathbf{g}}_{i,b}(\boldsymbol{\theta}) =-w_{i,b} \psi_\tau\left(Y_i-\mathbf{V}_{M_i}^{\top}(X_i,\mathbf{Z}_i)\boldsymbol{\theta}\right) \mathbf{V}_{M_i}(X_i,\mathbf{Z}_i)$. The bootstrap subgradient is conditionally unbiased, that is, $\mathbb{E}[\widetilde{\mathbf{g}}_{i,b}(\boldsymbol{\theta})\mid\mathcal{D}_n]=\mathbf{g}_i(\boldsymbol{\theta})$. Accordingly, we define the $b$-th bootstrap replicate of the basis coefficient estimator by
\begin{equation}\label{bootrec}
\widehat{\boldsymbol{\theta}}_i^{b} =\mathcal{P}_{\mathcal{B},M_i}\left( \iota_{i-1,i}(\widehat{\boldsymbol{\theta}}_{i-1}^{b}) -\gamma_i\widetilde{\mathbf{g}}_{i,b} \left(\iota_{i-1,i}(\widehat{\boldsymbol{\theta}}_{i-1}^{b})\right) \right), \quad b=1,\ldots,B,
\end{equation}
with zero initialization $\widehat{\boldsymbol{\theta}}_0^{b}=\mathbf{0}$. For $b=1,\ldots, B$, the bootstrap On-PSsGD estimators of the coefficient functions are given by
\begin{equation*}
\widehat{\boldsymbol{\beta}}^{b}_i(x)=\left(\widehat{\beta}^{b}_{i,0}(x),\ldots,\widehat{\beta}^{b}_{i,p}(x)\right)^{\top} \quad \text{with} \quad \widehat{\beta}_{i,k}^{b}(x) =\sum_{m=1}^{M_i}\widehat{\theta}_{i,k,m}^{b}\varphi_m(x).
\end{equation*}
The $B$ bootstrap estimators are computed in parallel with the original estimator $\widehat{\beta}_{i,k}(\cdot)$ and provide a conditional empirical approximation to its sampling distribution. The resulting empirical distribution is then used to construct PCIs and SCBs online.

\subsection{Online Pointwise Inference with PCIs}

Given $k\in\{0,\ldots,p\}$ and $b=1,\ldots,B$, define the bootstrap deviations as
\begin{equation}\label{bootstrap-local-error}
R_{n,k}^{b}(x) =\widehat{\beta}_{n,k}^{b}(x)-\widehat{\beta}_{n,k}(x), \quad x\in[0,1].
\end{equation}
For any $u\in(0,1)$, let $\widehat{q}_{n,k,x_0}(u) =\inf\left\{ t\in\mathbb{R}: \frac{1}{B}\sum_{b=1}^{B}I\left(R_{n,k}^{b}(x_0)\leq t\right)\geq u \right\}$ denote the empirical $u$-quantile of $\{R_{n,k}^{b}(x_0)\}_{b=1}^{B}$ for fixed $x_0\in[0,1]$. Accordingly, the percentile method yields the PCI for $\beta_k^*(x_0)$ at the nominal level $1-\alpha$ as
\begin{equation}\label{pci-percentile}
\mathcal{CI}_{n,k}(x_0;\alpha) =\left[ \widehat{\beta}_{n,k}(x_0) -\widehat{q}_{n,k,x_0}(1-\alpha/2),  \widehat{\beta}_{n,k}(x_0) -\widehat{q}_{n,k,x_0}(\alpha/2) \right],
\end{equation}
for fixed $x_0\in[0,1]$. Algorithm \ref{alg2} summarizes the online pointwise inference procedure.
\begin{algorithm}[!t]
\caption{Online Multiplier Bootstrap for PCIs}
\label{alg2}
\begin{algorithmic}
\REQUIRE Input parameters from Algorithm \ref{alg1}; bootstrap size $B$; significance level $\alpha$; fixed $x_0\in[0,1]$; zero initialization $\widehat{\boldsymbol{\theta}}_0^{b}=\mathbf{0}$ for $b=1,\ldots,B$.
\ENSURE Online PCIs $\mathcal{CI}_{n,k}(x_0;\alpha)$ for $k=0,\ldots,p$.
\FOR{$i=1,\ldots,n$}
\STATE Receive the data $(Y_i,X_i,\mathbf{Z}_i)$ and generate multiplier weights $\{w_{i,b}\}_{b=1}^B$;
\STATE Construct the original estimator $\widehat{\boldsymbol{\beta}}_{i}(x_0)$ from Algorithm \ref{alg1};
\FOR{$b=1,\ldots,B$}
\STATE Compute $\widetilde{\mathbf{g}}_{i,b} =-w_{i,b}\psi_\tau\left(Y_i-\mathbf{V}_{M_i}^{\top}(X_i,\mathbf{Z}_i) \iota_{i-1,i}(\widehat{\boldsymbol{\theta}}_{i-1}^{b})\right)\mathbf{V}_{M_i}(X_i,\mathbf{Z}_i)$;
\STATE Update $\widehat{\boldsymbol{\theta}}_i^{b}=\mathcal{P}_{\mathcal{B},M_i}\left(\iota_{i-1,i}(\widehat{\boldsymbol{\theta}}_{i-1}^{b})-\gamma_i\widetilde{\mathbf{g}}_{i,b}\right)$;
\ENDFOR
\ENDFOR
\STATE Construct the bootstrap estimators $\widehat{\boldsymbol{\beta}}_{n}^{b}(x_0) =\sum_{m=1}^{M_n}\widehat{\boldsymbol{\theta}}_{n,m}^{b}\varphi_m(x_0)$;
\STATE Compute $R_{n,k}^{b}(x_0) =\widehat{\beta}_{n,k}^{b}(x_0)-\widehat{\beta}_{n,k}(x_0)$;
\STATE Compute the empirical quantiles $\widehat{q}_{n,k,x_0}(\alpha/2)$ and $\widehat{q}_{n,k,x_0}(1-\alpha/2)$ of $\{R_{n,k}^{b}(x_0)\}_{b=1}^{B}$;
\STATE Set $\mathcal{CI}_{n,k}(x_0;\alpha)=\left[\widehat{\beta}_{n,k}(x_0)-\widehat{q}_{n,k,x_0}(1-\alpha/2), \widehat{\beta}_{n,k}(x_0)-\widehat{q}_{n,k,x_0}(\alpha/2)\right]$;
\RETURN $\mathcal{CI}_{n,k}(x_0;\alpha)$ for $k=0,\ldots,p$.
\end{algorithmic}
\end{algorithm}
\begin{remark}
Alternatively, the normal-based PCI replaces bootstrap quantiles with standard normal quantiles $z_q$, where $z_q$ is the $q$-quantile of $N(0,1)$. At nominal level $1-\alpha$, it is defined as $\mathcal{CI}_{n,k}(x_0;\alpha)=\left[\widehat{\beta}_{n,k}(x_0)-z_{1-\alpha/2}\widehat{\sigma}_{n,k}(x_0),  \widehat{\beta}_{n,k}(x_0)+z_{1-\alpha/2}\widehat{\sigma}_{n,k}(x_0)\right]$, where the bootstrap standard error $\widehat{\sigma}_{n,k}(x_0)$ is defined in \eqref{bootstrap-variance}.
\end{remark}

\subsection{Online Simultaneous Inference with SCBs}

To construct the SCB for $\beta_k^*(\cdot)$ over $[0,1]$, we first define the bootstrap variance using the bootstrap deviations in \eqref{bootstrap-local-error} as follows:
\begin{equation}\label{bootstrap-variance}
\widehat{\sigma}_{n,k}^{2}(x) =\frac{1}{B-1}\sum_{b=1}^{B} \left\{R_{n,k}^{b}(x)\right\}^{2},\quad x\in[0,1].
\end{equation}
For each $b=1,\ldots,B$, we then calculate the supremum absolute deviation
\begin{equation}\label{bootstrap-sup-max}
T_{n,k}^{b} = \sup_{x\in[0,1]} \left|\frac{ \widehat{\beta}_{n,k}^{b}(x)-\widehat{\beta}_{n,k}(x) }{\widehat{\sigma}_{n,k}(x)}\right|.
\end{equation}
For any $u\in(0,1)$, let $\widehat{c}_{n,k}(u)=\inf\left\{t\in\mathbb{R}: B^{-1}\sum_{b=1}^{B}I\left(T_{n,k}^{b}\leq t\right)\geq u \right\}$ denote the empirical $u$-quantile of the sequence $\{T_{n,k}^{b}\}_{b=1}^{B}$. Accordingly, a nominal $1-\alpha$ SCB is constructed as
\begin{equation}\label{boot-sup-band}
\mathcal{CB}_{n,k}(x;\alpha) = \left[ \widehat{\beta}_{n,k}(x)-\widehat{c}_{n,k}(1-\alpha)\widehat{\sigma}_{n,k}(x), \; \widehat{\beta}_{n,k}(x)+\widehat{c}_{n,k}(1-\alpha)\widehat{\sigma}_{n,k}(x) \right],
\end{equation}
for $x\in[0,1]$. Algorithm \ref{alg3} summarizes the online simultaneous inference procedure.

\begin{algorithm}[!t]
\caption{Online Multiplier Bootstrap for SCBs}
\label{alg3}
\begin{algorithmic}
\REQUIRE Input parameters from Algorithm \ref{alg1}; bootstrap size $B$; significance level $\alpha$; zero initialization $\widehat{\boldsymbol{\theta}}_0^{b}=\mathbf{0}$ for $b=1,\ldots,B$.
\ENSURE Online SCBs $\mathcal{CB}_{n,k}(x;\alpha)$ for $k=0,\ldots,p$ and $x\in[0,1]$.
\FOR{$i=1,\ldots,n$}
\STATE Update the original estimator $\widehat{\boldsymbol{\beta}}_{i}(x)$ according to Algorithm \ref{alg1};
\FOR{$b=1,\ldots,B$}
\STATE Update bootstrap estimator of the basis coefficient $\widehat{\boldsymbol{\theta}}_i^{b}$ from Algorithm \ref{alg2};
\ENDFOR
\ENDFOR
\STATE Construct the bootstrap estimators $\widehat{\boldsymbol{\beta}}_{n}^{b}(x)$;
\STATE Compute the bootstrap variance $\widehat{\sigma}^2_{n,k}(x)$ from $\{R_{n,k}^{b}(x)\}_{b=1}^{B}$;
\STATE Compute $T_{n,k}^{b}=\sup_{x\in[0,1]}\left|\widehat{\sigma}^{-1}_{n,k}(x)\left(\widehat{\beta}_{n,k}^{b}(x)-\widehat{\beta}_{n,k}(x)\right)\right|$;
\STATE Compute the empirical $(1-\alpha)$-quantile $\widehat{c}_{n,k}(1-\alpha)$ of $\{T_{n,k}^{b}\}_{b=1}^{B}$;
\STATE Set $\mathcal{CB}_{n,k}(x;\alpha) =\left[\widehat{\beta}_{n,k}(x)-\widehat{c}_{n,k}(1-\alpha)\widehat{\sigma}_{n,k}(x), \widehat{\beta}_{n,k}(x)+\widehat{c}_{n,k}(1-\alpha)\widehat{\sigma}_{n,k}(x)\right]$;
\RETURN $\mathcal{CB}_{n,k}(x;\alpha)$ for $k=0,\ldots,p$ and $x\in[0,1]$.
\end{algorithmic}
\end{algorithm}

\section{Theoretical Results}\label{S4}

This section presents the theoretical results for the proposed online method. We first introduce some notation. Let $\mathbf{e}_k\in\mathbb{R}^{p+1}$ denote the $k$-th coordinate basis vector for $k=0,\ldots,p$. Let $\mathbf{I}_d$ denote the $d\times d$ identity matrix for $d\geq 1$. For any function vector $\boldsymbol{\beta}^*\in\mathcal{W}_s^{p+1}$, let $\mathbb{E}_{\boldsymbol{\beta}^*}$ denote expectation under the model determined by $\boldsymbol{\beta}^*$. Throughout the paper, we use $c$ and $C$ (and their subscripted versions) to denote positive constants whose values may vary by appearance. For two sequences $a_n$ and $b_n$ depending on $n$, denote $a_n \asymp b_n$ if there exist $c$ and $C$ such that $c|a_n|\leq |b_n|\leq C|a_n|$. For any matrix $\mathbf{A}$, let $\lambda_{\min}(\mathbf{A})$ and $\lambda_{\max}(\mathbf{A})$ be the minimum and maximum eigenvalues of $\mathbf{A}$, respectively.

\subsection{Non-asymptotic Bounds with Minimax Optimality}

We next state the technical assumptions needed for the subsequent theoretical analysis.

\begin{assumption}\label{A1}
The covariate $X$ has a Lebesgue density $f_X$ on $[0,1]$, and there exist constants $0<c_X\leq C_X<\infty$ such that $c_X\leq f_X(x)\leq C_X\quad\text{for all }x\in[0,1]$.
\end{assumption}

\begin{assumption}\label{A2}
The orthonormal basis functions $\{\varphi_m\}_{m=1}^\infty$ are uniformly bounded; that is, there exists a constant $c_\varphi>0$ such that $\sup_{m\geq1}\|\varphi_m\|_\infty\leq c_\varphi$.
\end{assumption}

\begin{assumption}\label{A3}
There exists a smoothness parameter $s>1/2$ such that the true coefficient function vector satisfies $\boldsymbol{\beta}^*\in\mathcal{W}_s^{p+1}$, that is, $\|\boldsymbol{\beta}^*\|_{\mathcal{W}_s^{p+1}}^2=\sum_{k=0}^{p}\|\beta_k^*\|_{\mathcal{W}_s}^2<\infty$.
\end{assumption}

\begin{assumption}\label{A4}
Let $\mathbf{Z}_{-0}=(Z_1,\ldots,Z_p)^{\top}$ and suppose that $\mathbb{E}[\mathbf{Z}_{-0}\mid X]=0$. Define $\mathbf{\Sigma}_Z=\mathbb{E}[\mathbf{Z}\mathbf{Z}^{\top}]$. Then $\mathbb{E}[\mathbf{Z}\mathbf{Z}^{\top}\mid X]=\mathbf{\Sigma}_Z$ almost surely, and there exist $c_\Sigma,C_\Sigma,C_Z$ such that $\|\mathbf{Z}\|_2\leq C_Z$ almost surely and $c_\Sigma \leq \lambda_{\min}(\mathbf{\Sigma}_Z) \leq \lambda_{\max}(\mathbf{\Sigma}_Z) \leq C_\Sigma.$
\end{assumption}

\begin{assumption}\label{A5}
Given $(X,\mathbf{Z})$, the noise $\varepsilon:=Y-\mathbf{Z}^{\top}\boldsymbol{\beta}^*(X)$ satisfies $F_{\varepsilon\mid(X,\mathbf{Z})}(0)=\tau$ and $\mathbb{E}[|\varepsilon|]<\infty$. Moreover, there exist $c_\varepsilon,C_\varepsilon,\kappa_\varepsilon>0$ such that, for almost every $(X,\mathbf{Z})$, the conditional density $f_{\varepsilon\mid(X,\mathbf{Z})}$ satisfies $\sup_{t\in\mathbb{R}}f_{\varepsilon\mid(X,\mathbf{Z})}(t)\leq C_\varepsilon$ and $\inf_{|t|\leq\kappa_\varepsilon}f_{\varepsilon\mid(X,\mathbf{Z})}(t)\geq c_\varepsilon$.
\end{assumption}

\begin{remark}
Assumption \ref{A1} is a standard bounded-design condition in nonparametric literature. Assumption \ref{A2} imposes a uniform supremum norm bound on the basis functions. Assumption \ref{A3} assumes that the true coefficient function vector has a finite product Sobolev norm. The condition $s>1/2$ ensures that the true full basis coefficient sequence is absolutely summable, which implies that the radius $R<\infty$. Assumption \ref{A4} imposes a zero conditional mean for the non-intercept covariates, a conditional second-moment matrix with bounded eigenvalues, and bounded support. These requirements provide finite moments and a uniform variance lower bound. Assumption \ref{A5} fixes the conditional $\tau$-quantile at zero, which identifies $\boldsymbol{\beta}^*$ as the conditional $\tau$-quantile function; the moment condition ensures that the population risk is finite. The upper density bound controls the quadratic remainder in the check-loss expansion, while the lower bound on a neighborhood of zero provides the local quadratic lower bound used to establish contraction of the projected recursion on the $\ell_1$ ball.
\end{remark}

We first establish a non-asymptotic $L_2$ error bound for the On-PSsGD estimator based on $\mathcal{D}_n$. Specifically, Theorem \ref{THL2} characterizes the stochastic and approximation errors for a polynomial truncation sequence $M_i\asymp i^\nu$ with $0<\nu<1$ and a suitably designed step-size scheme. For notational simplicity, let $C_A=(p,s,\tau,c_X, C_X,c_\varphi,c_\Sigma, C_\Sigma, C_Z,c_\varepsilon, C_\varepsilon,\kappa_\varepsilon)$ denote the collection of model parameters and constants appearing in the assumptions.

\begin{theorem}[Non-asymptotic $L_2$ error bound]\label{THL2}
Suppose that Assumptions \ref{A1}--\ref{A5} hold and that $R\geq C_{p,s}\|\boldsymbol{\beta}^*\|_{\mathcal{W}_s^{p+1}}$. For $i=1,\ldots,n$, let $M_i=\left\lceil C_M i^{\nu}\right\rceil$ with $0<\nu<1$ and $\gamma_i=C_\gamma/i$, where $C_M>0$ and $C_\gamma>0$ is sufficiently large depending only on $(C_A,R)$. Then 
\begin{equation*}
\mathbb{E}\left[\left\|\widehat{\boldsymbol{\beta}}_n-\boldsymbol{\beta}^*\right\|_{L_2}^2\right] \leq C\left(M_n n^{-1}+\left\|\boldsymbol{\beta}^*\right\|_{\mathcal{W}_s^{p+1}}^2 M_n^{-2s}\right),
\end{equation*}
in particular, taking $\nu=1/(2s+1)$, i.e., $M_n\asymp n^{1/(2s+1)}$, yields $\mathbb{E}\left[\left\|\widehat{\boldsymbol{\beta}}_n-\boldsymbol{\beta}^*\right\|_{L_2}^2\right] \leq Cn^{-2s/(2s+1)}$, where $C$ depends only on $(C_\gamma,C_M,\nu,C_A,R)$.
\end{theorem}

We then establish the information-theoretic lower bound for the $L_2$ estimation error. For any $\boldsymbol{\beta}\in\mathcal{W}_s^{p+1}$, define the product Sobolev ball $\mathcal{W}_s^{p+1}(S)=\left\{\boldsymbol{\beta}\in\mathcal{W}_s^{p+1}:\|\boldsymbol{\beta}\|_{\mathcal{W}_s^{p+1}}\leq S\right\}$.
\begin{theorem}[$L_2$ error minimax lower bound]\label{THL2lower}
Suppose that Assumptions \ref{A1}, \ref{A2}, \ref{A4}, and \ref{A5} hold. Fix $S>0$. Then $\inf_{\check{\boldsymbol{\beta}}_n\in L_2} \sup_{\boldsymbol{\beta}^*\in\mathcal{W}_s^{p+1}(S)} \mathbb{E}_{\boldsymbol{\beta}^*}\left[\left\|\check{\boldsymbol{\beta}}_n-\boldsymbol{\beta}^*\right\|_{L_2}^2\right] \geq cn^{-2s/(2s+1)}$, where $\check{\boldsymbol{\beta}}_n(\cdot)=(\check{\beta}_{n,0}(\cdot),\ldots,\check{\beta}_{n,p}(\cdot))^{\top}$ denotes an arbitrary measurable $L_2$-valued estimator based on $\mathcal{D}_n$, and $c$ depends only on $(C_A,S)$.
\end{theorem}

\begin{corollary}[$L_2$ error rate optimality]\label{CORL2optimal}
Suppose that the assumptions of Theorems \ref{THL2} and \ref{THL2lower} hold, and let $R\geq C_{p,s}S$. Then $\inf_{\check{\boldsymbol{\beta}}_n\in L_2} \sup_{\boldsymbol{\beta}^*\in\mathcal{W}_s^{p+1}(S)} \mathbb{E}_{\boldsymbol{\beta}^*}\left[\left\|\check{\boldsymbol{\beta}}_n-\boldsymbol{\beta}^*\right\|_{L_2}^2\right] \asymp n^{-2s/(2s+1)}$. This establishes the $L_2$ minimax rate over $\mathcal{W}_s^{p+1}(S)$.
\end{corollary}

Next, we assess the cumulative performance of the online estimation algorithm. In online learning, the learner must generate a timely prediction immediately upon receiving each observation, before the next observation becomes available. The concept of regret, introduced by \cite{savage1951theory}, quantifies the cumulative excess prediction loss over a data stream and serves as a key measure of learning performance. Define
\begin{align*}
\operatorname{Regret}_n(\boldsymbol{\beta}^*) := \mathbb{E}\left[ \sum_{i=1}^{n}\left( \rho_\tau\left(Y_i-\mathbf{Z}_i^{\top}\widehat{\boldsymbol{\beta}}_{i-1}(X_i)\right) - \rho_\tau\left(Y_i-\mathbf{Z}_i^{\top}\boldsymbol{\beta}^*(X_i)\right) \right) \right].
\end{align*}
The following theorem establishes a non-asymptotic bound for cumulative regret. 

\begin{theorem}[Non-asymptotic cumulative regret bound]\label{THREG}
Suppose that Assumptions \ref{A1}--\ref{A5} hold and that $R\geq C_{p,s}\|\boldsymbol{\beta}^*\|_{\mathcal{W}_s^{p+1}}$. For $i=1,\ldots,n$, let $M_i=\left\lceil C_M i^{\nu}\right\rceil$ with $0<\nu<1$ and $\gamma_i=C_\gamma/i$, where $C_M>0$ and $C_\gamma>0$ is sufficiently large depending only on $(C_A,R)$. Then $\operatorname{Regret}_n(\boldsymbol{\beta}^*) \leq C \left(M_n+\left\|\boldsymbol{\beta}^*\right\|_{\mathcal{W}_s^{p+1}}^2nM_n^{-2s}\right)$, in particular, taking $\nu=1/(2s+1)$, i.e., $M_n\asymp n^{1/(2s+1)}$, yields $\operatorname{Regret}_n(\boldsymbol{\beta}^*) \leq C n^{1/(2s+1)}$, where $C$ depends only on $(C_\gamma,C_M,\nu,C_A,R)$.
\end{theorem}

We then establish the information-theoretic lower bound for the cumulative regret.

\begin{theorem}[Cumulative regret minimax lower bound]\label{THREGlower}
Suppose that Assumptions \ref{A1}, \ref{A2}, \ref{A4}, and \ref{A5} hold. Fix $S>0$. Denote $\varepsilon_i=Y_i-\mathbf{Z}_i^{\top}\boldsymbol{\beta}^*(X_i)$. Then
\begin{align*}
\inf_{\{\widetilde{\boldsymbol{\beta}}_{i-1}\}_{i=1}^n\in\mathcal{S}_n} \sup_{\boldsymbol{\beta}^*\in\mathcal{W}_s^{p+1}(S)} \mathbb{E}_{\boldsymbol{\beta}^*}\left[ \sum_{i=1}^{n}\rho_\tau\left(Y_i-\mathbf{Z}_i^{\top}\widetilde{\boldsymbol{\beta}}_{i-1}(X_i)\right) -\sum_{i=1}^{n}\rho_\tau\left(\varepsilon_i\right) \right] \geq c n^{1/(2s+1)},
\end{align*}
where $\widetilde{\boldsymbol{\beta}}_{i-1}(\cdot)=(\widetilde{\beta}_{i-1,0}(\cdot),\ldots,\widetilde{\beta}_{i-1,p}(\cdot))^{\top}$ and $\mathcal{S}_n$ denotes the collection of sequences $\{\widetilde{\boldsymbol{\beta}}_{i-1}\}_{i=1}^n$ such that each $\widetilde{\boldsymbol{\beta}}_{i-1}$ is a measurable $L_2$-valued estimator based on $\mathcal{D}_{i-1}$, and $c$ depends only on $(C_A,S)$.
\end{theorem}

\begin{corollary}[Cumulative regret rate optimality]\label{CORREGoptimal}
Suppose that the assumptions of Theorems \ref{THREG} and \ref{THREGlower} hold, and let $R\geq C_{p,s}S$. Then
$$
\inf_{\{\widetilde{\boldsymbol{\beta}}_{i-1}\}_{i=1}^n\in\mathcal{S}_n} \sup_{\boldsymbol{\beta}^*\in\mathcal{W}_s^{p+1}(S)} \mathbb{E}_{\boldsymbol{\beta}^*}\left[ \sum_{i=1}^{n}\rho_\tau\left(Y_i-\mathbf{Z}_i^{\top}\widetilde{\boldsymbol{\beta}}_{i-1}(X_i)\right) -\sum_{i=1}^{n}\rho_\tau\left(\varepsilon_i\right) \right] \asymp n^{1/(2s+1)}.
$$
This establishes the cumulative regret minimax rate over $\mathcal{W}_s^{p+1}(S)$.
\end{corollary}

\subsection{Pointwise and Uniform Asymptotic Distribution}

To establish the asymptotic distribution of the On-PSsGD estimator, we further impose the following assumptions.

\begin{assumption}\label{A6}
The $\ell_1$ constraint radius $R$ satisfies $\sum_{k=0}^{p}\sum_{m=1}^{\infty} |\langle\beta_k^*,\varphi_m\rangle_{L_2}|=A_\infty<R$.
\end{assumption}
\begin{assumption}\label{A7}
The random error $\varepsilon$ is independent of $(X,\mathbf{Z})$. The density $f_\varepsilon$ satisfies the local smoothness condition; that is, there exist positive constants $r_\varepsilon$ and $L_\varepsilon$ such that $f_\varepsilon$ is continuously differentiable on $[-r_\varepsilon,r_\varepsilon]$ and $L_\varepsilon=\sup_{|t|\leq r_\varepsilon}|f_\varepsilon'(t)|$.
\end{assumption}
\begin{assumption}\label{A8}
The orthonormal basis functions $\{\varphi_m\}_{m=1}^\infty$ satisfy the following uniformity conditions. There exist constants $C_\varphi>0$, $q_\varphi\geq0$, and $0<\varsigma\leq1$ such that $|\varphi_m(x)-\varphi_m(y)| \leq C_\varphi m^{q_\varphi}|x-y|^\varsigma$ for $x,y\in[0,1]$ and $m\geq1$. Moreover, there exist constants $0<c_K\leq C_K<\infty$ such that $c_K \leq M^{-1}\sum_{m=1}^{M}\varphi_m^2(x) \leq C_K$ for $x\in[0,1]$.
\end{assumption}
\begin{assumption}\label{A9}
There exists a fixed exponent $\jmath_{w}>1/2$ such that the following weighted design regularity condition holds. Define $\mathbf{H}_M =f_\varepsilon(0)\left(\mathbf{\Sigma}_Z\otimes\mathbf{G}_M\right)$, where
$$
\mathbf{G}_M =\left[\int_0^1\varphi_m(x)\varphi_{m'}(x)f_X(x) dx\right]_{m,m'=1}^{M},
$$
and let $\mathbf{H}_{M,W}=\mathbf{W}_M\mathbf{H}_M\mathbf{W}_M^{-1}$ with $\mathbf{W}_M =\operatorname{diag}\left(1^{\jmath_{w}},\ldots,M^{\jmath_{w}}\right)\otimes\mathbf{I}_{p+1}$. There exist constants $0<c_{w}\leq C_{w}<\infty$ such that $\left\|\mathbf{H}_{M,W}\right\|_2\leq C_{w}$ and $\lambda_{\min} \left( \mathbf{H}_{M,W}+\mathbf{H}_{M,W}^{\top}\right) \geq c_{w}$.
\end{assumption}

\begin{remark}
Assumption \ref{A6} requires the strict inequality $A_\infty<R$, which places the true basis coefficient sequence in the interior of the algorithmic $\ell_1$ ball. If the sequence lay on the boundary, the Gaussian limit would generally be a projection of a Gaussian vector onto the tangent cone or another boundary-supported limit \citep{geyer1994asymptotics}, rather than the ordinary unconstrained normal limit. Assumption \ref{A7} assumes that $\varepsilon$ is independent of $(X,\mathbf{Z})$ and that its density $f_\varepsilon$ is continuously differentiable on $[-r_\varepsilon,r_\varepsilon]$, with derivative bounded by $L_\varepsilon$. Thus, the conditional density in Assumption \ref{A5} reduces to $f_\varepsilon$, so $f_\varepsilon(0)\geq c_\varepsilon>0$. Assumption \ref{A8} provides the stated modulus-of-continuity bound for the basis functions, together with uniform Christoffel bounds on the average squared basis mass. The upper Christoffel bound follows from Assumption \ref{A2}, whereas the lower bound excludes orthonormal systems whose mass vanishes on part of the design support. These properties control the oscillation and variance of the score process uniformly over $x\in[0,1]$. Assumption \ref{A9} is a weighted design condition. Together with Assumption \ref{A2}, the condition $\jmath_w>1/2$ ensures that the weighted coefficient norm dominates the supremum norm, while the bounds on $\mathbf{H}_{M, W}$ ensure that the weighted projected Hessian is uniformly bounded and that its symmetric part is uniformly positive definite. These properties yield contraction of the linearized transition and ensure that the linearization remainder is uniformly negligible over $x\in[0,1]$. For a uniform design, $\mathbf{G}_M=\mathbf{I}_M$, and Assumption \ref{A9} reduces to the eigenvalue bounds on $\mathbf{\Sigma}_Z$ in Assumption \ref{A4}.
\end{remark}

We now construct the function-valued linearization used in the asymptotic analysis. Its deterministic component determines the bias, while its stochastic component determines the variance. Let $\Pi_M$ denote the orthogonal projection of $L_2$ onto $\mathcal{A}_M^{p+1}$. For any function vector $\boldsymbol{h}\in\mathcal{A}_M^{p+1}$, the expected Hessian operator is defined as
\begin{equation*}
(\mathbb{H}_M\boldsymbol{h})(x) =f_\varepsilon(0)\mathbf{\Sigma}_Z \int_0^1 \left[\sum_{m=1}^M\varphi_m(x)\varphi_m(y)\right] \boldsymbol{h}(y)f_X(y) dy.
\end{equation*}
For $1\leq j\leq n$, the function-valued linearized transition operator is defined as
\begin{equation*}
\left(\mathbb{T}_{j,n}\boldsymbol{h}\right)(x) =\left( \mathbb{T}_{j+1,n}\Pi_{M_j} \left(\mathbb{I}-\gamma_j\mathbb{H}_{M_j}\right) \Pi_{M_j}\boldsymbol{h} \right)(x) \quad \text{with} \quad \left(\mathbb{T}_{n+1,n}\boldsymbol{h}\right)(x) =\boldsymbol{h}(x),
\end{equation*}
where $\mathbb{I}$ is the identity map. The deterministic component of the linearized error is
\begin{equation}\label{continuous-bias}
\mathbf{B}_n(x) = \left[\left( \mathbb{I}-\gamma_n\Pi_{M_n}\mathbb{H}_{M_n}\Pi_{M_n} \right)\mathbf{B}_{n-1}\right](x) \quad \text{with} \quad \mathbf{B}_0(x)=-\boldsymbol{\beta}^*(x),
\end{equation}
where $\mathbf{B}_n(x) =\left(\operatorname{bias}_{n,0}(x),\ldots,\operatorname{bias}_{n,p}(x)\right)^{\top}$ denotes the vector of bias functions. Then, the bias-corrected error function of the $k$-th coefficient function is
\begin{equation}\label{continuous-D}
D_{n,k}(x) = \widehat{\beta}_{n,k}(x)-\beta_k^*(x)-\operatorname{bias}_{n,k}(x).
\end{equation}
Define the function-valued linearized noise by $\boldsymbol{\xi}_j(x) =\psi_\tau(\varepsilon_j)\mathbf{Z}_j \left[\sum_{m=1}^{M_j}\varphi_m(x)\varphi_m(X_j)\right]$. 
The stochastic component of the linearized error is 
$$
\mathbf{S}_n(x) =\sum_{j=1}^{n}\gamma_j \left(\mathbb T_{j+1,n}\boldsymbol{\xi}_j\right)(x) \quad \text{with} \quad \mathbf{S}_0(x)=\mathbf{0},
$$
where $\mathbf{S}_n(x) =\left(S_{n,0}(x),\ldots,S_{n,p}(x)\right)^{\top}$. Since $\mathbb E[\mathbf S_n(x)]=\mathbf 0$, the matrix-valued covariance function reduces to the second moment, and we define $\boldsymbol{\Sigma}_n(x,y) = n M_n^{-1}\mathbb E \left[\mathbf S_n(x)\mathbf S_n(y)^{\top}\right].$ The covariance function associated with the $k$-th coefficient function is
\begin{equation}\label{continuous-covariance}
\Sigma_{n,k}(x,y) =\mathbf e_k^{\top}\boldsymbol{\Sigma}_n(x,y)\mathbf e_k= \frac{n}{M_n}\sum_{j=1}^{n}\gamma_j^2 \mathbb{E}\left[ \mathbf{e}_k^{\top} (\mathbb{T}_{j+1,n}\boldsymbol{\xi}_j)(x) (\mathbb{T}_{j+1,n}\boldsymbol{\xi}_j)^{\top}(y) \mathbf{e}_k \right].
\end{equation}

The next theorem gives the pointwise asymptotic distribution of the bias-corrected error sequence of the On-PSsGD estimator. Let $C'_A=\left( C_A,q_\varphi,\varsigma,C_\varphi,f_\varepsilon(0),r_\varepsilon,L_\varepsilon,c_K,C_K\right)$.

\begin{theorem}[Pointwise asymptotic normality]\label{THnormalG}
Suppose that Assumptions \ref{A1}--\ref{A8} hold. For $i=1,\ldots,n$, let $M_i=\left\lceil C_M i^{\nu}\right\rceil \text{ with } 0<\nu<1/2$ and $\gamma_i=C_\gamma/i$, where $C_M>0$ and $C_\gamma>0$ is sufficiently large depending only on $(C'_A,R)$. Then for $k\in\{0,\ldots,p\}$,
\begin{equation*}
\frac{\sqrt{n/M_n}D_{n,k}(x_0)} {\sqrt{\Sigma_{n,k}(x_0,x_0)}} \xlongrightarrow{d} N(0,1) \quad \text{for fixed $x_0\in[0,1]$},
\end{equation*}
where $D_{n,k}(x_0)$ and $\Sigma_{n,k}(x_0,x_0)$ are defined in \eqref{continuous-D} and \eqref{continuous-covariance}, respectively.
\end{theorem}

Let $\{G_{n,k}(x):x\in[0,1]\}$ be a centered Gaussian process with covariance function  
\begin{equation*}
\operatorname{Cov}(G_{n,k}(x),G_{n,k}(y)) = \frac{\Sigma_{n,k}(x,y)} {\sqrt{\Sigma_{n,k}(x,x)\Sigma_{n,k}(y,y)}} \quad \text{for $x,y\in[0,1]$}.
\end{equation*}
The following theorem then establishes a uniform Gaussian approximation to the bias-corrected error process of the On-PSsGD estimator. Let $C''_A=\left(C'_A,c_w,C_w,\jmath_w\right)$. 

\begin{theorem}[Uniform Gaussian approximation]\label{THcontinuousGA}
Suppose that Assumptions \ref{A1}--\ref{A9} hold, and that $s>2\jmath_w$. For $i=1,\ldots,n$, let $M_i=\left\lceil C_M i^{\nu}\right\rceil$ with $1/(4s-2\jmath_w)<\nu<1/(4\jmath_w+1)$, and $\gamma_i=C_\gamma/i$, where $C_M>0$ and $C_\gamma>0$ is sufficiently large depending only on $(C''_A,R)$. Then for $k\in\{0,\ldots,p\}$, as $n\to\infty$,
\begin{equation*}
\sup_{t\in[0,\infty)} \left| \mathbb{P}\left( \sup_{x\in[0,1]}\left|\frac{\sqrt{n/M_n}D_{n,k}(x)}{\sqrt{\Sigma_{n,k}(x,x)}}\right|\leq t \right) - \mathbb{P}\left( \sup_{x\in[0,1]}\left|G_{n,k}(x)\right|\leq t \right) \right| \to 0.
\end{equation*}
\end{theorem}

\begin{remark}
Theorem \ref{THnormalG} imposes $\nu\in(0,1/2)$, under which the remainder between the On-PSsGD recursion and its function-valued linearization is asymptotically negligible. Theorem \ref{THcontinuousGA} further restricts the admissible range of $\nu$. This ensures that the tail contributions of the basis expansion remain dominated by the leading terms and that the second-order component of the linearization remainder vanishes.
\end{remark}

\subsection{Multiplier Bootstrap Consistency}\label{sec:boottheory}

In this subsection, we establish the conditional consistency of the multiplier bootstrap and show that the resulting online PCIs and SCBs are asymptotically valid. We make the following assumptions on the multipliers and the Gaussian process $G_{n,k}(x)$.

\begin{assumption}\label{A10}
The multipliers $w_{i,b}$ are copies of a random variable $W$ with $\mathbb{E}[W]=1$ and $\operatorname{Var}(W)=1$. Furthermore, there exists a positive constant $\varrho_W$ such that
$\mathbb{P}(|W|\geq t)\leq 2e^{-t^2/\varrho_W}$ for $t\geq0.$
\end{assumption}

\begin{assumption}\label{A11}
For $k\in\{0,\ldots,p\}$, let $F_{n,k}(t)=\mathbb{P}(\sup_{x\in[0,1]}\left|G_{n,k}(x)\right|\leq t)$ and $Q_{n,k}(u)=F_{n,k}^{-1}(u)=\inf\{t\in\mathbb{R}:F_{n,k}(t)\geq u\}$. For every $\alpha\in(0,1)$, there exist constants $\delta_{\alpha,k}>0$, $C_{\alpha,k}>0$, and $n_{\alpha,k}\in\mathbb{N}$ such that, for all $n\geq n_{\alpha,k}$, the function $Q_{n,k}$ is Lipschitz on $\mathcal{U}_{\alpha,k}=\left\{w\in(0,1):|w-(1-\alpha)|\leq\delta_{\alpha,k}\right\}$ with $\left|Q_{n,k}(u)-Q_{n,k}(v)\right|\leq C_{\alpha,k}\sqrt{1+\log n} |u-v|$ for $u,v\in\mathcal{U}_{\alpha,k}.$
\end{assumption}
\begin{remark}
Assumption \ref{A10} imposes a sub-Gaussian tail condition on the multipliers. Assumption \ref{A11} imposes a local Lipschitz condition on the quantile of the Gaussian supremum near the target level $1-\alpha$. It ensures that a uniformly accurate distributional approximation also yields an accurate approximation to the corresponding $(1-\alpha)$-quantile. 
\end{remark}

The following theorem establishes conditional consistency of the multiplier bootstrap for the pointwise and supremum norm approximations.

\begin{theorem}[Bootstrap consistency]\label{THbootdist}
Suppose that the assumptions of Theorem \ref{THnormalG} and Assumption \ref{A10} hold. Then for $k\in\{0,\ldots,p\}$, as $n\to\infty$,
\begin{equation}\label{boot-dist-cons}
\sup_{t\in\mathbb{R}} \left| \mathbb{P}\left( \sqrt{n/M_n}R_{n,k}^{b}(x_0)\leq t \middle| \mathcal{D}_n \right) -\mathbb{P}\left(\sqrt{n/M_n}D_{n,k}(x_0)\leq t\right) \right| =o_{\mathbb{P}}(1),
\end{equation}
in addition, if the assumptions of Theorem \ref{THcontinuousGA} hold, then
\begin{equation}\label{boot-sup-max-cons}
\sup_{t\in[0,\infty)} \left| \mathbb{P}\left( T_{n,k}^{b}\leq t \middle| \mathcal{D}_n \right) -\mathbb{P}\left( \sup_{x\in[0,1]} \left|\frac{\sqrt{n/M_n}D_{n,k}(x)}{\sqrt{\Sigma_{n,k}(x,x)}}\right|\leq t \right) \right| =o_{\mathbb{P}}(1),
\end{equation}
where $R_{n,k}^{b}$ and $T_{n,k}^{b}$ are defined in \eqref{bootstrap-local-error} and \eqref{bootstrap-sup-max}, respectively.
\end{theorem}

The following lemma shows that the bias is asymptotically negligible.

\begin{lemma}[Bias negligibility under undersmoothing]\label{Lbiasundersmooth}
Suppose that the assumptions of Theorem \ref{THL2} and Assumption \ref{A7} hold, and assume further that there exists $r\ge s+1/2$ such that $\boldsymbol{\beta}^*\in\mathcal{W}_r^{p+1}$. For $k\in\{0,\ldots,p\}$, if $\nu>1/(2s+1)$, then $\sup_{x\in[0,1]} \sqrt{n/M_n} \left|\operatorname{bias}_{n,k}(x)\right| \leq C n^{1/2-r\nu} \to 0$ as $n\to\infty$, where $\operatorname{bias}_{n,k}(x)$ is defined in \eqref{continuous-bias}.
\end{lemma}
\begin{remark}
The exponent $r$ in Lemma \ref{Lbiasundersmooth} specifies the Sobolev regularity of the true coefficient functions used in the bias bound, relative to the smoothness $s$. The bias is controlled through the tail of the coefficient expansion. Accordingly, the condition $r\ge s+1/2$ ensures that the resulting tail bound is uniform over $x\in[0,1]$. The additional $1/2$ accounts for converting the weighted $\ell_2$ coefficient norm into an absolutely summable coefficient tail, which yields the uniform supremum norm bound under Assumption \ref{A2}. Under this condition, the stated undersmoothing requirement therefore suffices for bias negligibility.
\end{remark}

Under the bias negligibility condition, the following theorem then establishes the asymptotic validity of online pointwise and simultaneous inference procedures.

\begin{theorem}[Asymptotic coverage of online PCIs and SCBs]\label{THcoverage}
Suppose that the assumptions of Theorems \ref{THnormalG} and \ref{THbootdist} and Lemma \ref{Lbiasundersmooth} hold, then for every $\alpha\in(0,1)$ and $k\in\{0,\ldots,p\}$, as $n\to\infty$ and $B\to\infty$, $\mathbb{P}\left( \beta_k^*(x_0)\in\mathcal{CI}_{n,k}(x_0;\alpha) \right) \longrightarrow 1-\alpha$; in addition, if the assumptions of Theorem \ref{THcontinuousGA} and Assumption \ref{A11} hold, then for every $\alpha\in(0,1)$ and $k\in\{0,\ldots,p\}$, as $n\to\infty$ and $B^{-1/2}\log n\to0$, $\mathbb{P}\left( \beta_k^*(x)\in\mathcal{CB}_{n,k}(x;\alpha), \forall x\in[0,1] \right) \longrightarrow 1-\alpha$, where $\mathcal{CI}_{n,k}(x_0;\alpha)$ and $\mathcal{CB}_{n,k}(x;\alpha)$ are defined in \eqref{pci-percentile} and \eqref{boot-sup-band}, respectively.
\end{theorem}

\section{Simulation Study}\label{S5}

In this section, we evaluate the finite-sample performance of the On-PSsGD method. We generate data from model \eqref{model} with $p=2$. The covariates are independently drawn as $X\sim\mathrm{Unif}(0,1)$, $Z_1\sim\mathrm{Unif}(-\sqrt{3},\sqrt{3})$, and $Z_2\sim\mathrm{N}(0,1)$ truncated to the interval $[-3,3]$. We consider three symmetric error distributions: (i) the standard normal distribution $\mathrm{N}(0,1)$; (ii) the contaminated normal distribution $0.9\mathrm{N}(0,1)+0.1\mathrm{N}(0,5^2)$; and (iii) the Student-$t$ distribution $t(3)$; as well as two asymmetric error distributions: (iv) the exponential distribution $\mathrm{Exp}(2)$ and (v) the asymmetric Laplace distribution $\mathrm{ALD}(0,0.25,0.75)$. To capture different tail regions, we consider the quantile levels $\tau\in\{0.1,0.5,0.9\}$, with $Q_\tau(\varepsilon)$ denoting the $\tau$-quantile of the random error. For each quantile level $\tau$, the true coefficient functions are specified as $\beta_{0,\tau}^*(x) = 1+0.8\sin(2\pi x)+0.5|\sin(2\pi x)|^3 + Q_\tau(\varepsilon)$, $\beta_{1,\tau}^*(x) = \cos(2\pi x)+0.6|\cos(2\pi x)|^3$, and $\beta_{2,\tau}^*(x) = 0.5\exp\left(0.7\sin(2\pi x)\right)+0.3\cos(4\pi x)$. The response is then generated as $Y = \beta_{0,\tau}^*(X) + Z_1\beta_{1,\tau}^*(X) + Z_2\beta_{2,\tau}^*(X) + \varepsilon - Q_\tau(\varepsilon)$. Thus, the model is $Q_\tau(Y\mid X,\mathbf{Z})=\beta_{0,\tau}^*(X)+Z_1\beta_{1,\tau}^*(X)+Z_2\beta_{2,\tau}^*(X)$. For each setting, we generate a training stream of total length $N_{\mathrm{train}}=10000$ and an independent test set of size $N_{\mathrm{test}}=10000$. We evaluate the performance at the sample sizes $n=1000,2000,\ldots,10000$ as the data stream arrives, averaged over $200$ Monte Carlo replications.

To assess performance, we use the following metrics. For each coefficient function, estimation accuracy is evaluated on the first $n$ observations of the training stream using mean squared error (MSE). Prediction accuracy for the responses is measured on the test set by average check loss (ACL). For uncertainty quantification, we report the empirical pointwise coverage probability (EPCP) and average interval width (AIW) for PCIs, and the empirical simultaneous coverage probability (ESCP) and average band width (ABW) for SCBs, separately for each coefficient function. We also report computation times to assess the computational cost. All numerical experiments were conducted on a workstation equipped with an Intel(R) Xeon(R) Gold 6348 28-core CPU at 2.60 GHz and 256 GB of RAM.

In the implementation, we use the trigonometric basis with $s=2$. For estimation, we set $\nu_E=1/(2s+1)=0.2$. The truncation dimension and step size are specified as $M_i^{E}=\lceil C_{M} i^{\nu_E}\rceil$ and $\gamma_i=C_{\gamma}/i$, respectively. In each replication, $C_{M}$ and $C_{\gamma}$ are selected jointly by five-fold cross-validation (CV) using the first $n_0=1000$ observations of each training stream, with the held-out ACL as the criterion. The candidate values are 10 equally spaced points in $C_{M}\in(0,10]$ and $C_{\gamma}\in(0,50]$. For inference, the bias-negligibility condition is $\nu_I=1/(2s+1)+\delta$ for $\delta>0$. We take $\delta=\nu_E/5$ in here, so that $\nu_I=0.24$ with $M_i^{I}=\lceil C_{M} i^{\nu_I}\rceil$. For the multiplier bootstrap, we set $B=500$ and use normal multipliers $W\sim\mathrm{N}(1,1)$. For the projection radius in the On-PSsGD algorithm, we use a fixed value of $R=10$ in both the simulation and empirical analyses. The supplementary material provides a sensitivity analysis of On-PSsGD with respect to the projection radius $R$ and compares On-PSsGD with the online unprojected SsGD (On-USsGD) method to show that the $\ell_1$ projection mechanism stabilizes the online basis coefficient updates.

We compare the On-PSsGD method with two offline benchmarks, which are refitted using all observations accumulated up to the $n$-th arrival for each evaluation sample size $n$. The first method is the offline oracle trigonometric-series (Off-OTS) estimator, which uses a trigonometric basis and is implemented using the \texttt{quantreg} R package \citep{koenker2005quantile}. The second is the partitioning-based B-spline (Off-PBS) estimator of \cite{cattaneo2026uniform}, implemented with cubic B-splines to provide a comparison based on a different series approximation. We combine each offline estimator with the gradient bootstrap (GB) and weighted bootstrap (WB) procedures of \cite{belloni2019conditional}, yielding four uncertainty quantification procedures, namely Off-OTS-GB/WB and Off-PBS-GB/WB. We use them to construct offline PCIs and SCBs for each coefficient function.

\begin{figure}[!t]
\centering
\begin{subfigure}{0.3\textwidth}
  \includegraphics[width=\textwidth]{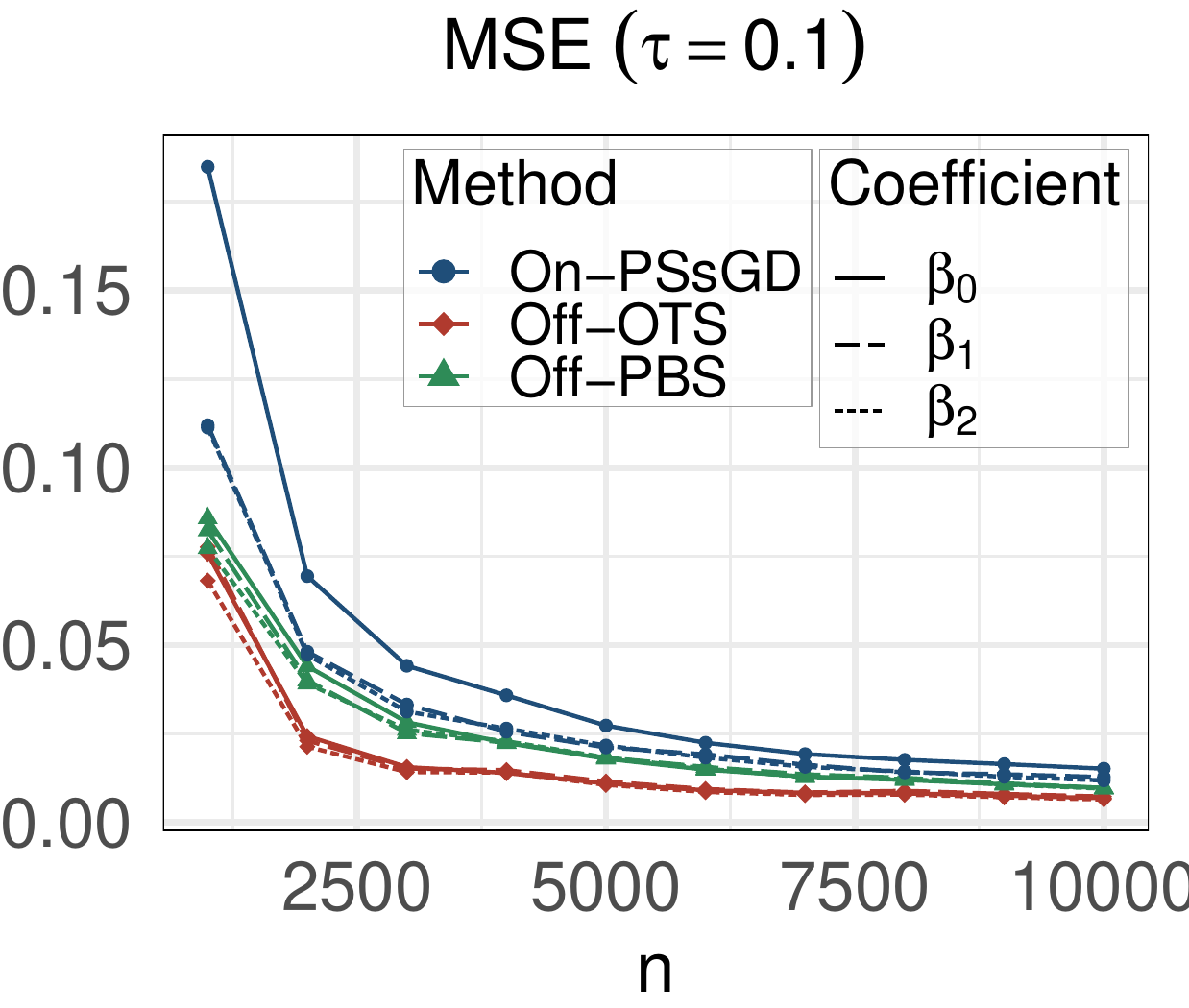}
\end{subfigure}\hfill
\begin{subfigure}{0.3\textwidth}
  \includegraphics[width=\textwidth]{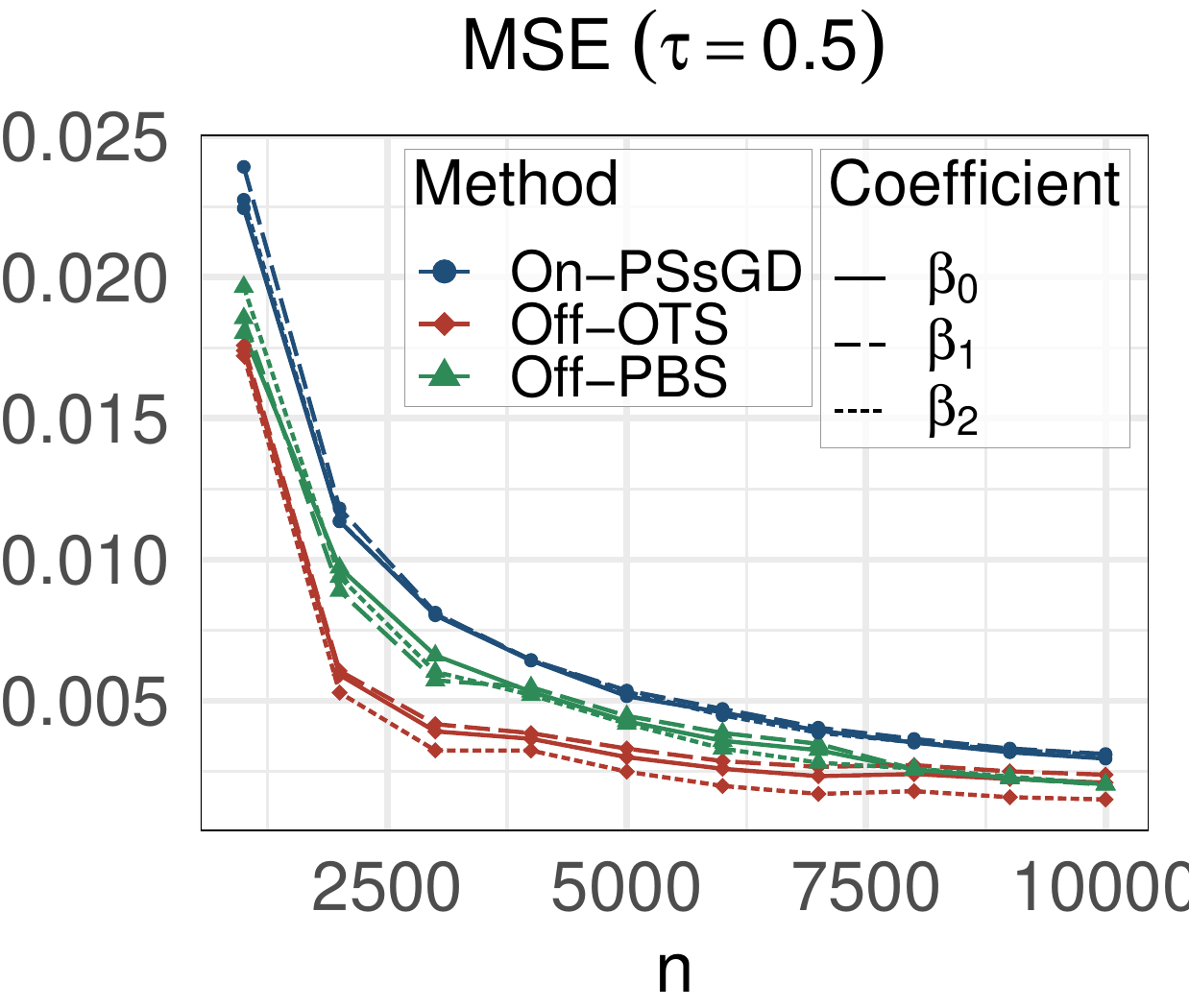}
\end{subfigure}\hfill
\begin{subfigure}{0.3\textwidth}
  \includegraphics[width=\textwidth]{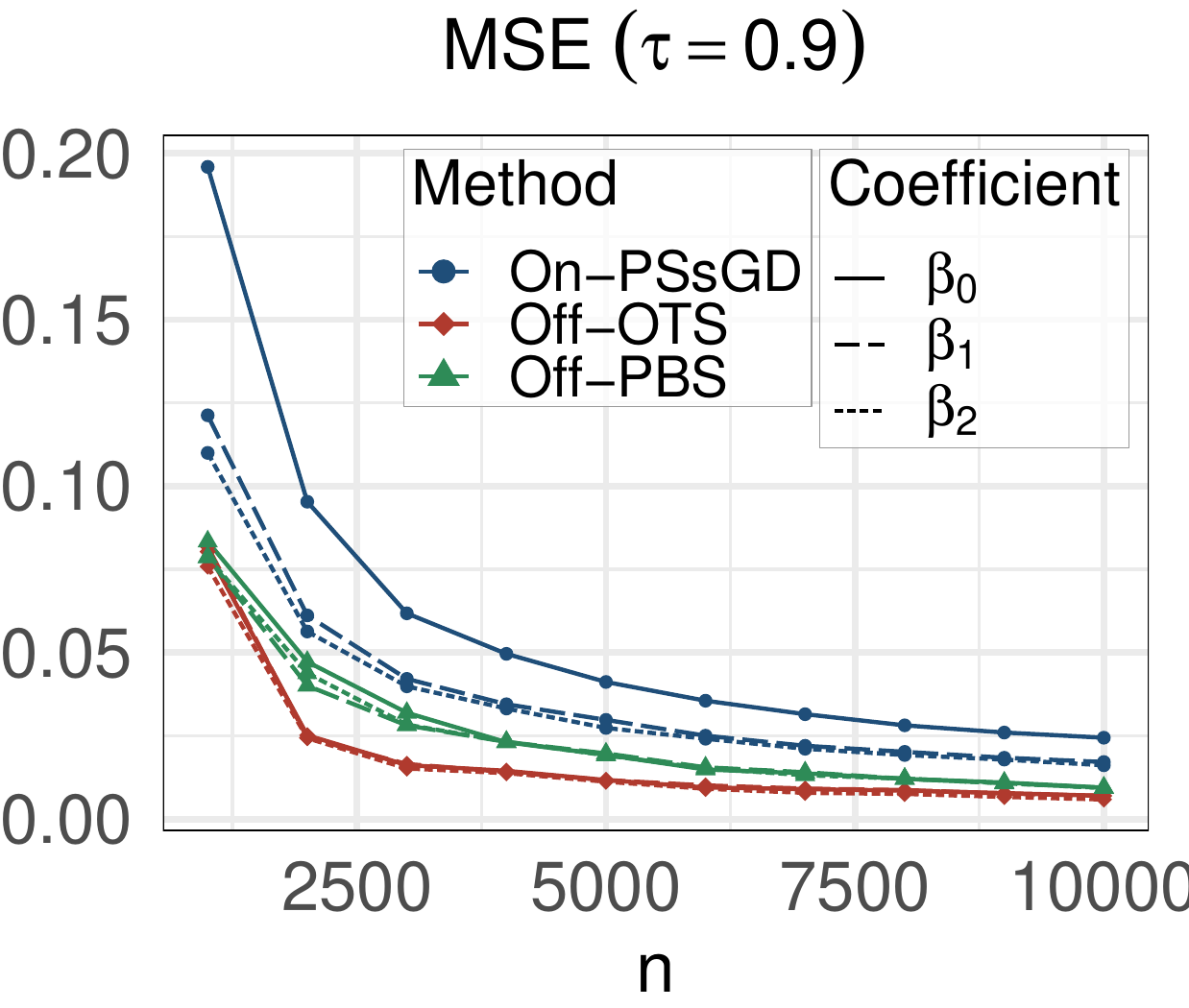}
\end{subfigure}

\smallskip
\begin{subfigure}{0.3\textwidth}
  \includegraphics[width=\textwidth]{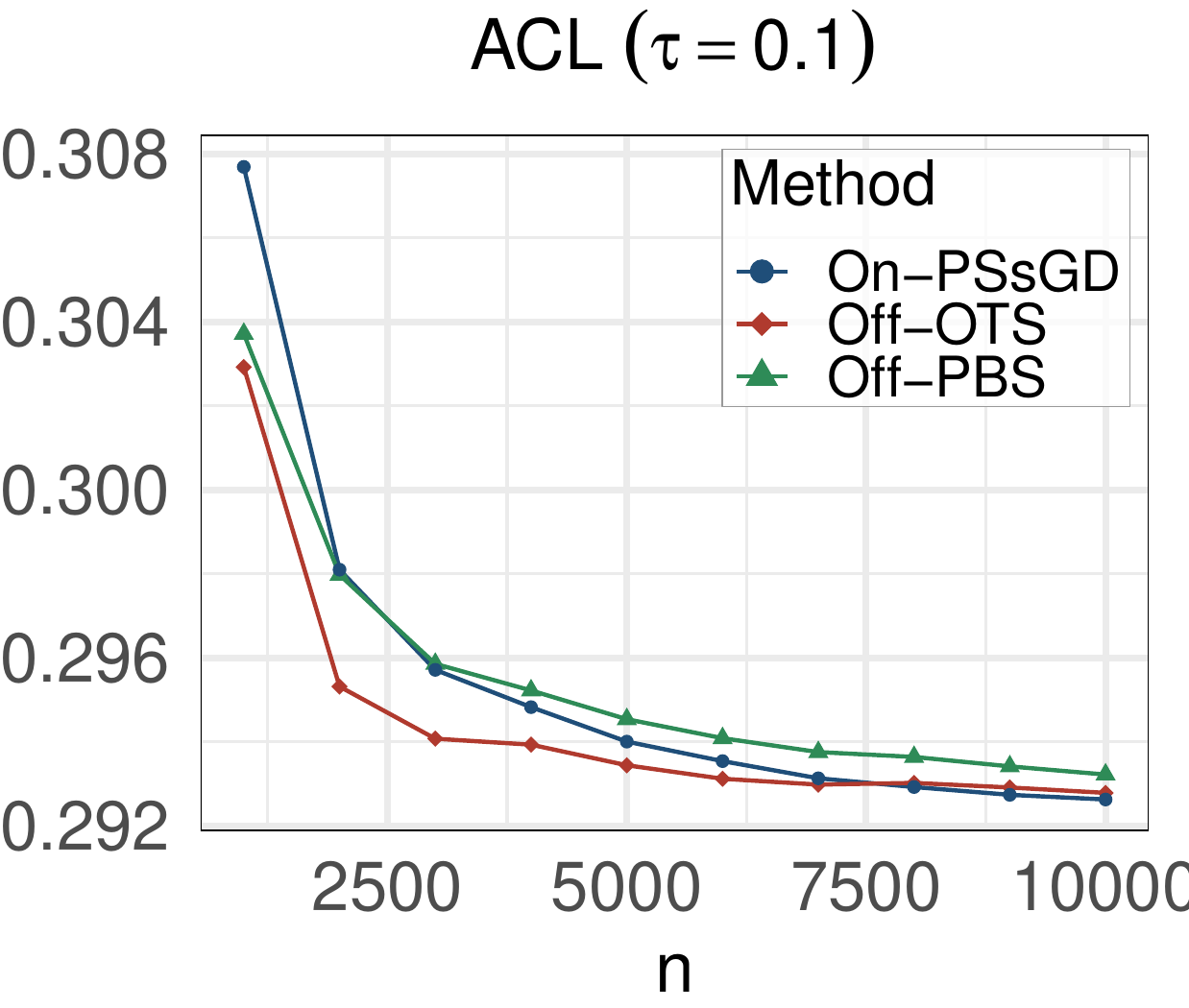}
\end{subfigure}\hfill
\begin{subfigure}{0.3\textwidth}
  \includegraphics[width=\textwidth]{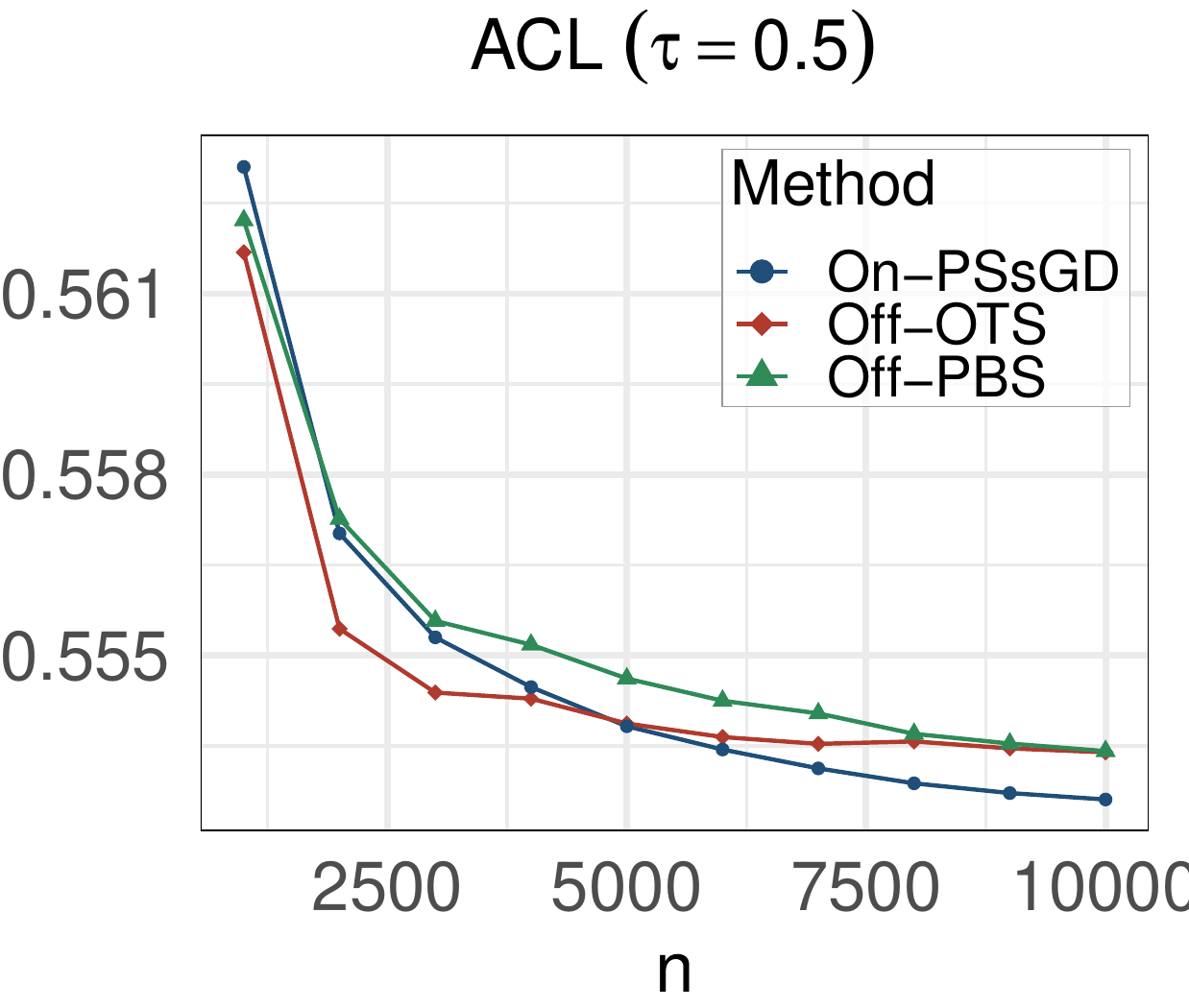}
\end{subfigure}\hfill
\begin{subfigure}{0.3\textwidth}
  \includegraphics[width=\textwidth]{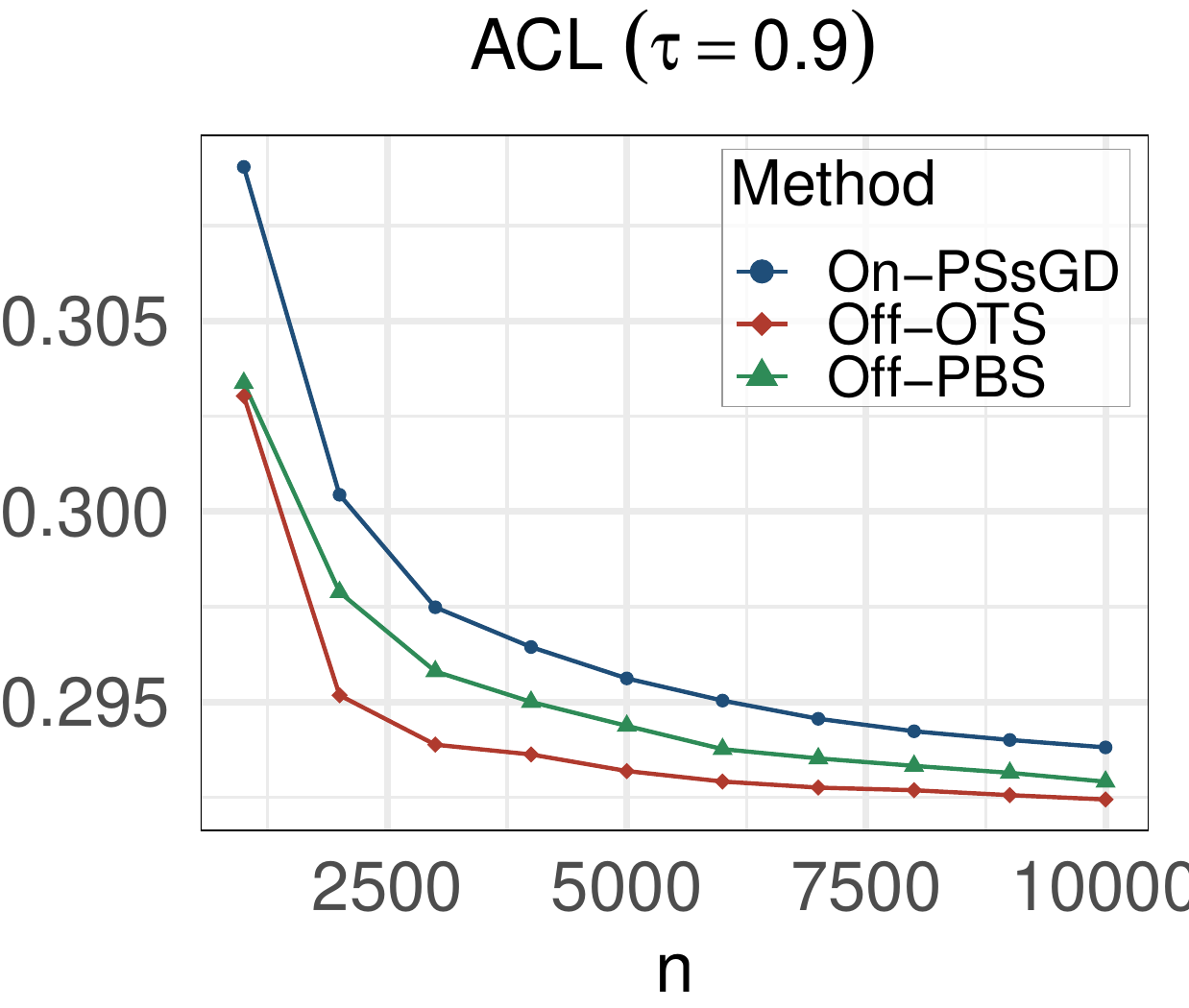}
\end{subfigure}
\caption{Estimation comparison under $t(3)$ errors in the simulation.}
\label{fig:sim_trends_t3}
\end{figure}

\begin{figure}[!t]
\centering
\begin{subfigure}{0.3\textwidth}
 \includegraphics[width=\textwidth]{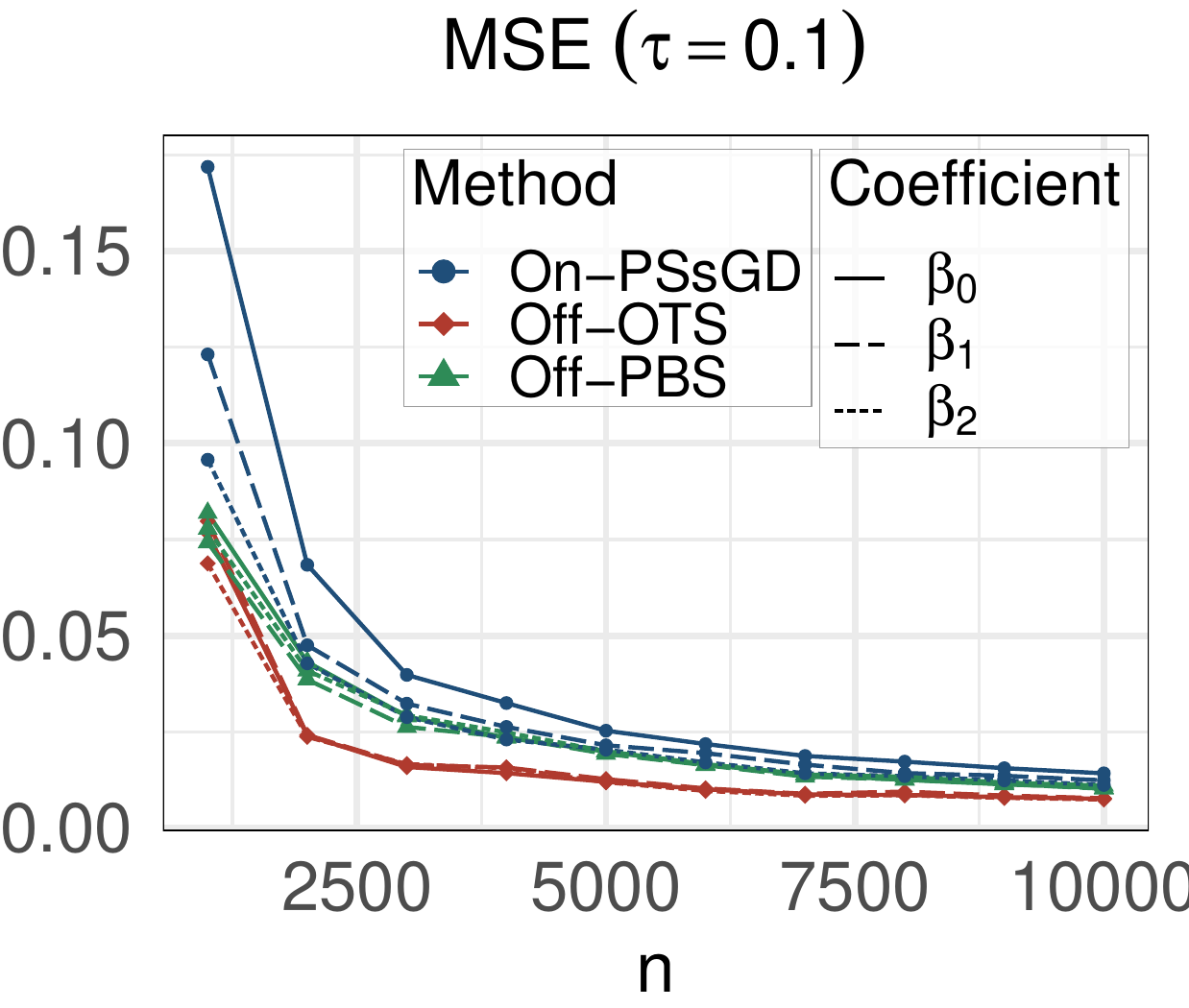}
\end{subfigure}\hfill
\begin{subfigure}{0.3\textwidth}
 \includegraphics[width=\textwidth]{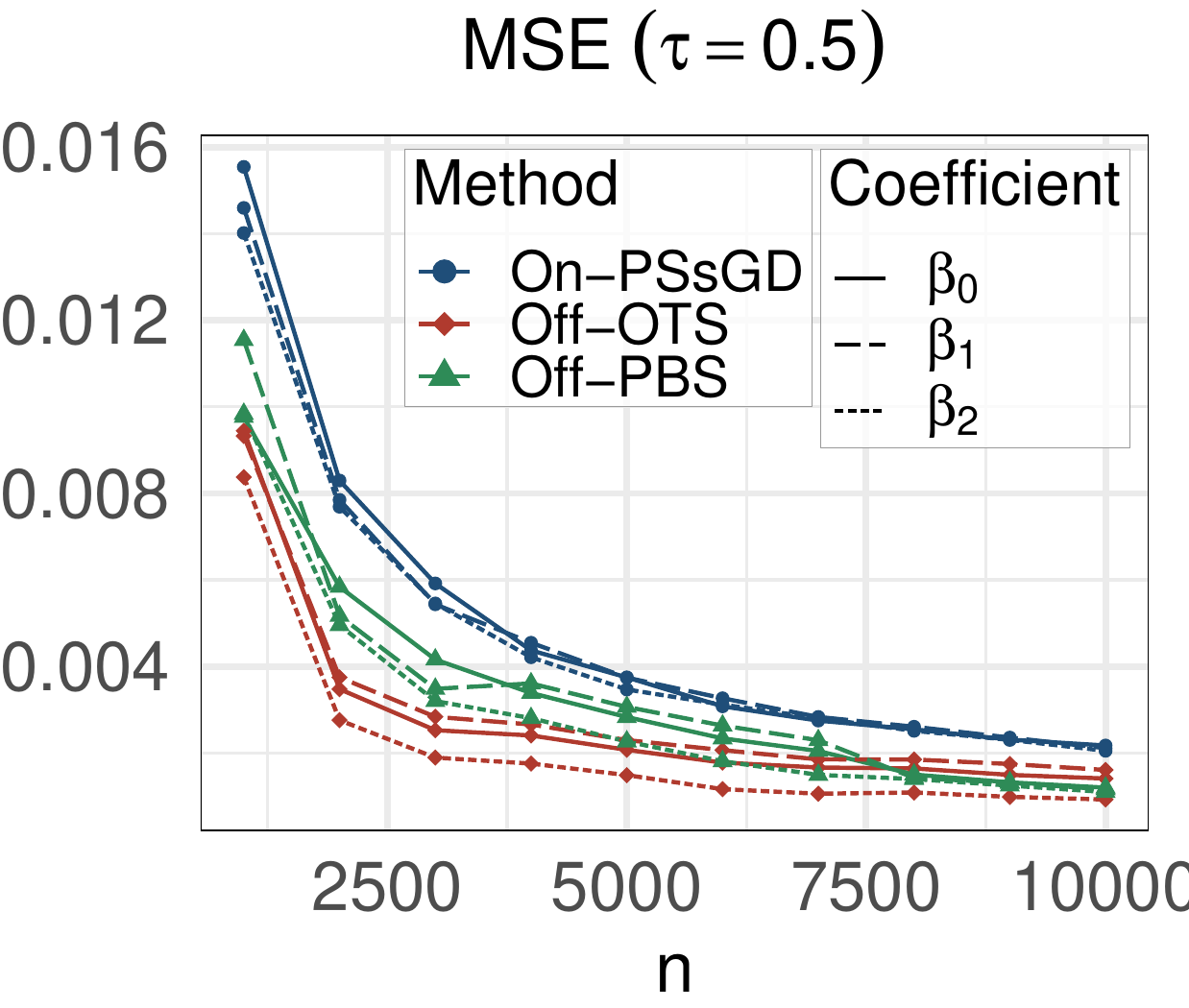}
\end{subfigure}\hfill
\begin{subfigure}{0.3\textwidth}
 \includegraphics[width=\textwidth]{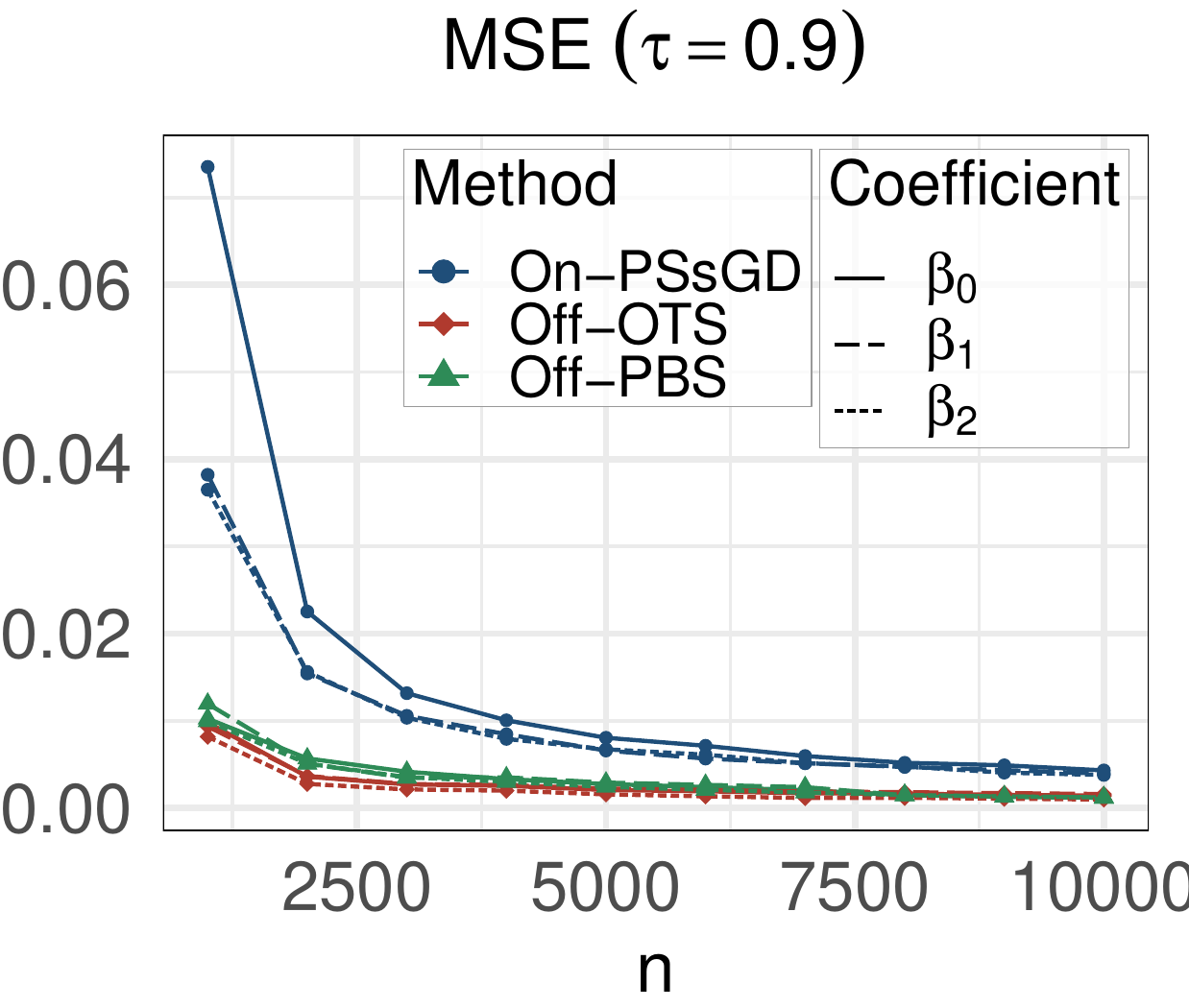}
\end{subfigure}

\smallskip
\begin{subfigure}{0.3\textwidth}
 \includegraphics[width=\textwidth]{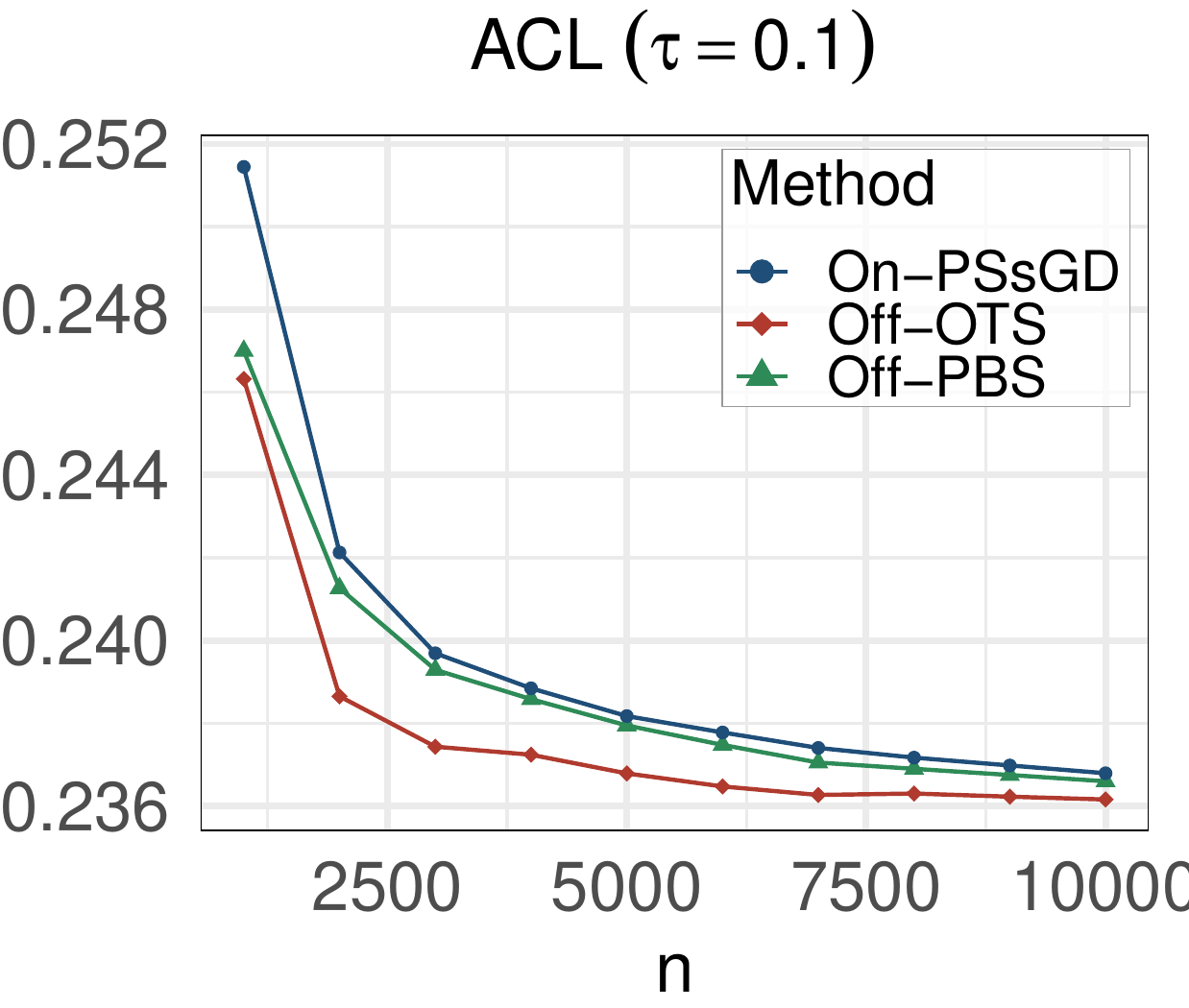}
\end{subfigure}\hfill
\begin{subfigure}{0.3\textwidth}
 \includegraphics[width=\textwidth]{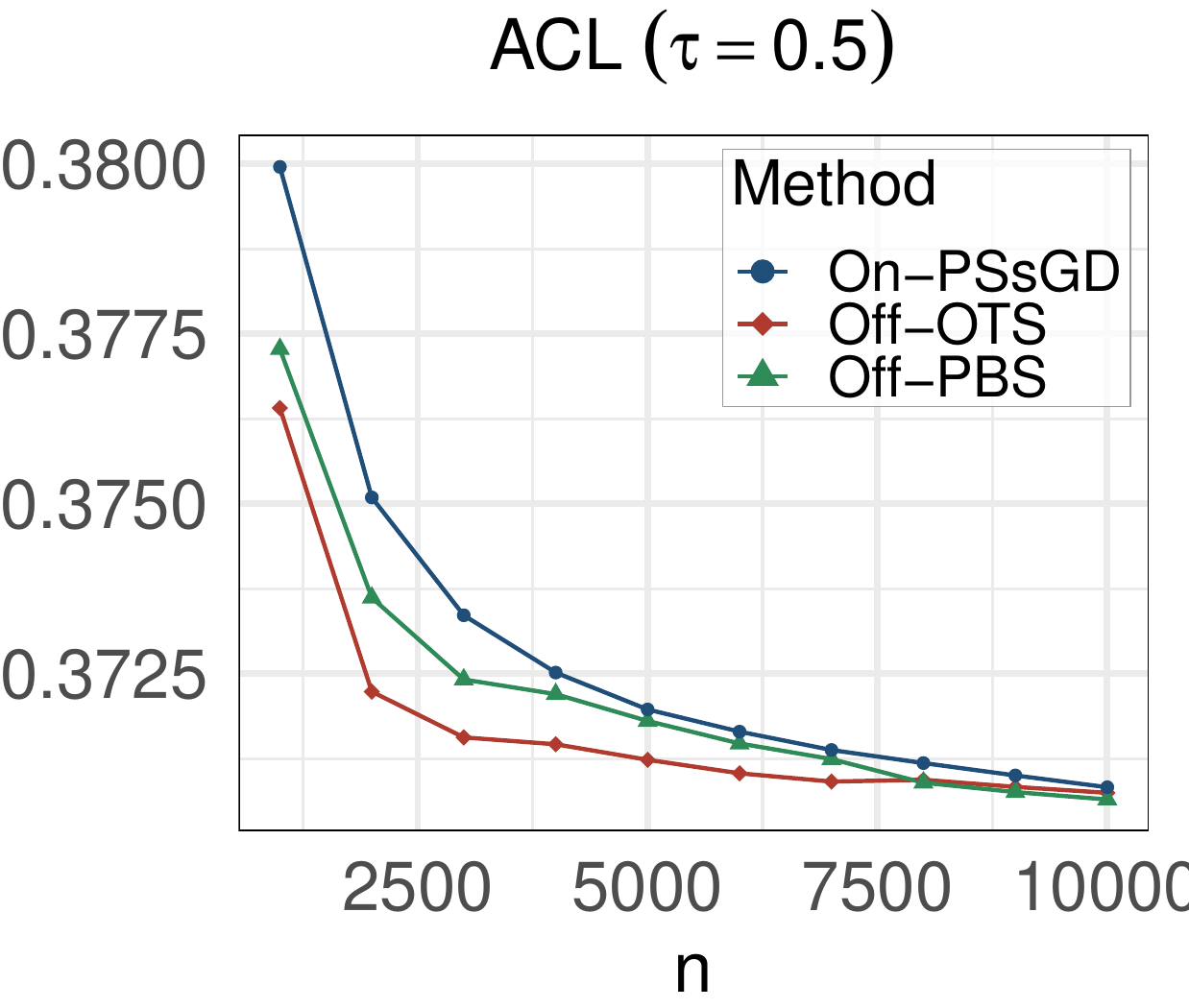}
\end{subfigure}\hfill
\begin{subfigure}{0.3\textwidth}
 \includegraphics[width=\textwidth]{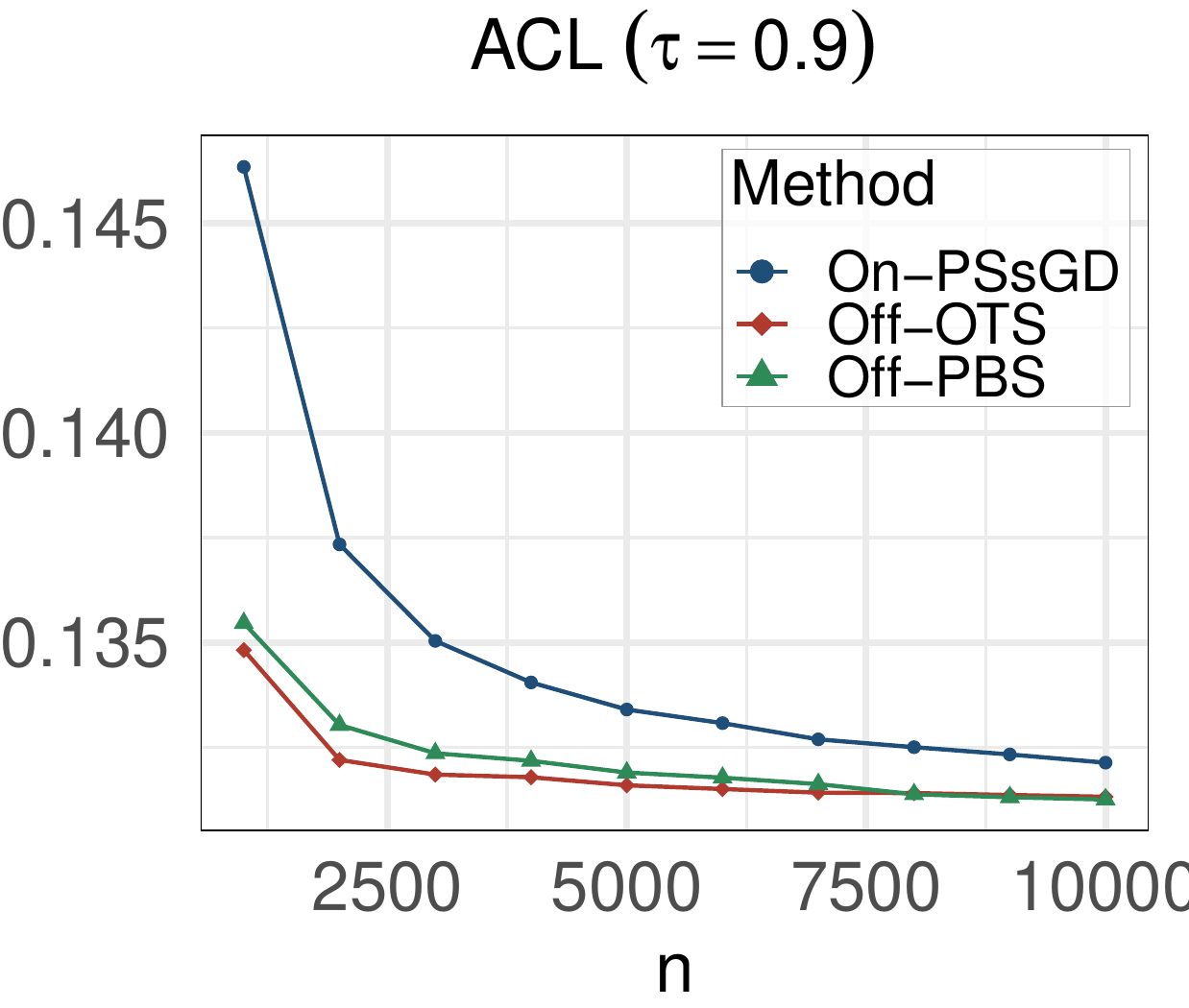}
\end{subfigure}
\caption{Estimation comparison under ALD errors in the simulation.}
\label{fig:sim_trends_ald}
\end{figure}

Figures \ref{fig:sim_trends_t3} and \ref{fig:sim_trends_ald} report the estimation comparison under Student-$t$ and asymmetric Laplace errors. For response prediction, the ACL curves of the On-PSsGD and the two offline methods, Off-OTS and Off-PBS, nearly coincide. For coefficient function estimation, the offline methods generally yield smaller MSEs, but the advantage is very slight. This indicates that, under the one-pass constraint, On-PSsGD attains response prediction performance close to that of the offline methods, whereas offline methods gain only a slight advantage in coefficient function recovery through repeated full-sample access. 

\begin{figure}[!t]
\centering
\begin{subfigure}{0.33\textwidth}
  \includegraphics[width=\textwidth]{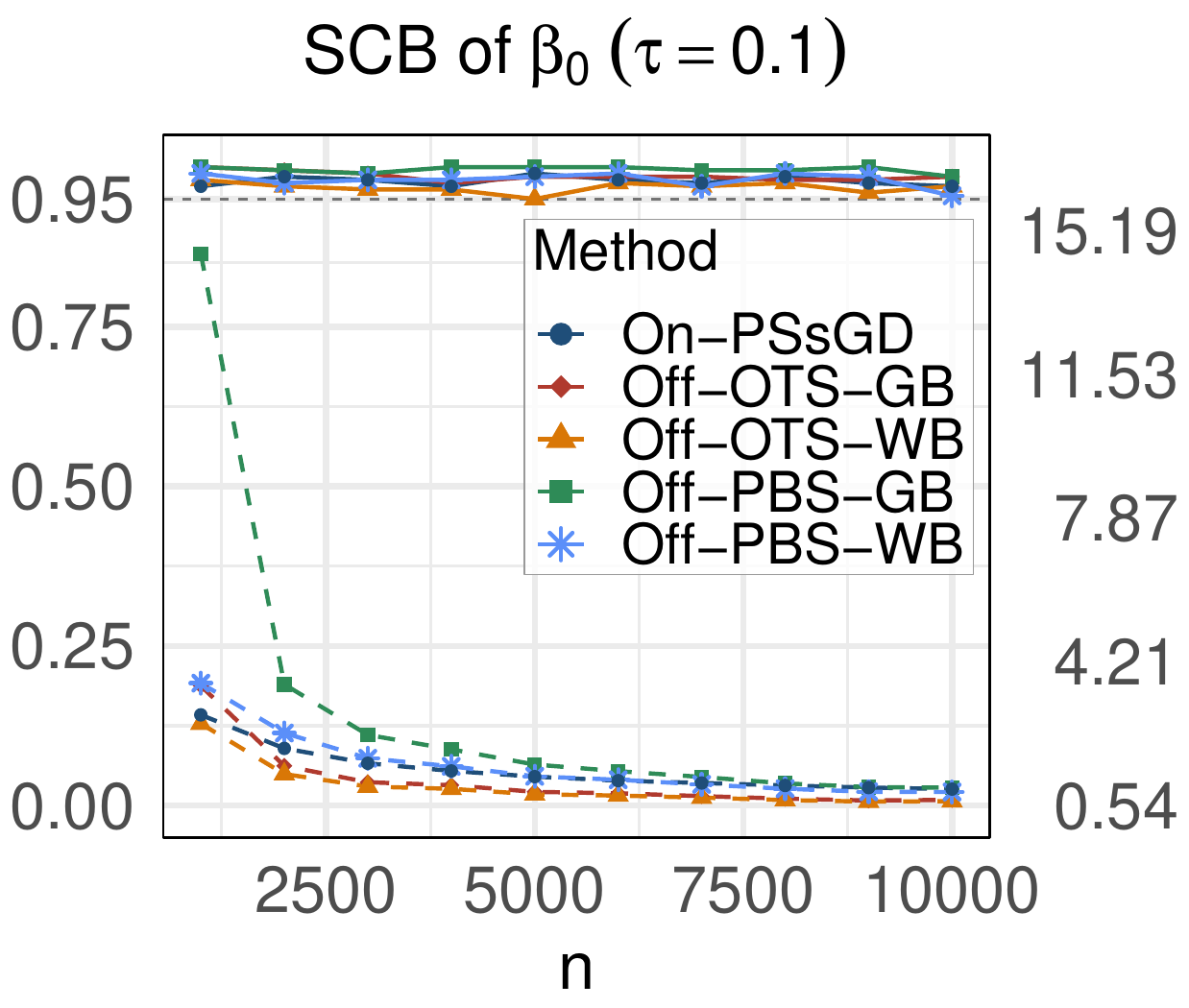}
\end{subfigure}\hfill
\begin{subfigure}{0.33\textwidth}
  \includegraphics[width=\textwidth]{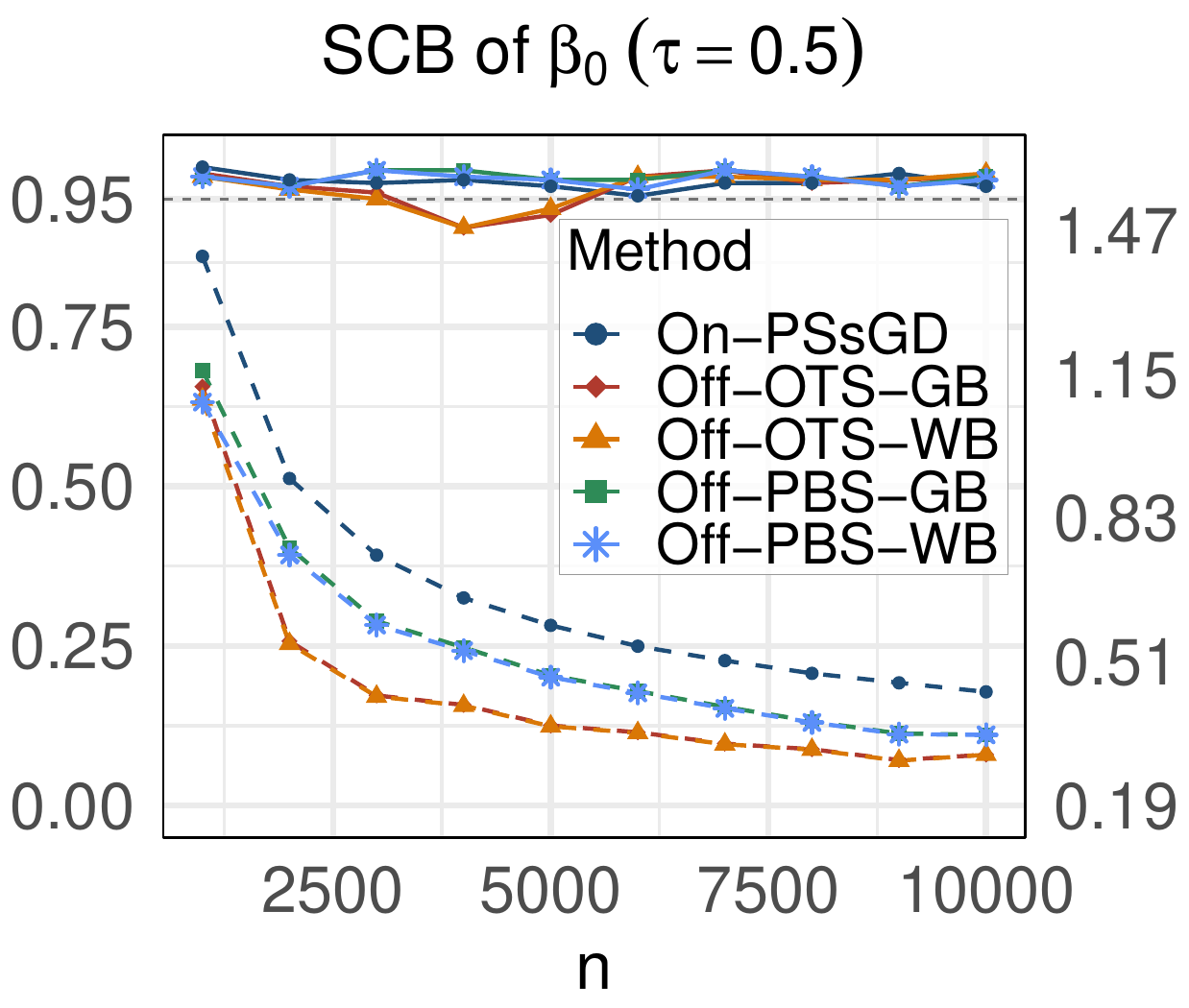}
\end{subfigure}\hfill
\begin{subfigure}{0.33\textwidth}
  \includegraphics[width=\textwidth]{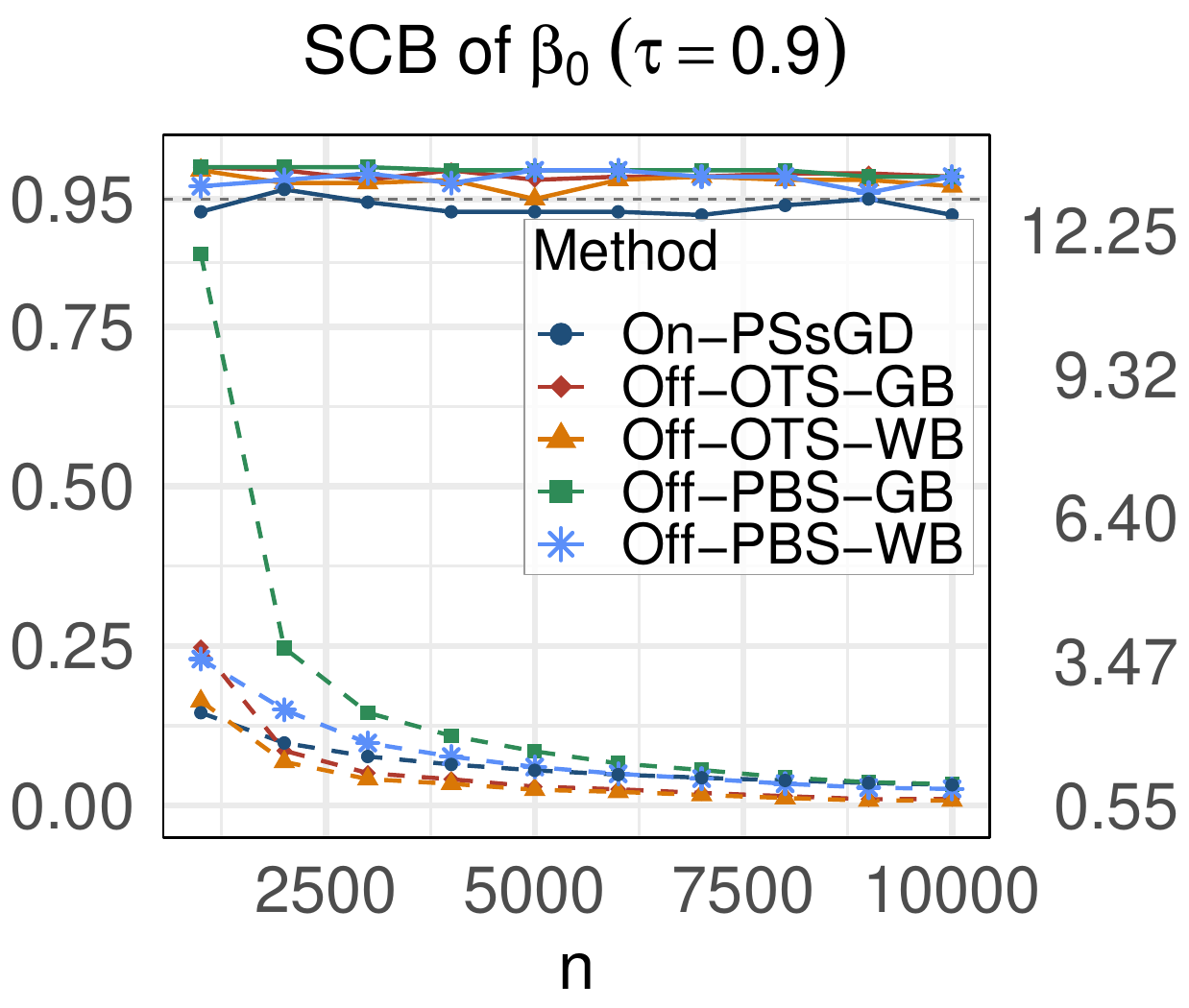}
\end{subfigure}

\smallskip
\begin{subfigure}{0.33\textwidth}
  \includegraphics[width=\textwidth]{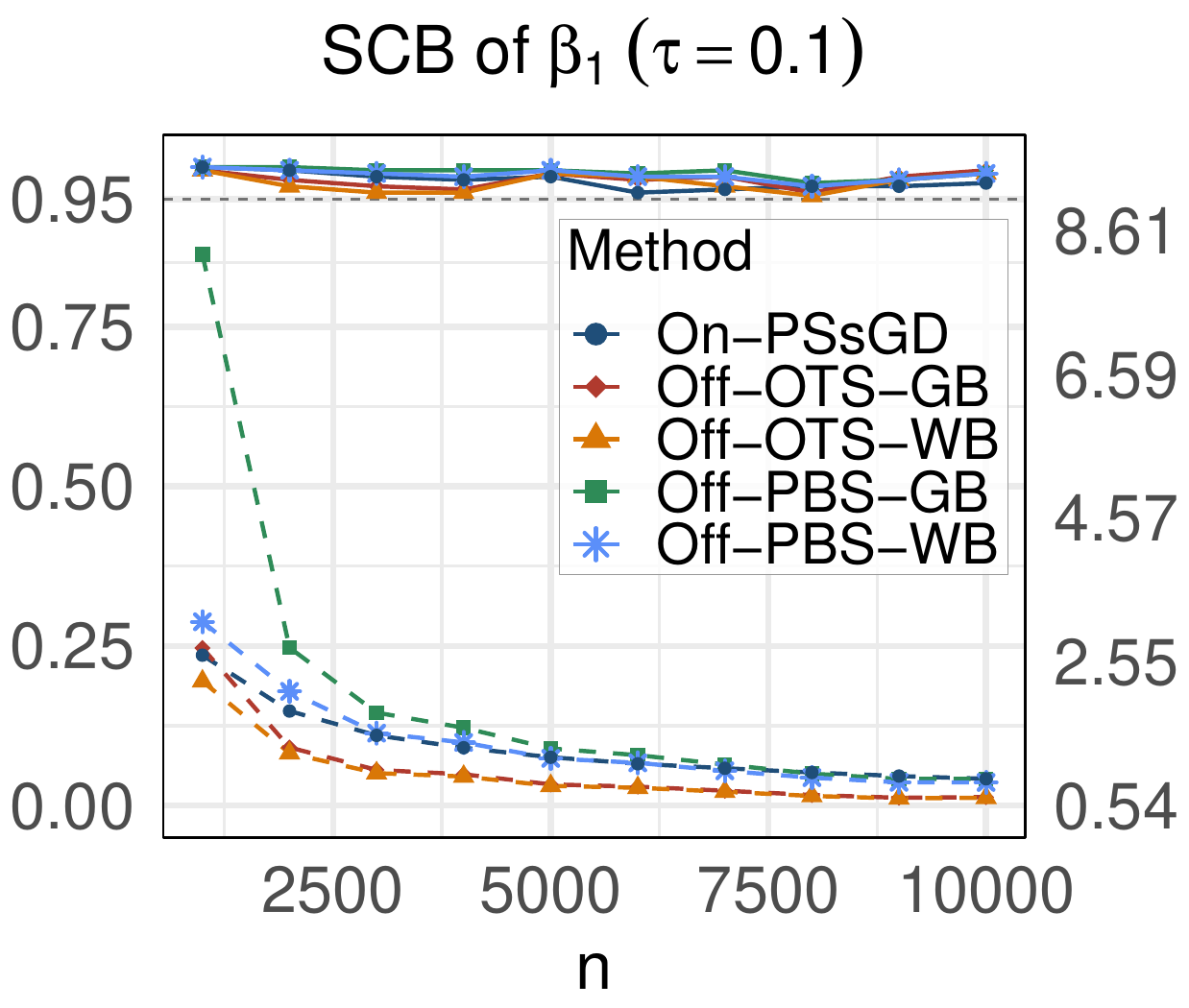}
\end{subfigure}\hfill
\begin{subfigure}{0.33\textwidth}
  \includegraphics[width=\textwidth]{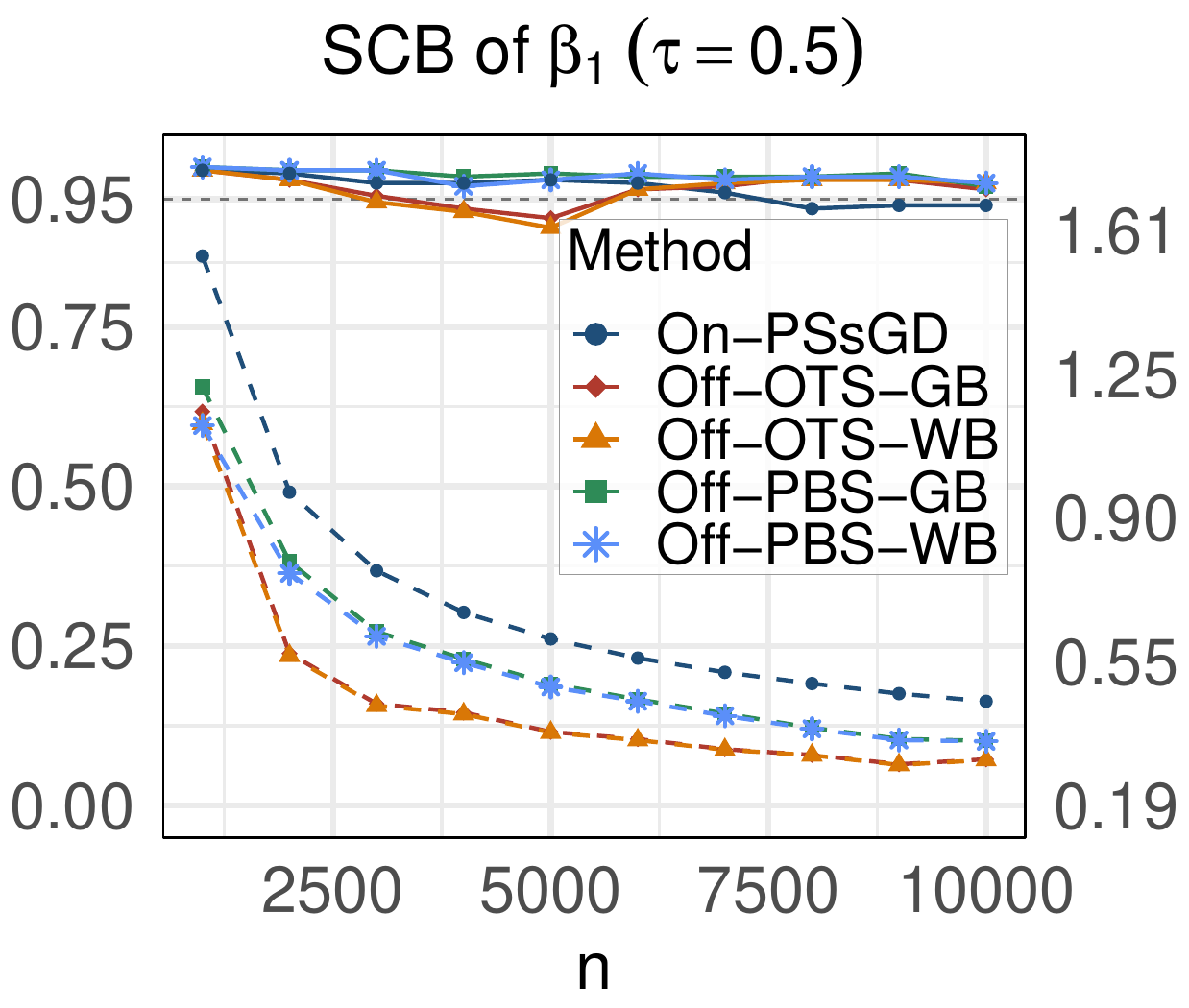}
\end{subfigure}\hfill
\begin{subfigure}{0.33\textwidth}
  \includegraphics[width=\textwidth]{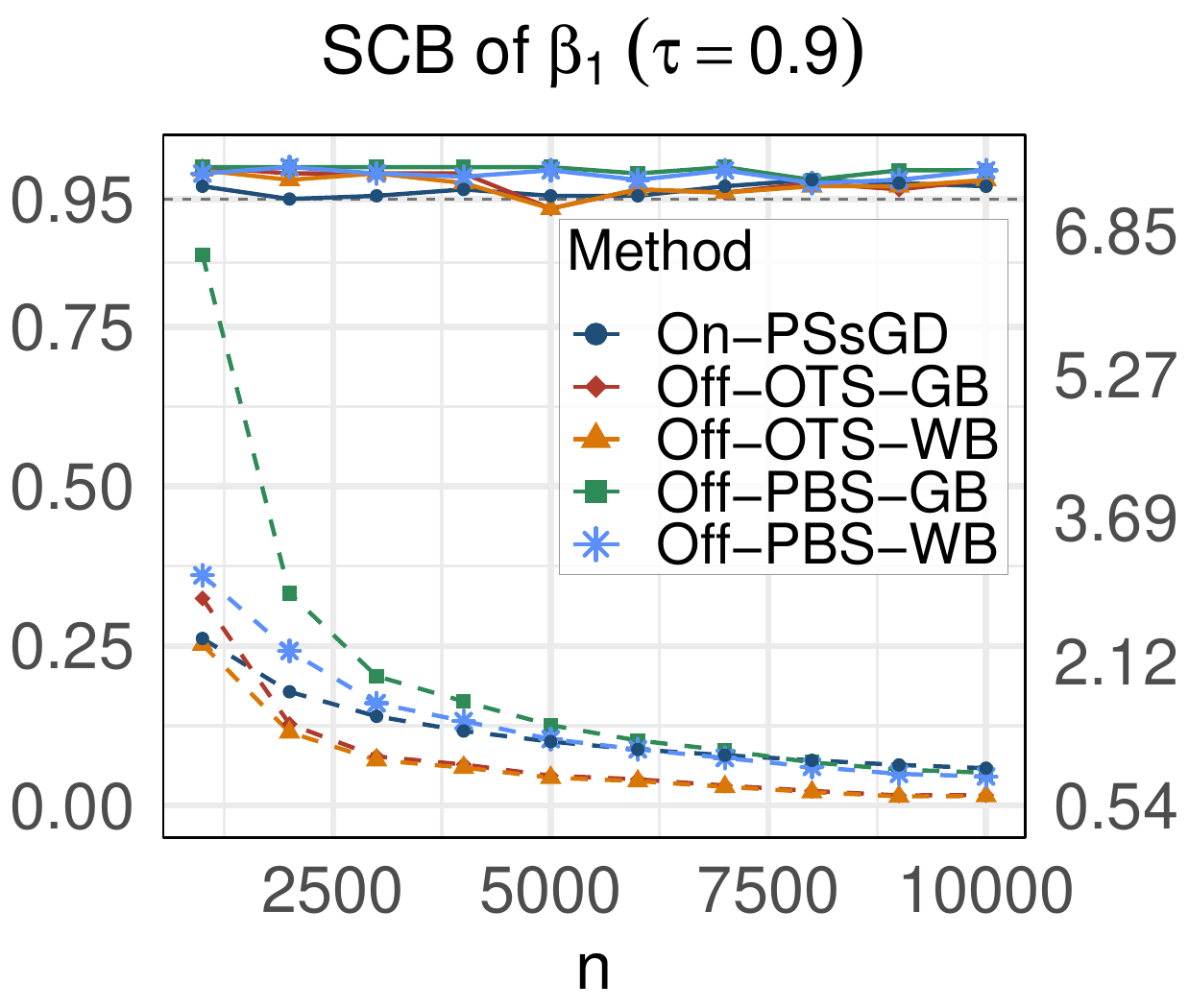}
\end{subfigure}

\smallskip
\begin{subfigure}{0.33\textwidth}
  \includegraphics[width=\textwidth]{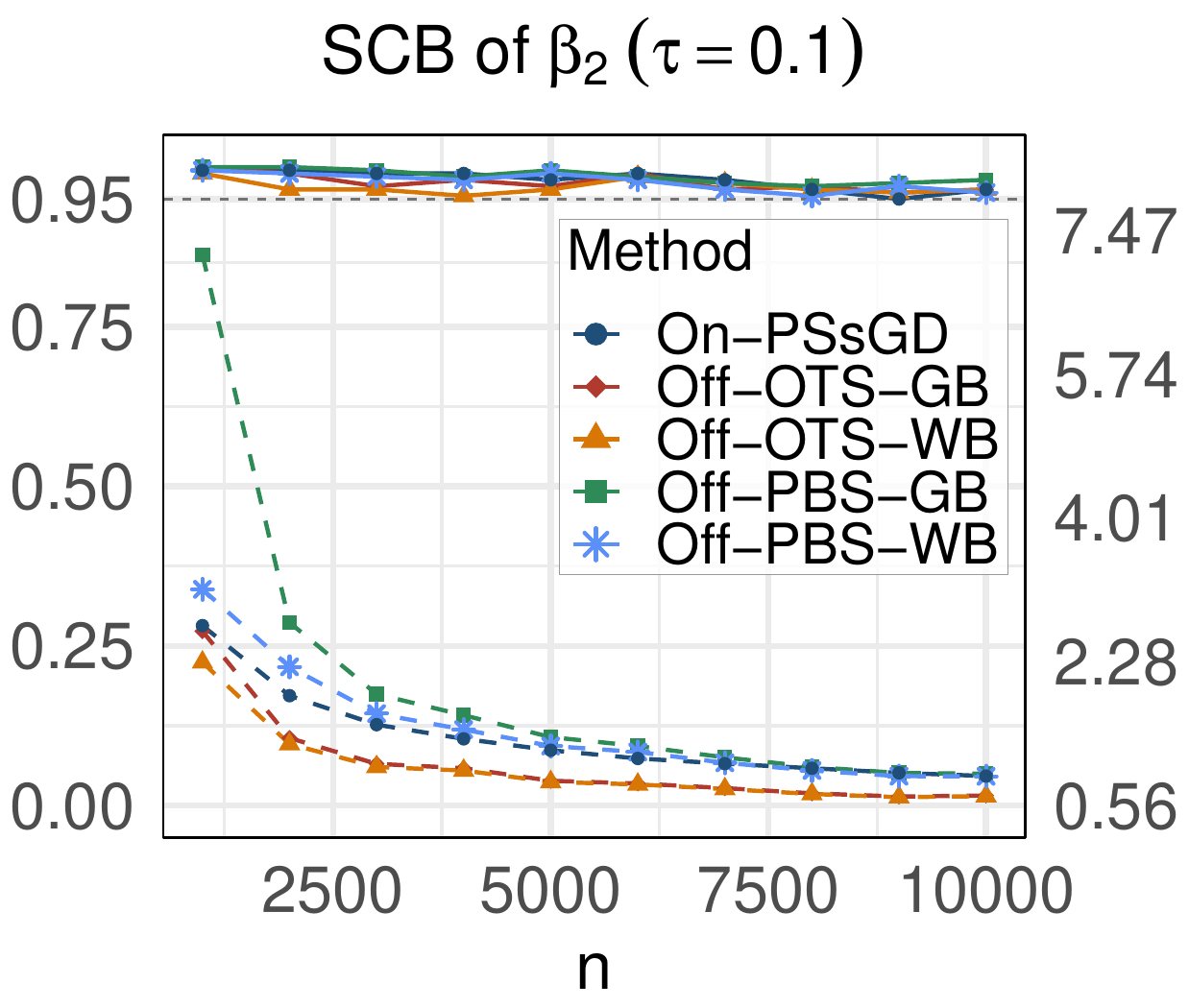}
\end{subfigure}\hfill
\begin{subfigure}{0.33\textwidth}
  \includegraphics[width=\textwidth]{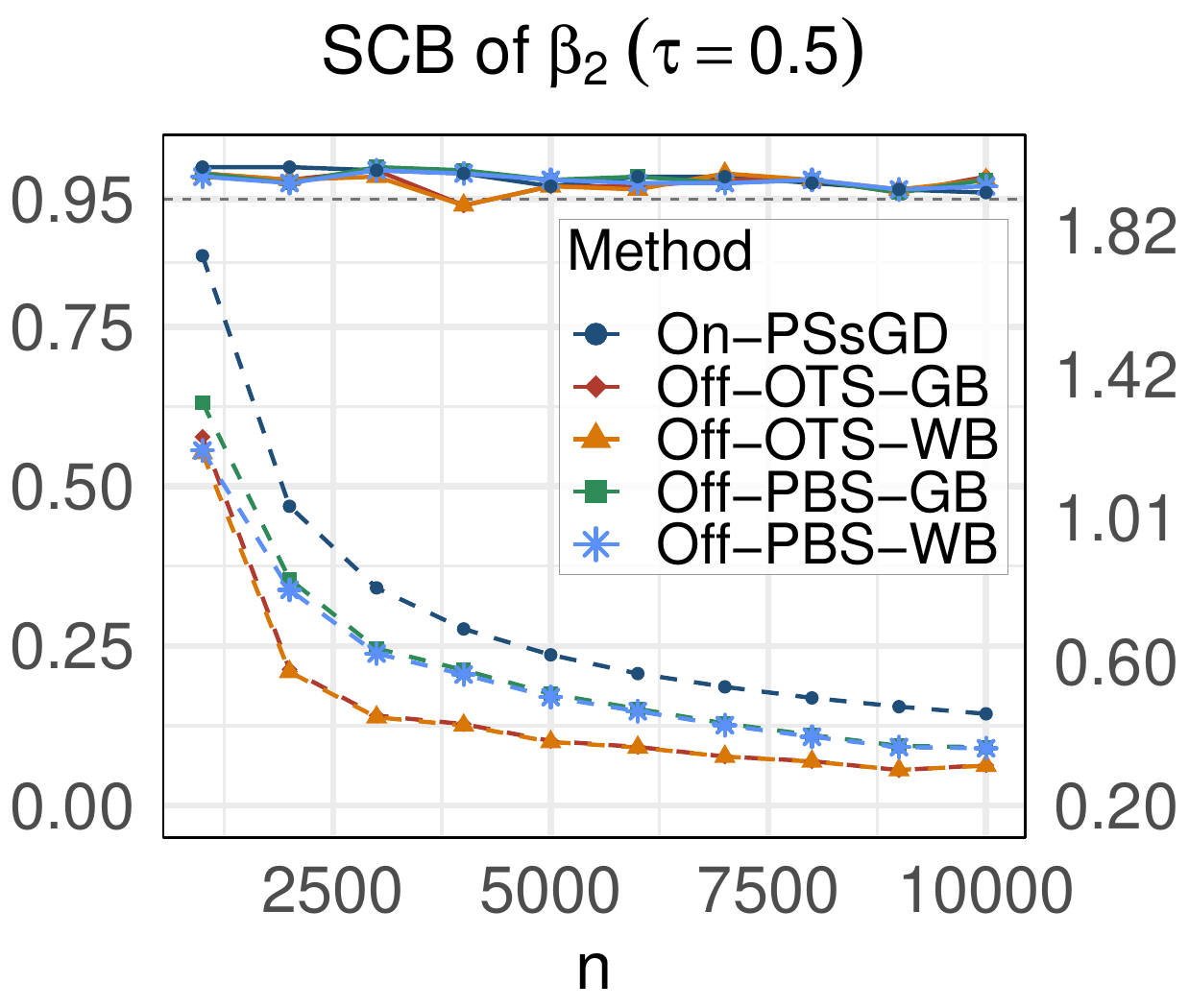}
\end{subfigure}\hfill
\begin{subfigure}{0.33\textwidth}
  \includegraphics[width=\textwidth]{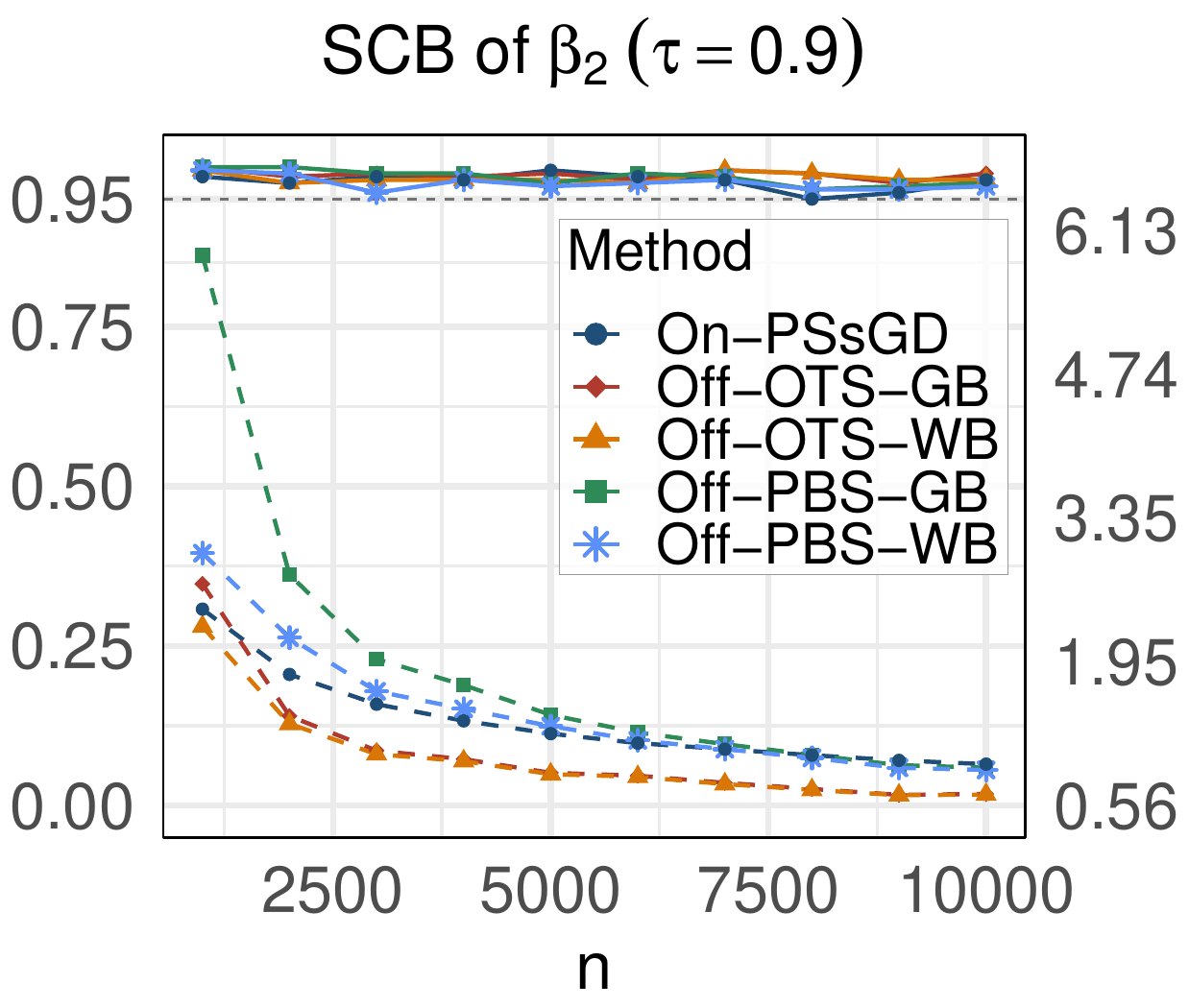}
\end{subfigure}
\caption{Simultaneous inference results under $t(3)$ errors in the simulation. Solid lines report ESCP on the left axis, while dashed lines report ABW on the right axis.}
\label{fig:inference_escp_t3}
\end{figure}

\begin{figure}[!t]
\centering
\begin{subfigure}{0.33\textwidth}
  \includegraphics[width=\textwidth]{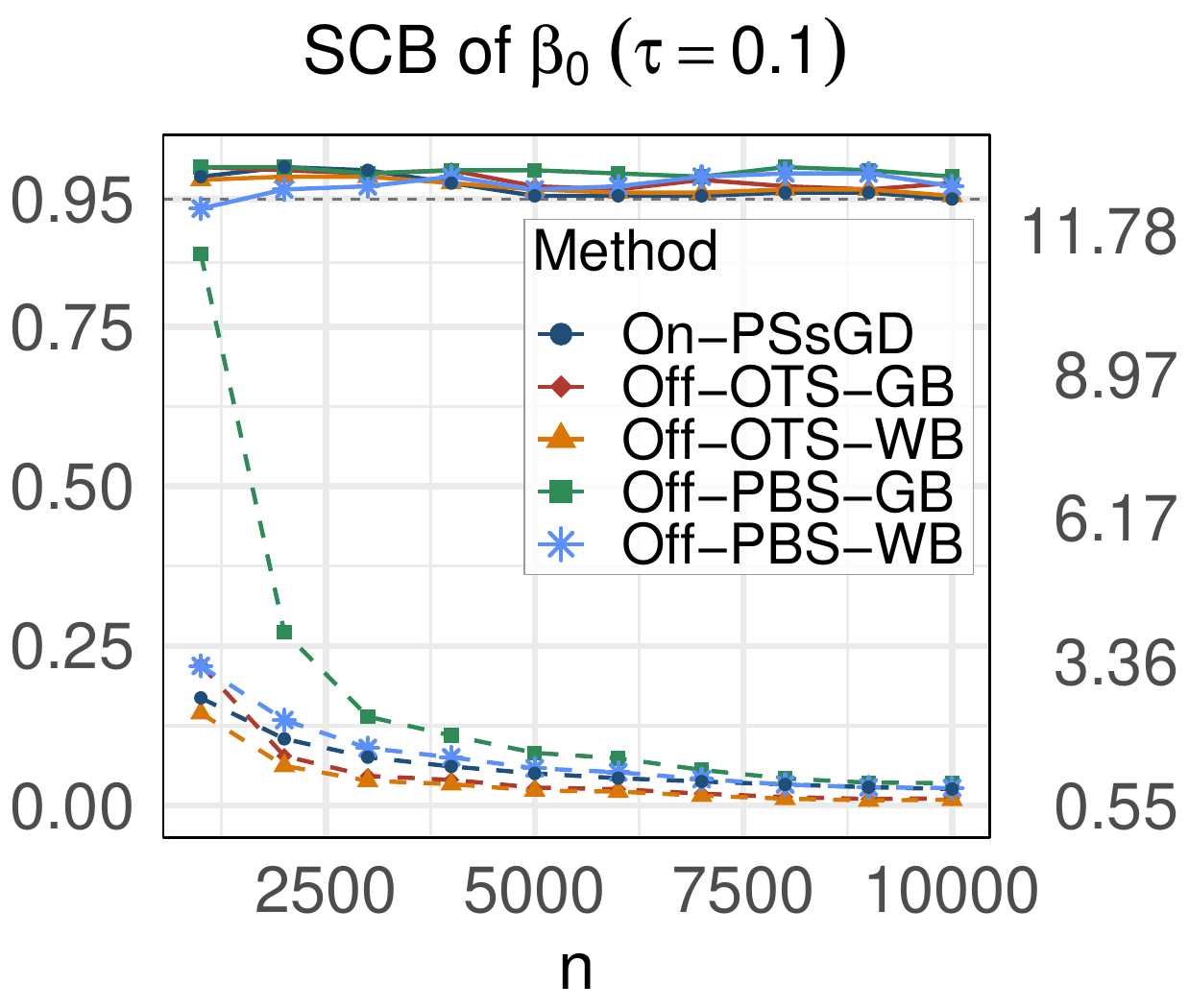}
\end{subfigure}\hfill
\begin{subfigure}{0.33\textwidth}
  \includegraphics[width=\textwidth]{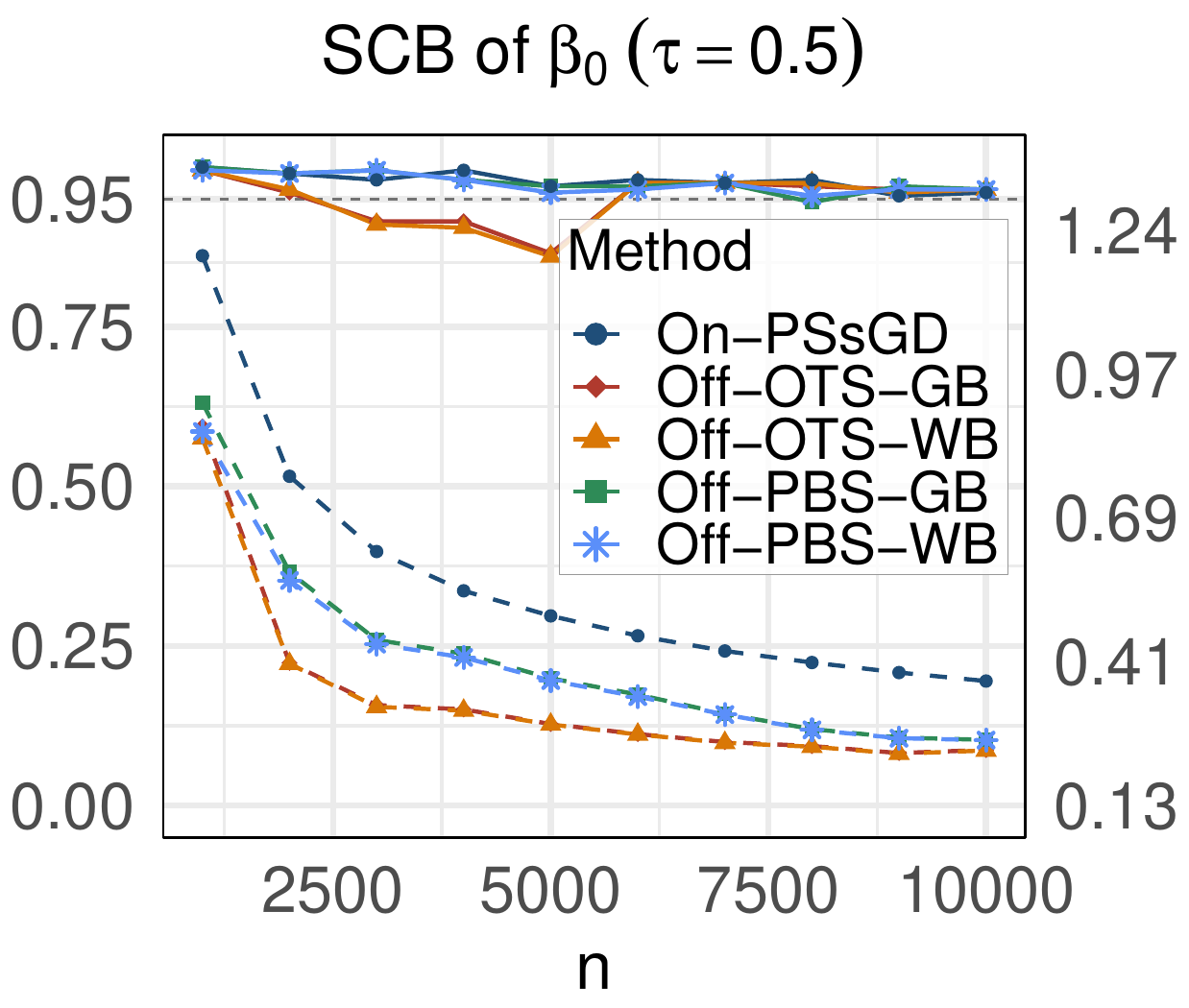}
\end{subfigure}\hfill
\begin{subfigure}{0.33\textwidth}
  \includegraphics[width=\textwidth]{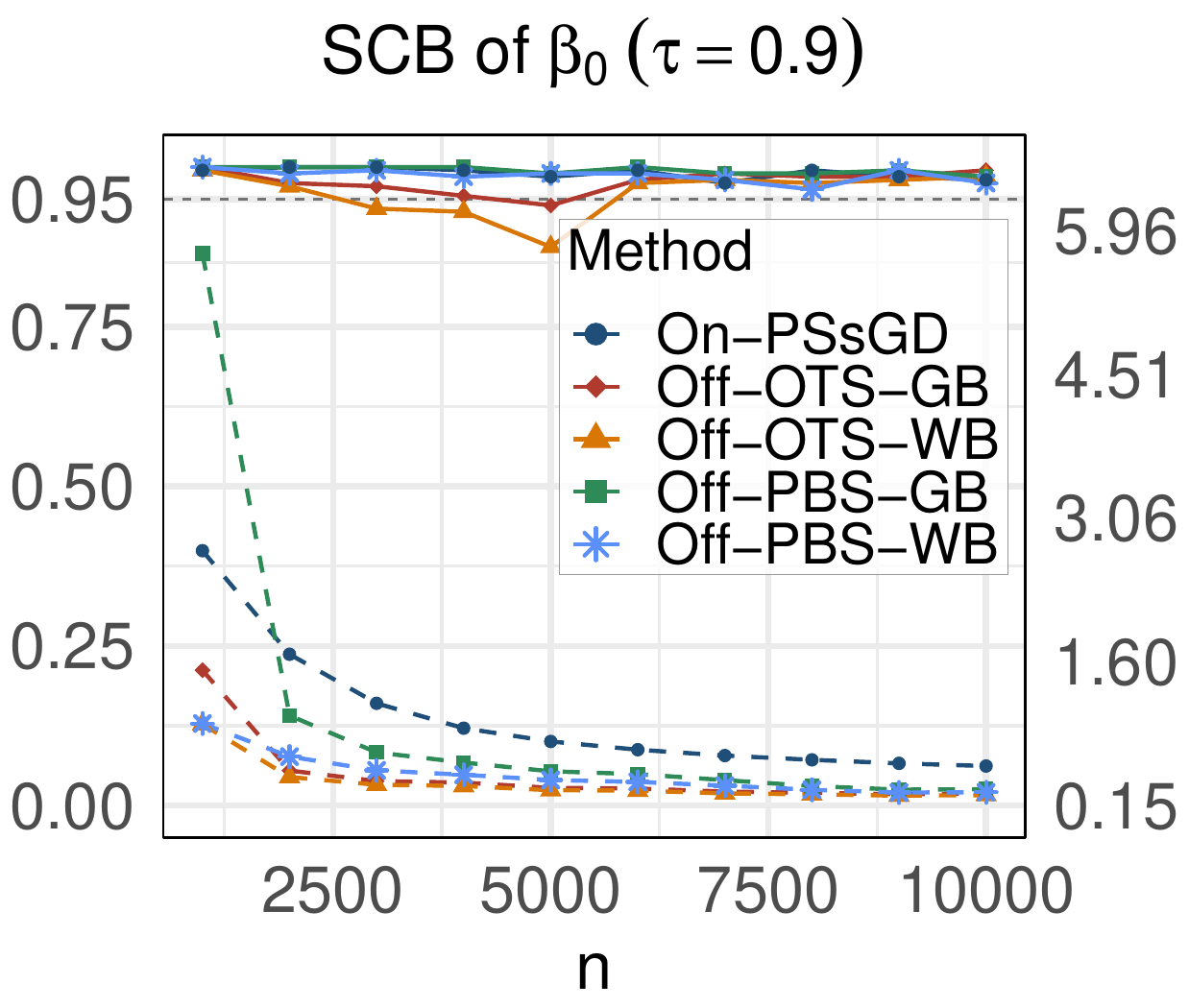}
\end{subfigure}

\smallskip
\begin{subfigure}{0.33\textwidth}
  \includegraphics[width=\textwidth]{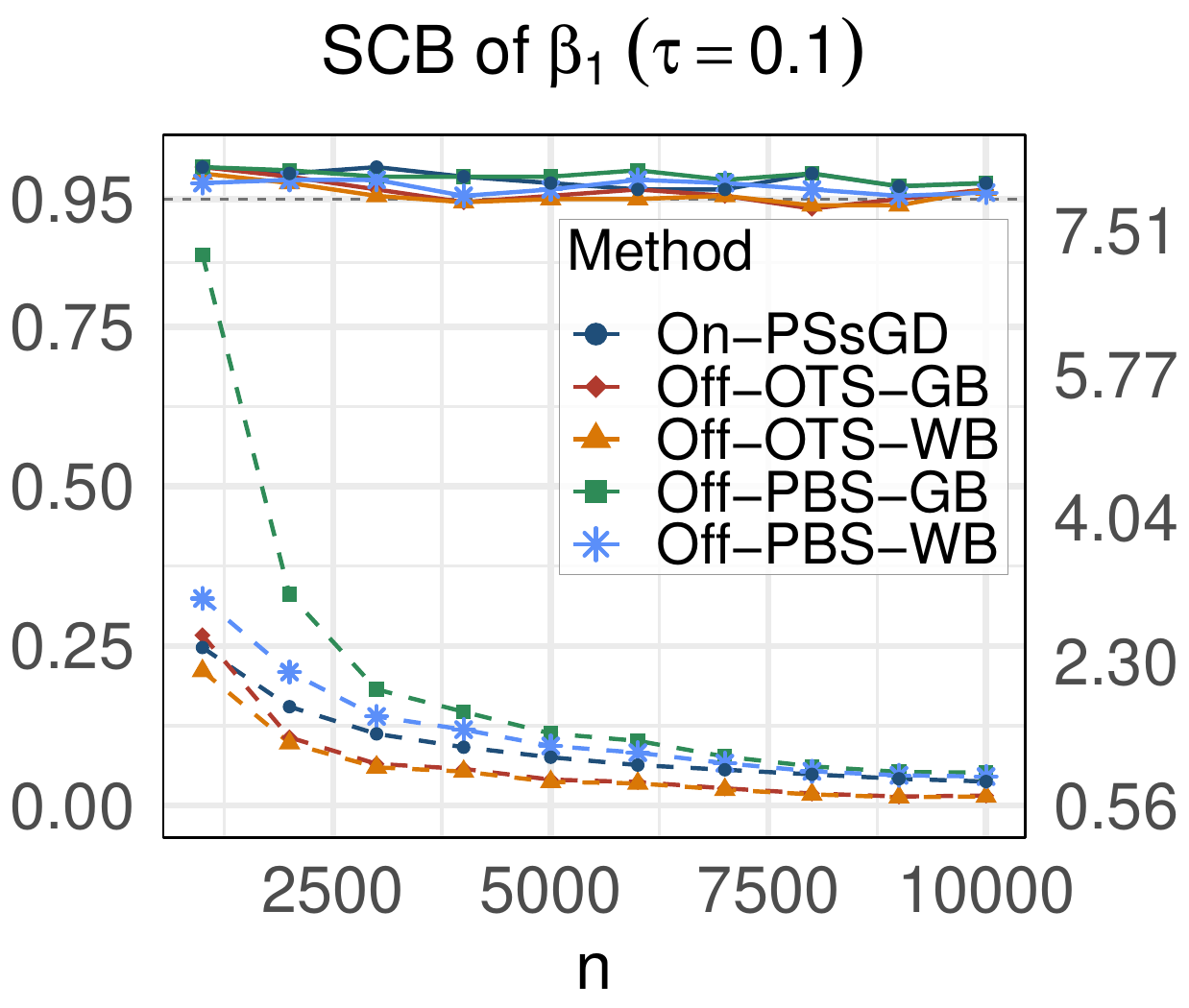}
\end{subfigure}\hfill
\begin{subfigure}{0.33\textwidth}
  \includegraphics[width=\textwidth]{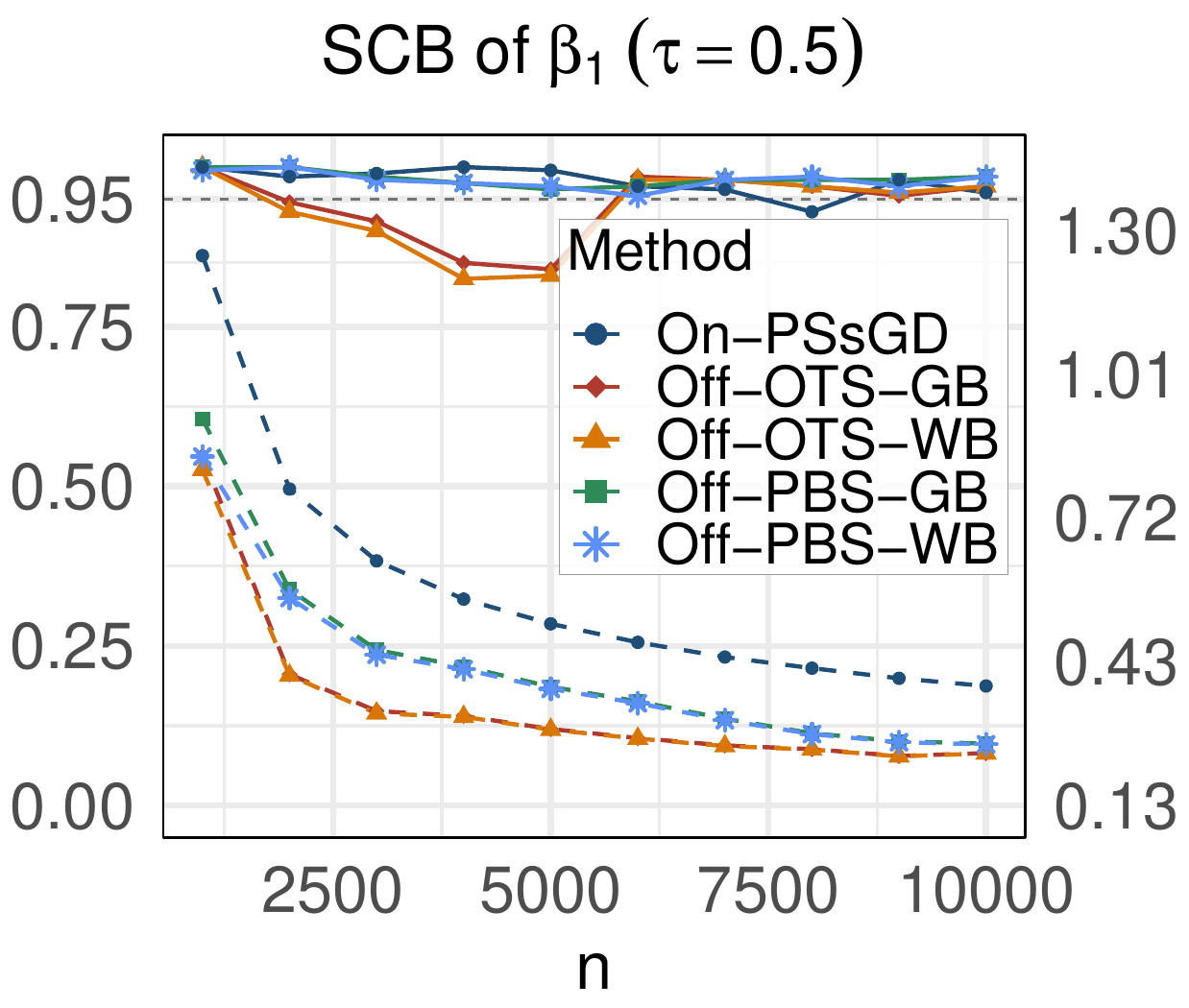}
\end{subfigure}\hfill
\begin{subfigure}{0.33\textwidth}
  \includegraphics[width=\textwidth]{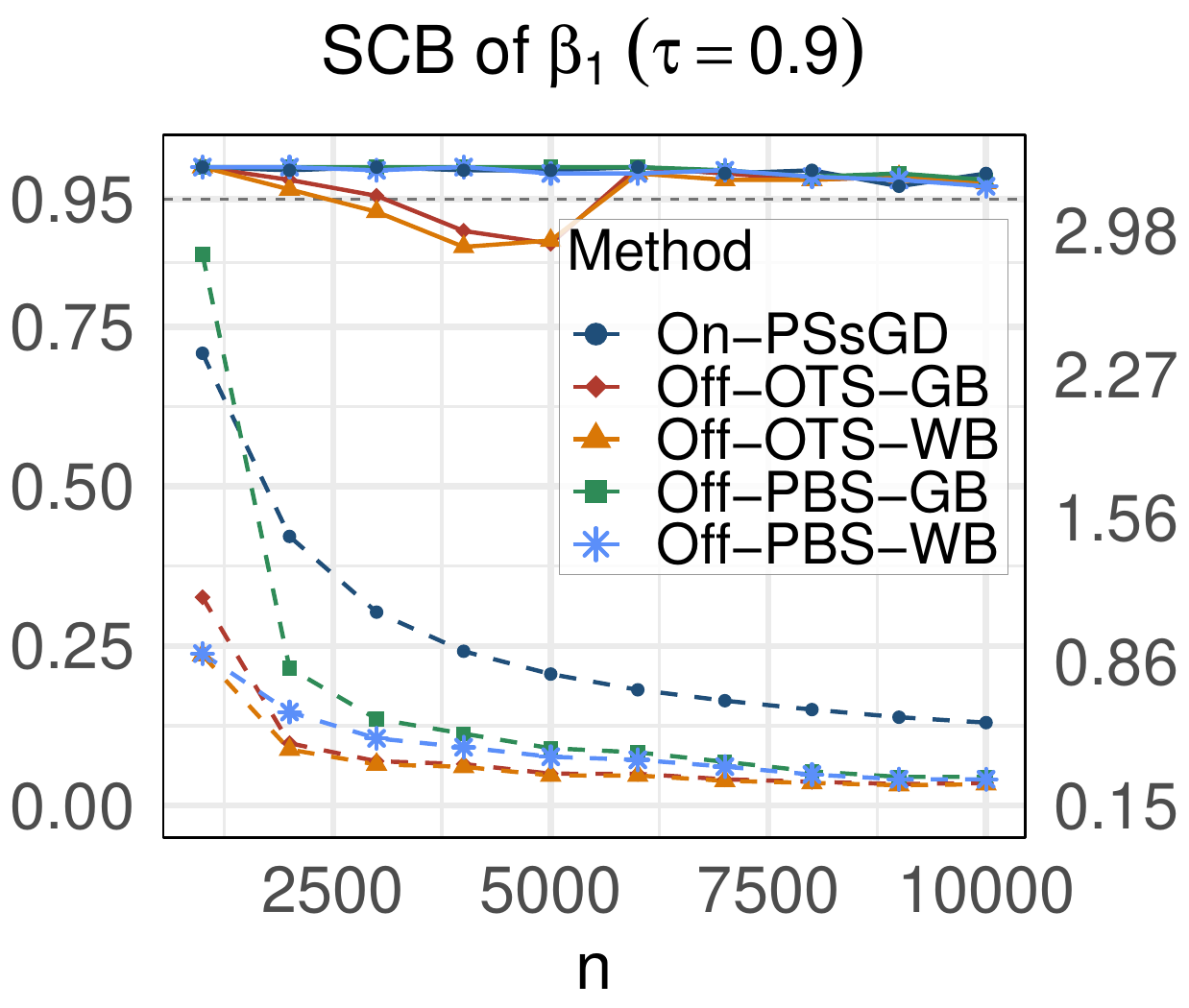}
\end{subfigure}

\smallskip
\begin{subfigure}{0.33\textwidth}
  \includegraphics[width=\textwidth]{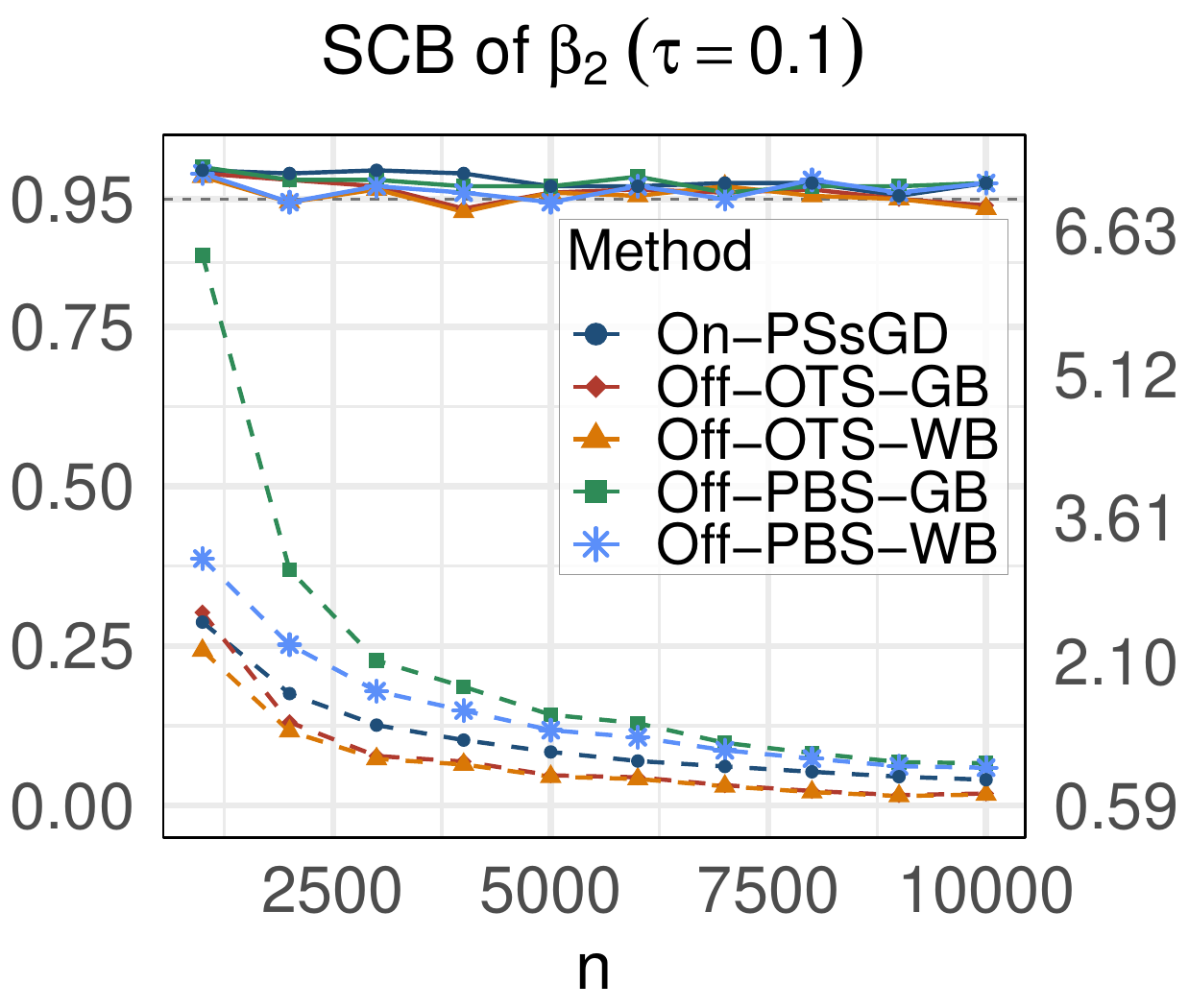}
\end{subfigure}\hfill
\begin{subfigure}{0.33\textwidth}
  \includegraphics[width=\textwidth]{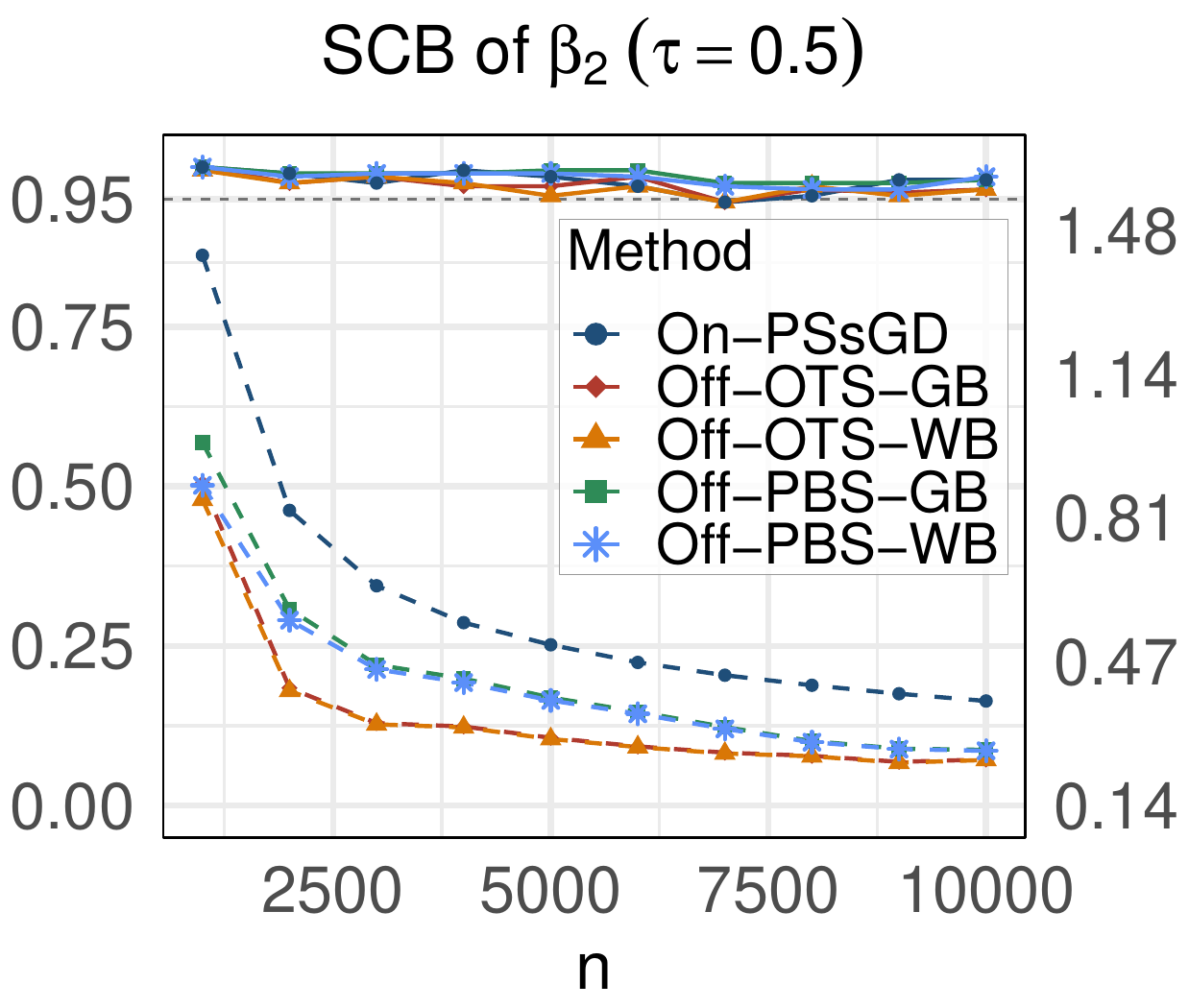}
\end{subfigure}\hfill
\begin{subfigure}{0.33\textwidth}
  \includegraphics[width=\textwidth]{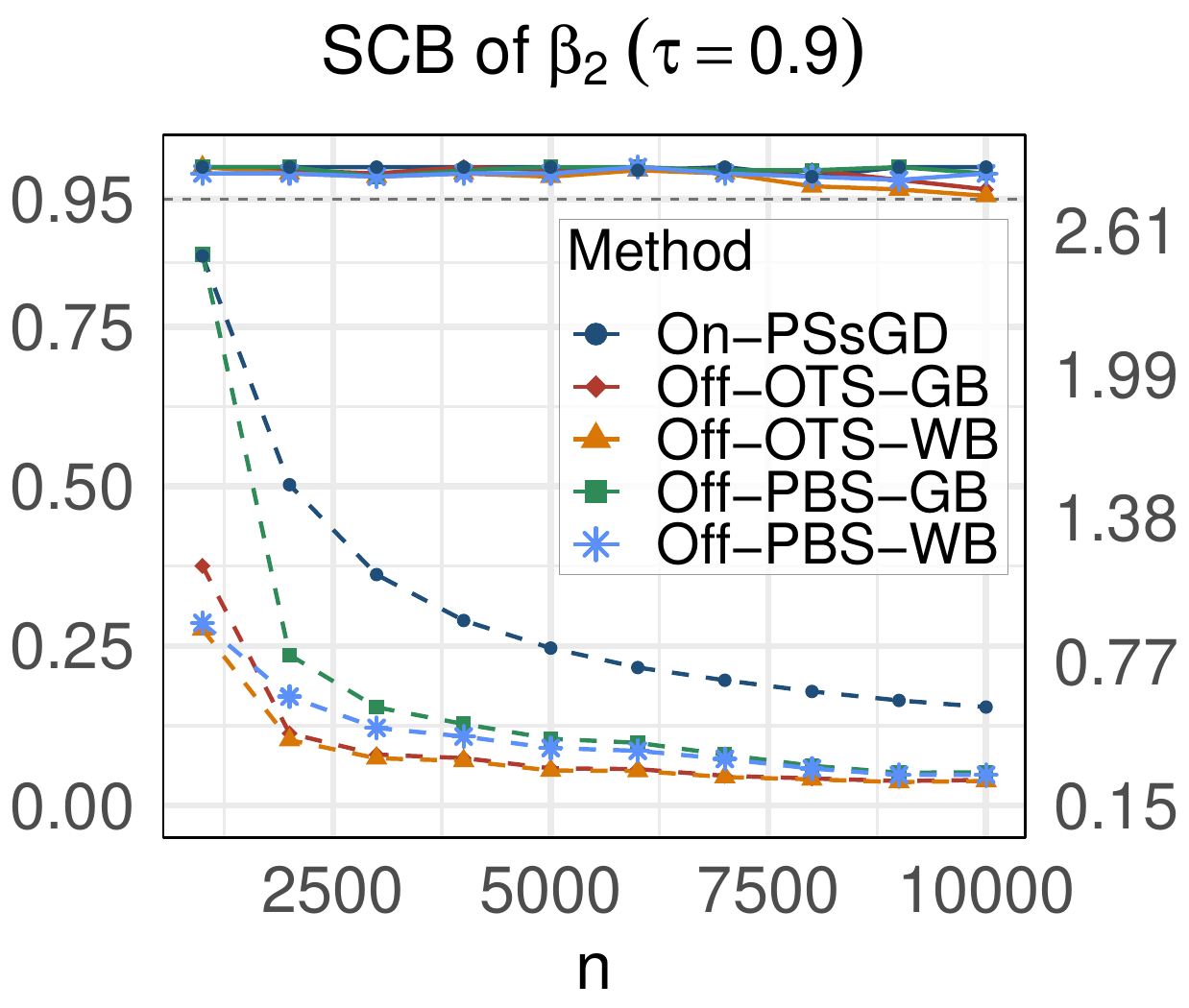}
\end{subfigure}
\caption{Simultaneous inference results under ALD errors in the simulation. Solid lines report ESCP on the left axis, while dashed lines report ABW on the right axis.}
\label{fig:inference_escp_ald}
\end{figure}

Figures \ref{fig:inference_escp_t3} and \ref{fig:inference_escp_ald} report the SCB results under Student-$t$ and ALD errors, respectively; the corresponding PCI results are provided in the supplementary material. Under Student-$t$ errors, the ESCP of On-PSsGD is slightly conservative in small samples but gradually approaches $95\%$ as the sample size increases. Off-OTS-GB/WB shows slight undercoverage in some moderate-sample cases, although its ABW is the smallest in most cases; in some small-sample cases, Off-PBS-GB/WB has a markedly larger ABW. Under ALD errors, On-PSsGD generally exhibits more stable coverage and remains close to the nominal level. In some small-sample cases, Off-PBS-GB/WB produces a markedly larger ABW, and in some moderate-sample cases, Off-OTS-GB/WB exhibits pronounced undercoverage. Overall, On-PSsGD shows more stable coverage behavior as the sample size varies and achieves effective online uncertainty quantification at the cost of a modest increase in ABW.

\begin{figure}[!t]
\centering
\begin{subfigure}{0.3\textwidth}
 \includegraphics[width=\textwidth]{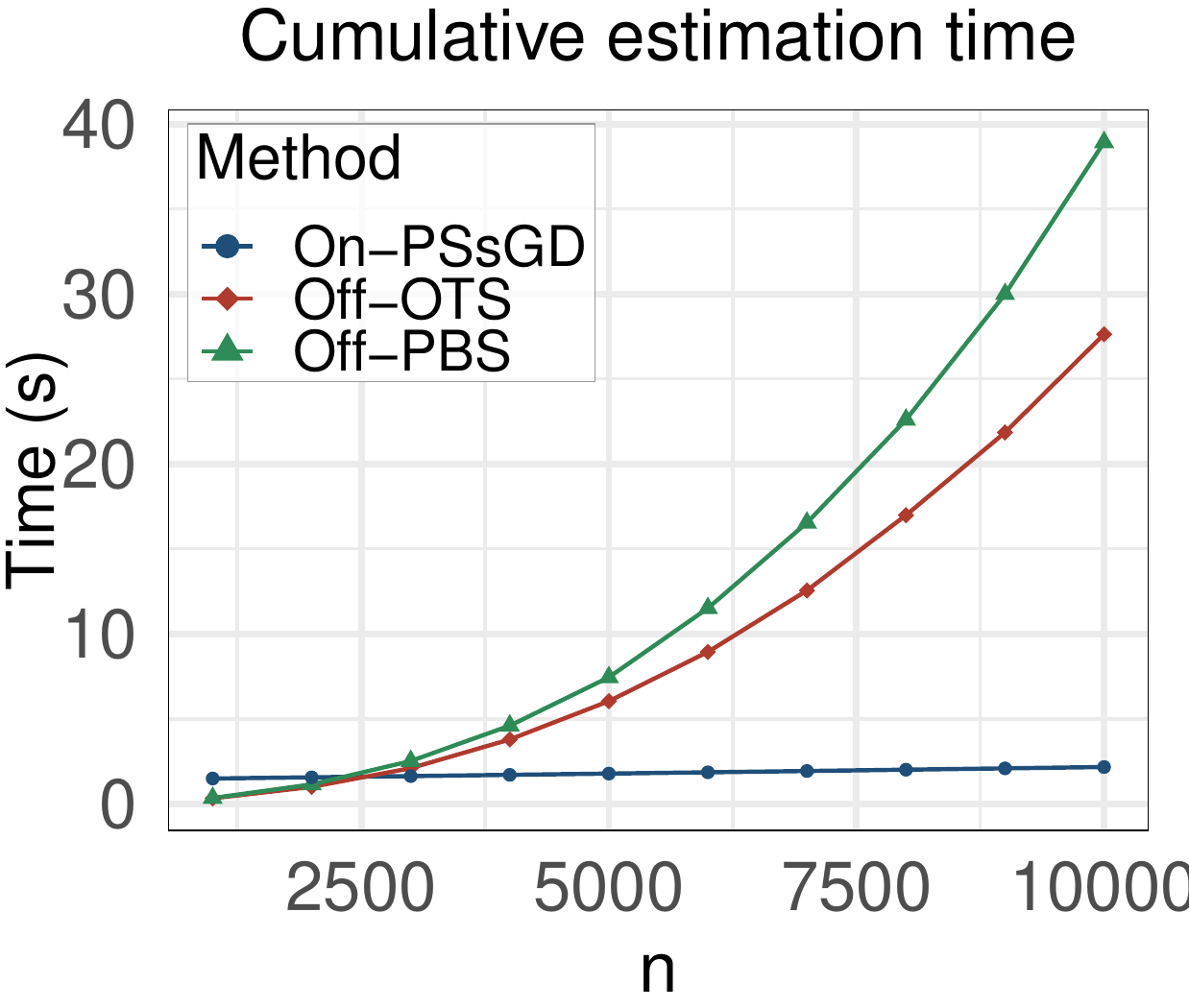}
\end{subfigure}
\hspace{{0.02\textwidth}}
\begin{subfigure}{0.3\textwidth}
 \includegraphics[width=\textwidth]{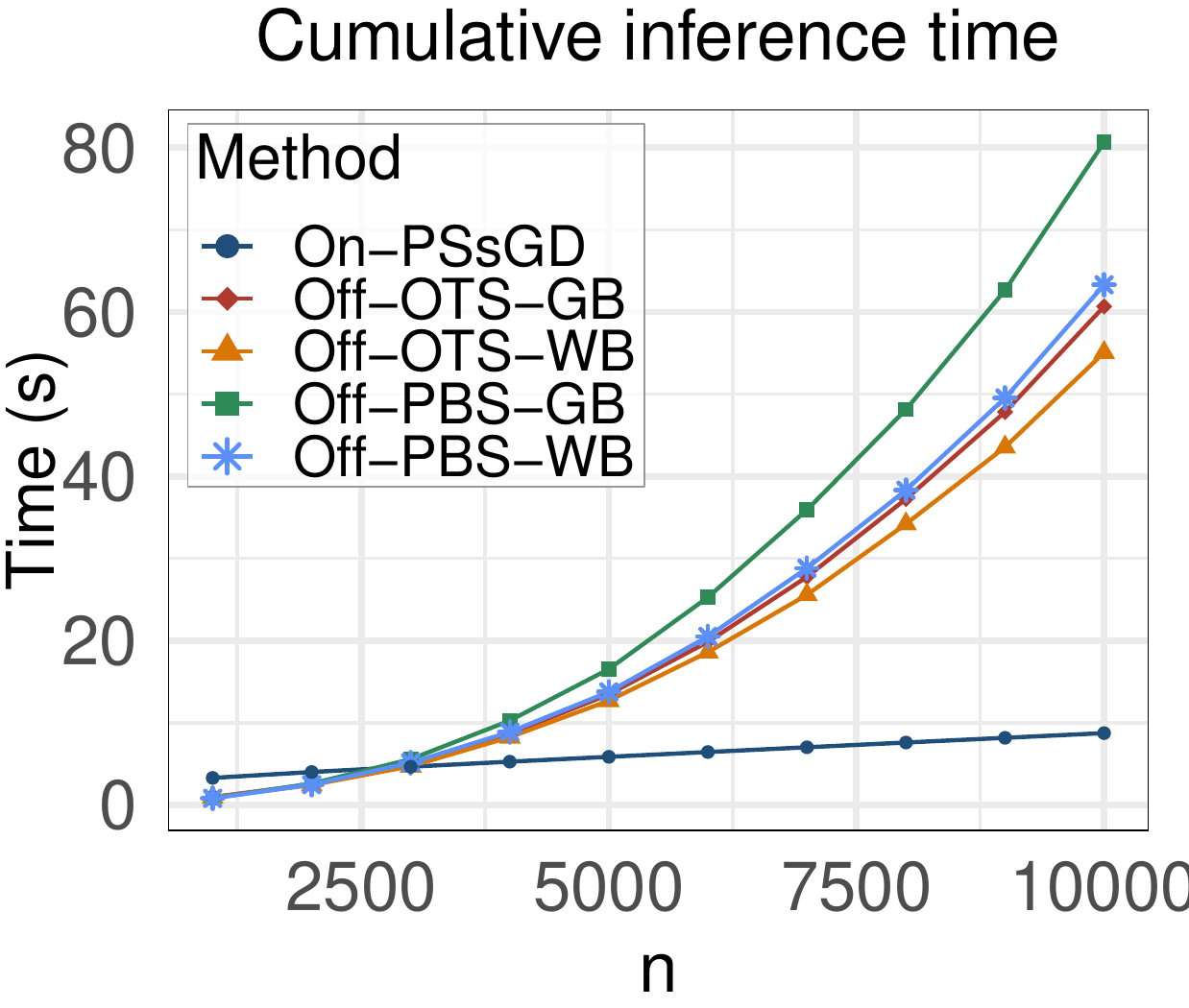}
\end{subfigure}
\caption{Cumulative computation time (in seconds) comparison in the simulation.}
\label{fig:sim_time}
\end{figure}

Figure \ref{fig:sim_time} reports the cumulative estimation and inference times of the methods. Since the online cost includes joint CV, On-PSsGD incurs relatively high initial computational overhead; as the data stream grows, its computational advantage gradually emerges and expands. In contrast, even with parallel computation, offline methods must repeatedly perform full-sample fitting and reconstruct bootstrap regions; consequently, their cumulative times grow rapidly with data size. The proposed method thus achieves online estimation and inference with substantially faster computation and comparable accuracy, demonstrating its practical value for large-scale online data analysis. Simulation results under other errors are provided in the supplementary material and lead to similar conclusions.

\section{Applications}\label{S6}

In this section, we illustrate the proposed online methods using the Seoul bike-sharing demand dataset, publicly available at \url{https://archive.ics.uci.edu/ml/datasets/Seoul+Bike+Sharing+Demand}. The dataset was collected continuously from December 2017 to November 2018 and contains 8,760 hourly observations. We take the hourly count of rented bikes as the response and the hour of the day scaled to $(0,1)$ as the design variable. Because transportation demand depends primarily on weather conditions, we include the following hourly weather covariates: (1) Temperature ($^{\circ}$C); (2) Humidity ($\%$); (3) Wind Speed (m/s); (4) Visibility (m); (5) Dew Point Temperature ($^{\circ}$C); and (6) Solar Radiation ($\mathrm{MJ}/m^2$). The data stream consists of observations from December 2017 to October 2018, divided into ten batches, with the first two months combined into $n_0$ for CV tuning of the online methods and November 2018 held out as the test set. We consider quantiles $\tau\in \{0.1,0.5,0.9\}$ to examine the weather-demand relationship across the conditional distribution of hourly rental counts and identify different demand states.

We consider an additional online linear benchmark, the online smoothed linear quantile regression (On-SLQR) estimator of \citet{xie2025statistical}, applied to the same Seoul bike-sharing data with the six weather factors and the hour of the day as linear regressors, providing a directly comparable benchmark. Table \ref{tab:seoul_terminal} reports the terminal ACL and cumulative computation time in seconds for each method. Relative to On-USsGD, On-PSsGD improves the ACL at every quantile, most notably at the lower tail and clearly at the upper tail, indicating that projection stabilizes tail fitting on this dataset at a modest additional cost. On-USsGD and On-SLQR are slightly cheaper than On-PSsGD; moreover, On-SLQR attains lower-tail performance nearly on par with On-PSsGD. However, at the median and upper tail, On-PSsGD yields a clearly lower ACL, suggesting that the varying-coefficient specification captures heterogeneity that the linear specification misses. Compared with the two offline methods, On-PSsGD attains comparable ACL at the lower and median quantiles and a modest accuracy gap at the upper tail, while requiring far less computation time.

\begin{table}[!t]
  \centering
  \caption{Comparison of online and offline methods for the Seoul bike-sharing data.}
  \label{tab:seoul_terminal}
  \resizebox{0.75\textwidth}{!}{%
  \begin{tabular}{lcccccc}
    \toprule
     & $\tau$ & On-PSsGD & On-USsGD & On-SLQR & Off-OTS & Off-PBS \\
    \midrule
     & $0.1$ & 0.098 & 0.630 & 0.102 & 0.104 & 0.103 \\
    \cmidrule(lr){2-7}
    ACL & $0.5$ & 0.213 & 0.217 & 0.253 & 0.221 & 0.220 \\
    \cmidrule(lr){2-7}
     & $0.9$ & 0.092 & 0.113 & 0.147 & 0.085 & 0.077 \\
    \midrule
    Time & & 5.544 & 3.719 & 3.795 & 60.71 & 49.55 \\
    \bottomrule
  \end{tabular}
  }
\end{table}

\begin{figure}[!t]
\centering
\begin{subfigure}{0.24\textwidth}
 \includegraphics[width=\textwidth]{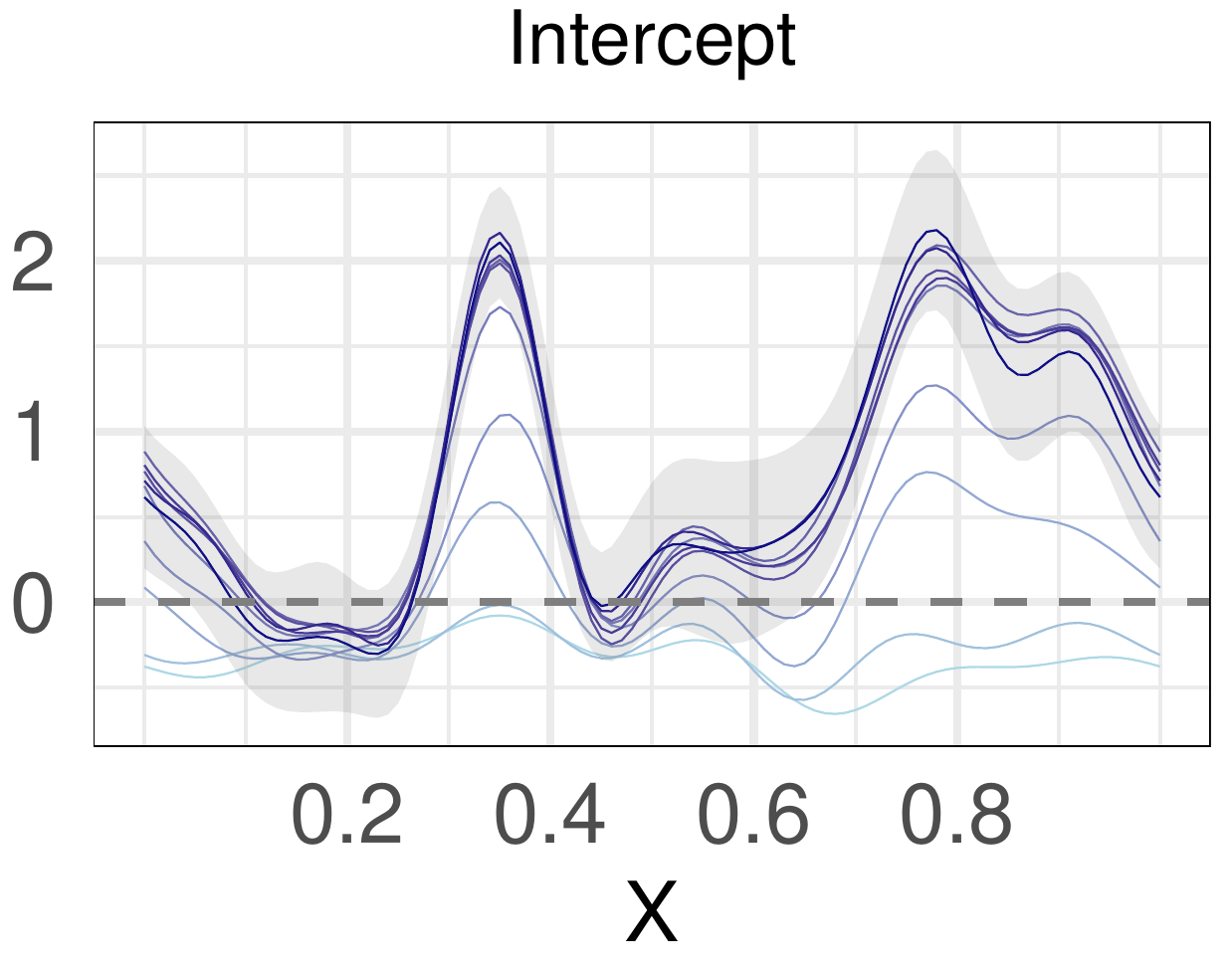}
\end{subfigure}\hfill
\begin{subfigure}{0.24\textwidth}
 \includegraphics[width=\textwidth]{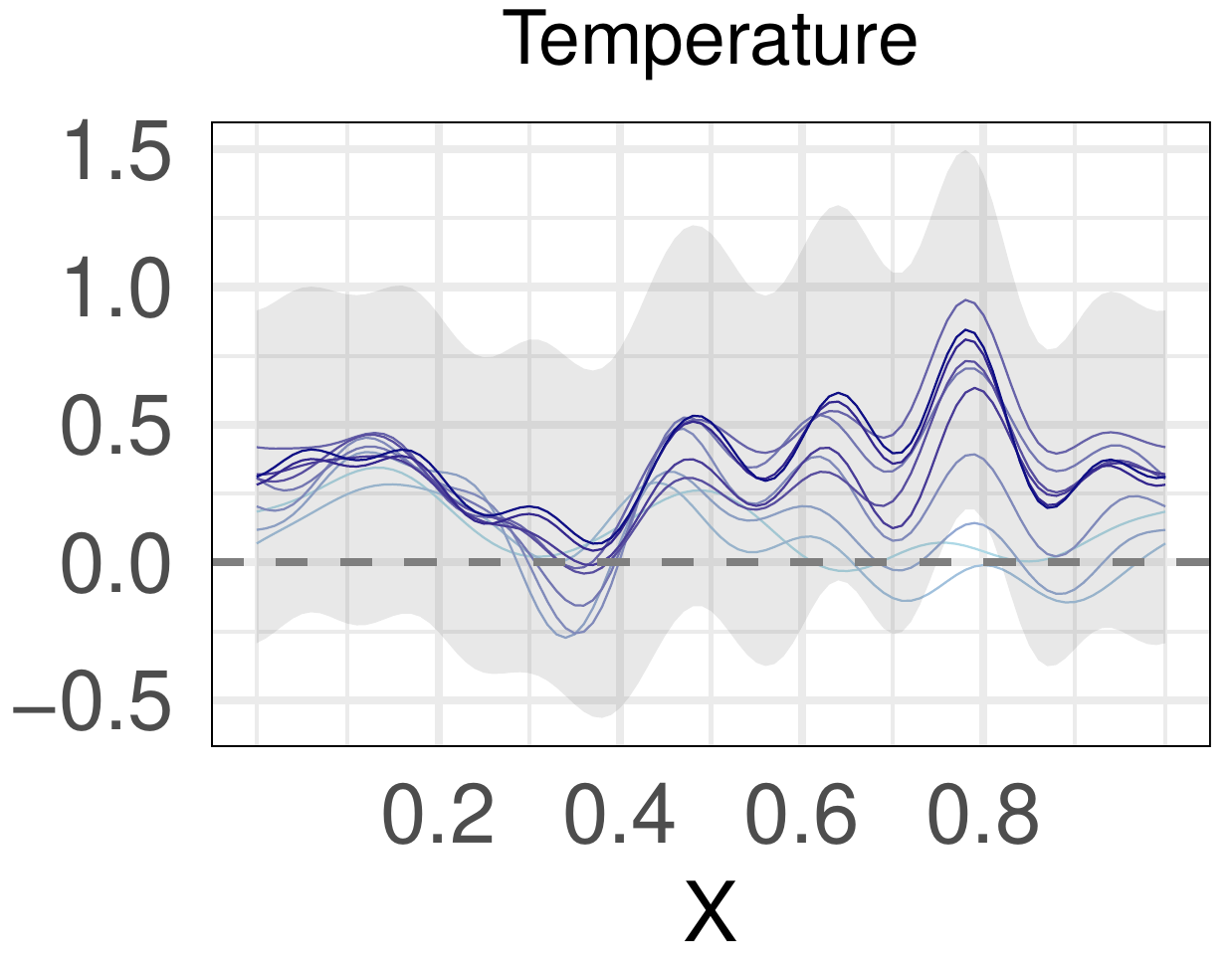}
\end{subfigure}\hfill
\begin{subfigure}{0.24\textwidth}
 \includegraphics[width=\textwidth]{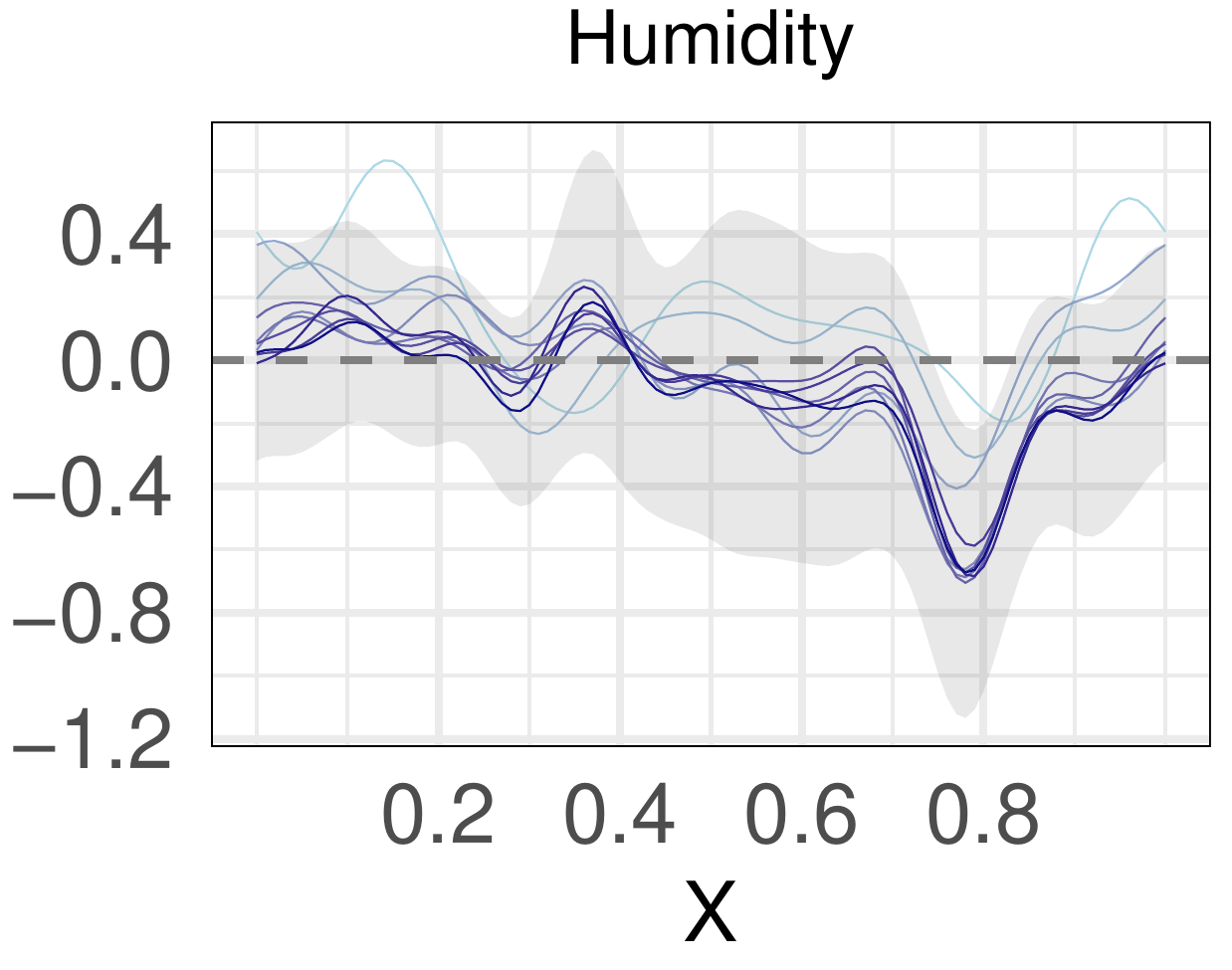}
\end{subfigure}\hfill
\begin{subfigure}{0.24\textwidth}
 \includegraphics[width=\textwidth]{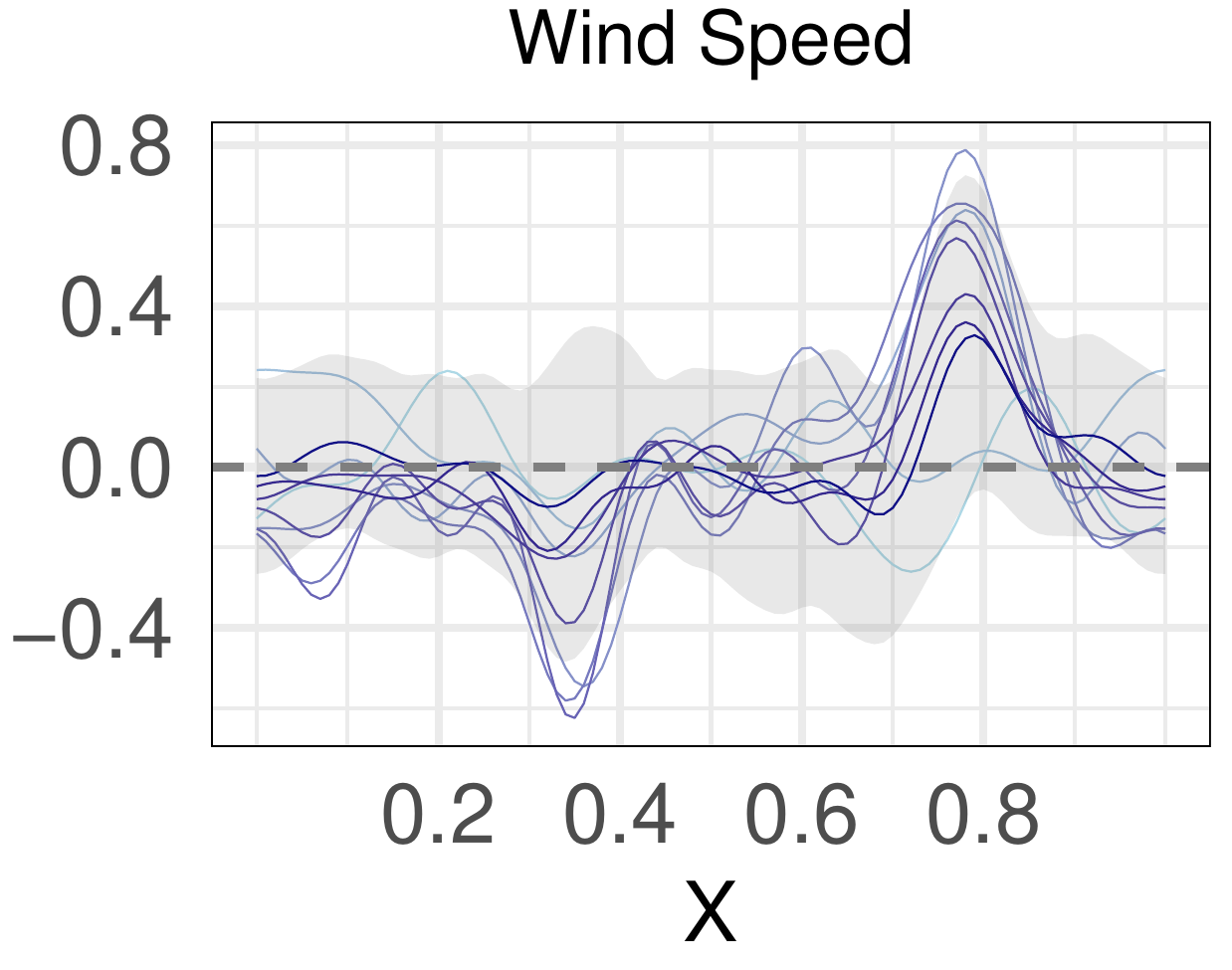}
\end{subfigure}

\smallskip
\begin{subfigure}{0.24\textwidth}
 \includegraphics[width=\textwidth]{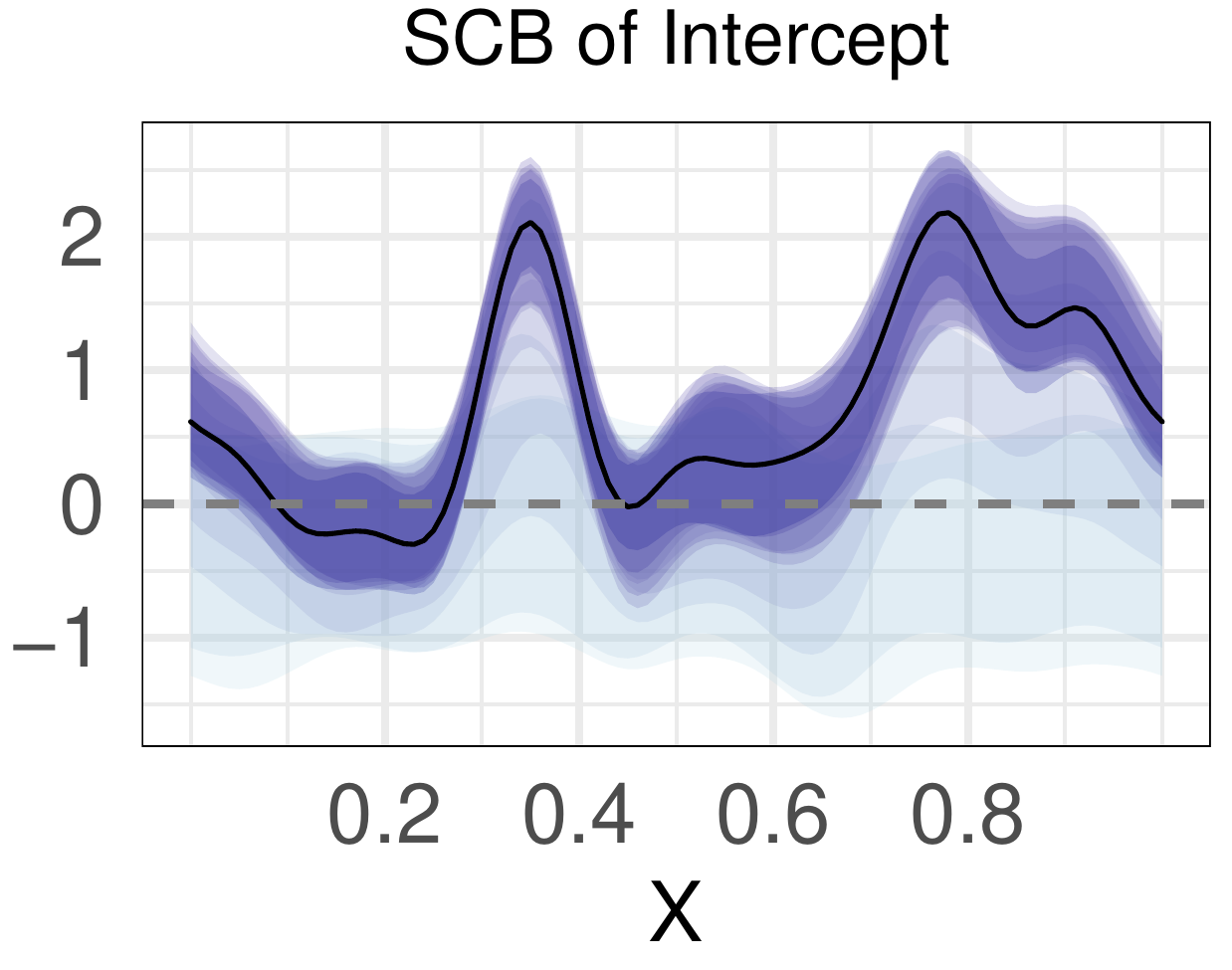}
\end{subfigure}\hfill
\begin{subfigure}{0.24\textwidth}
 \includegraphics[width=\textwidth]{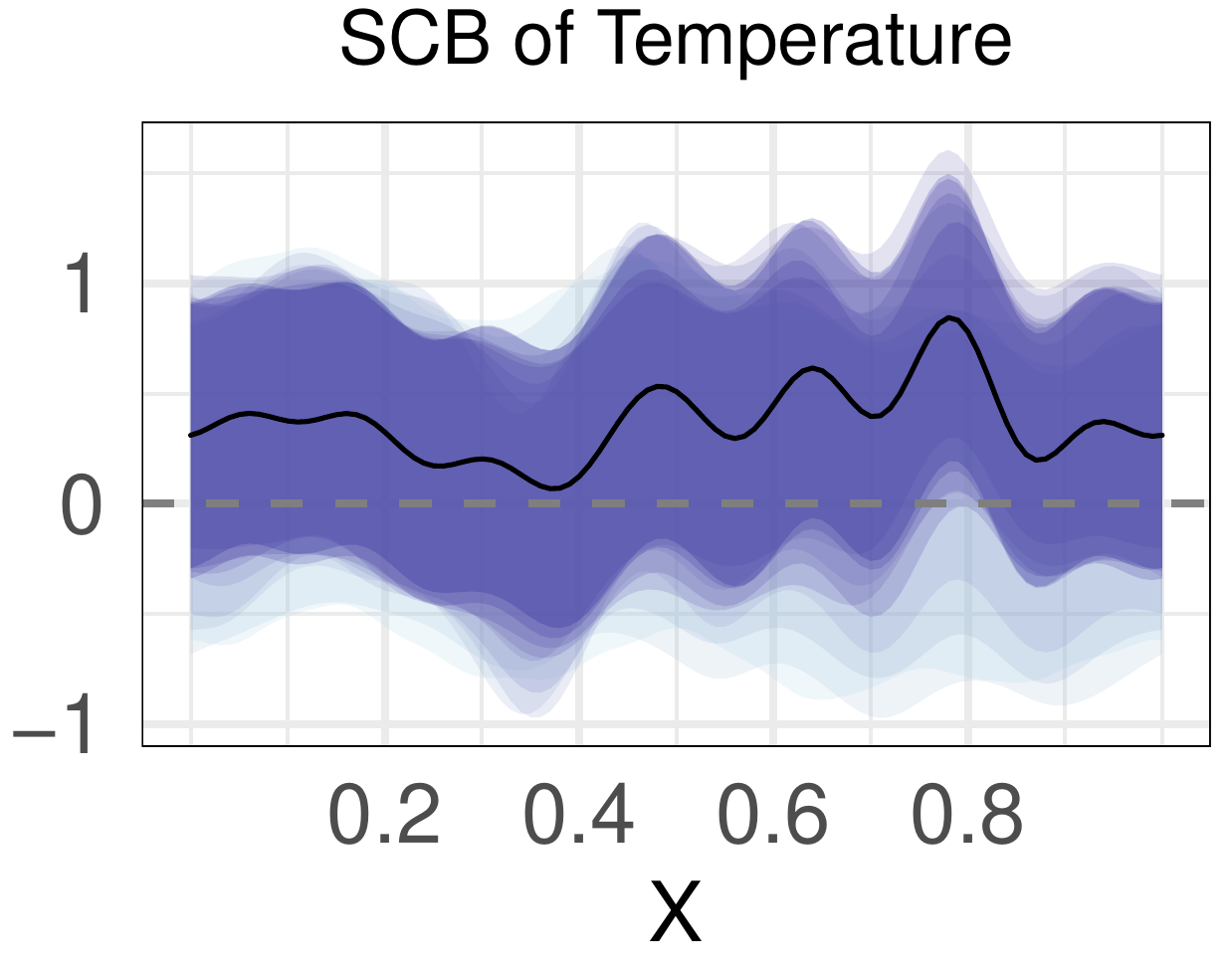}
\end{subfigure}\hfill
\begin{subfigure}{0.24\textwidth}
 \includegraphics[width=\textwidth]{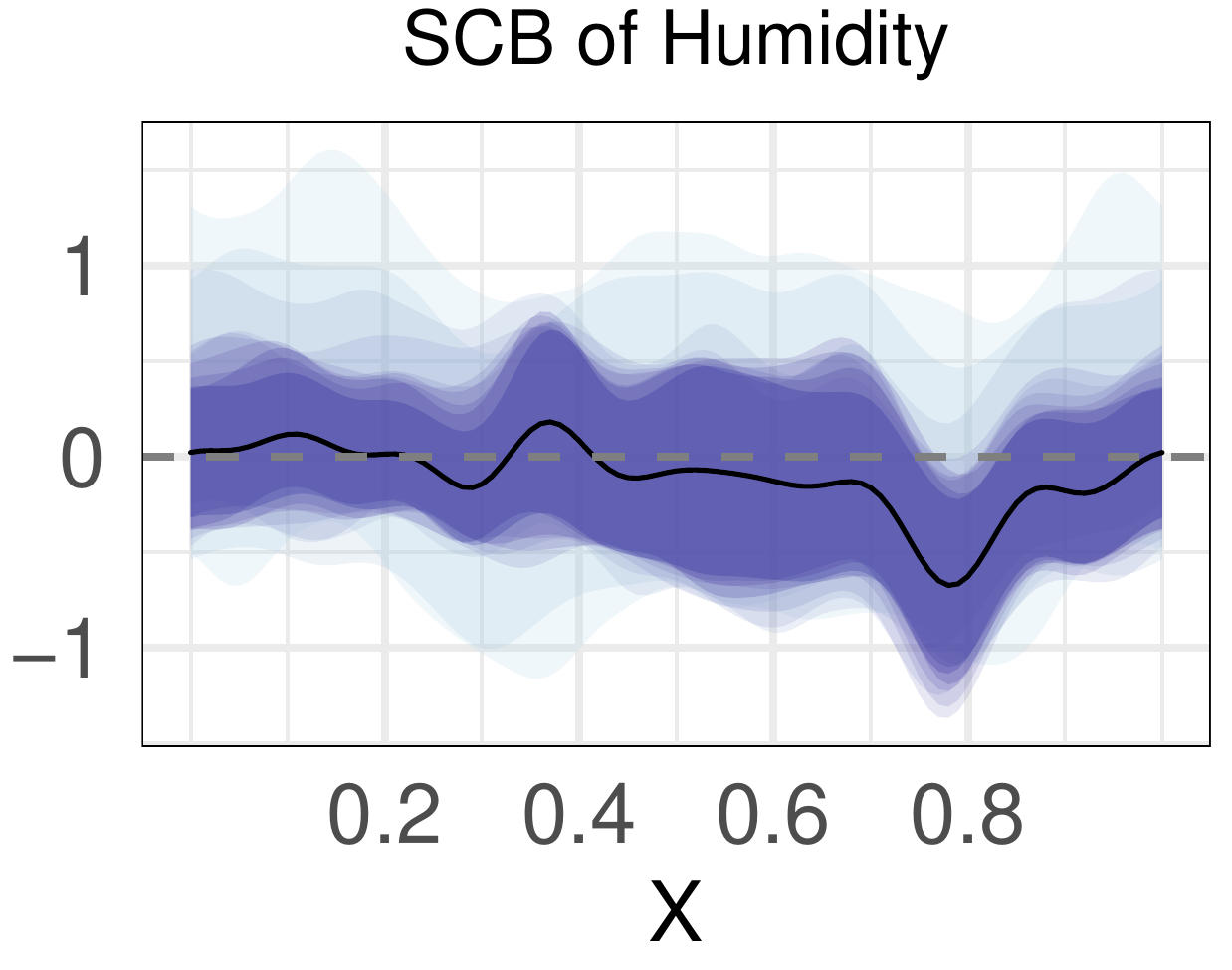}
\end{subfigure}\hfill
\begin{subfigure}{0.24\textwidth}
 \includegraphics[width=\textwidth]{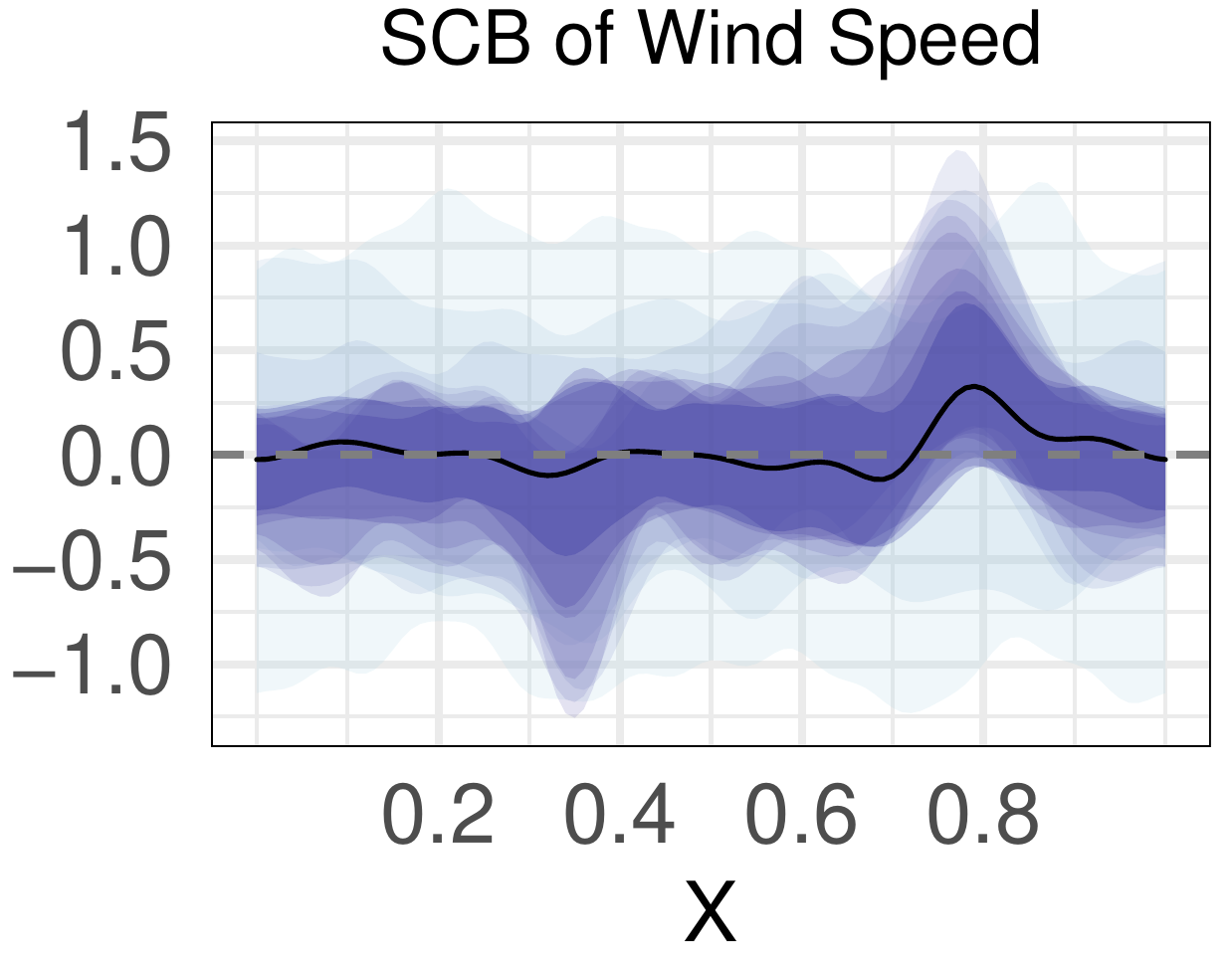}
\end{subfigure}

\smallskip
\begin{subfigure}{0.24\textwidth}
 \includegraphics[width=\textwidth]{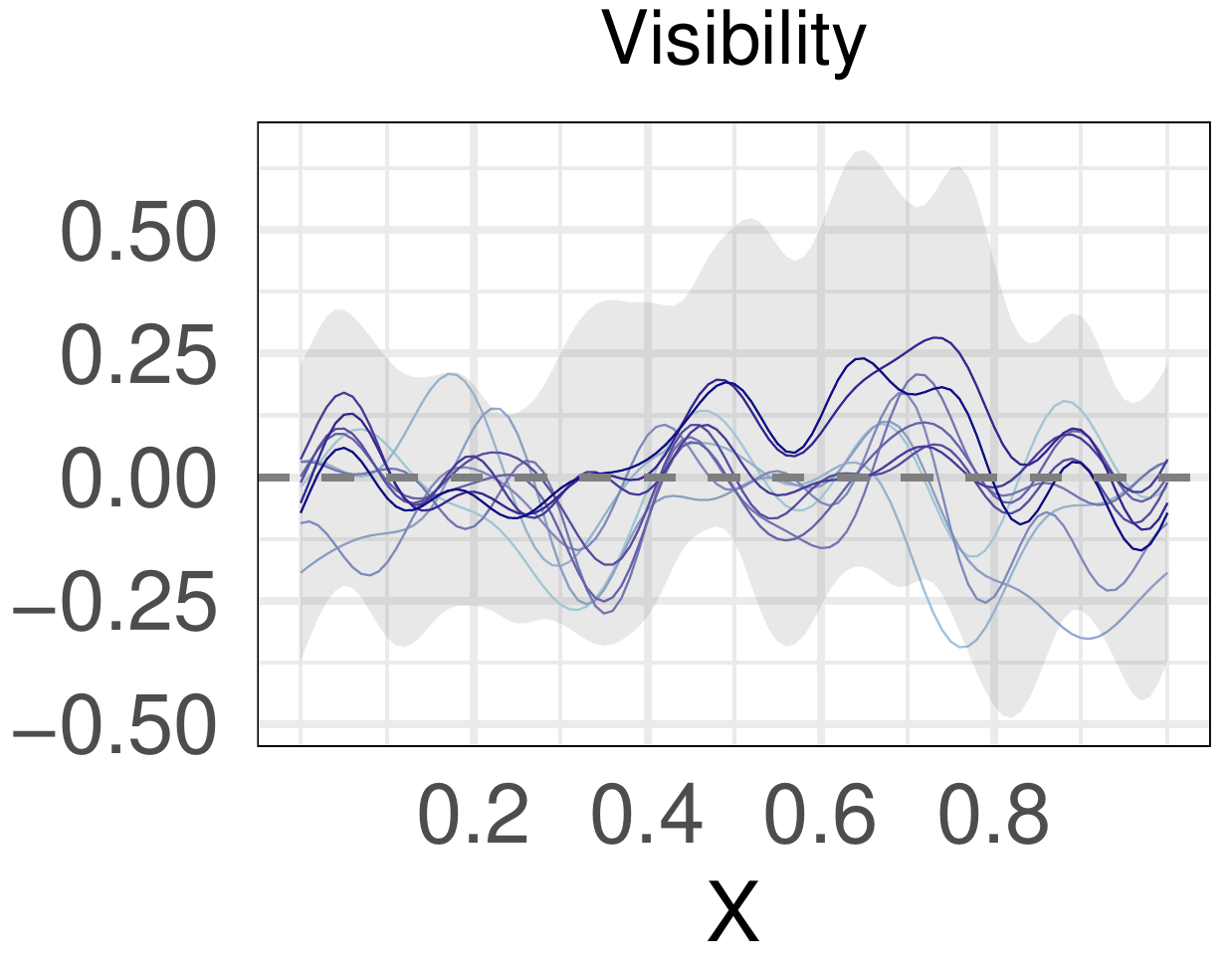}
\end{subfigure}
\begin{subfigure}{0.24\textwidth}
 \includegraphics[width=\textwidth]{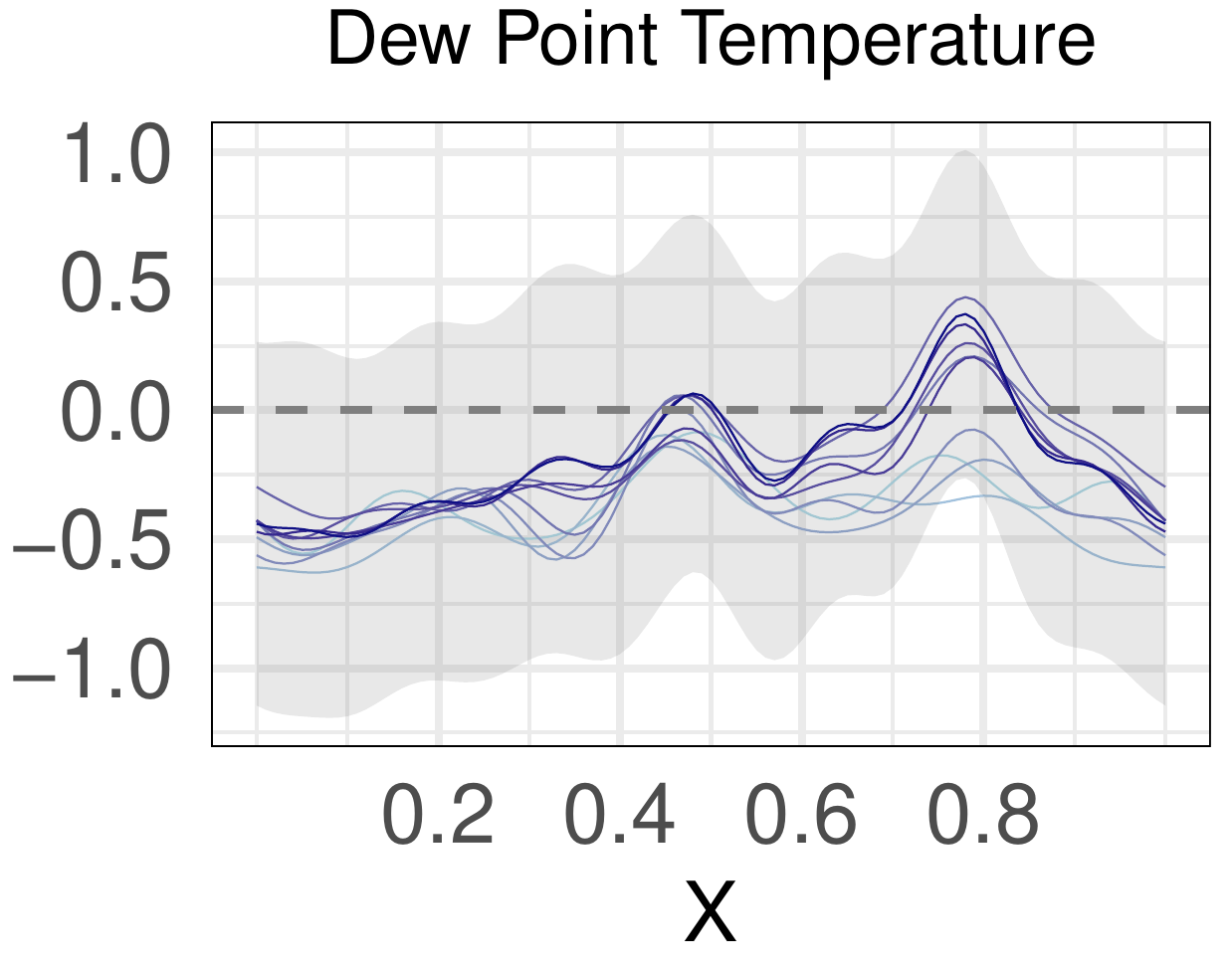}
\end{subfigure}
\begin{subfigure}{0.24\textwidth}
 \includegraphics[width=\textwidth]{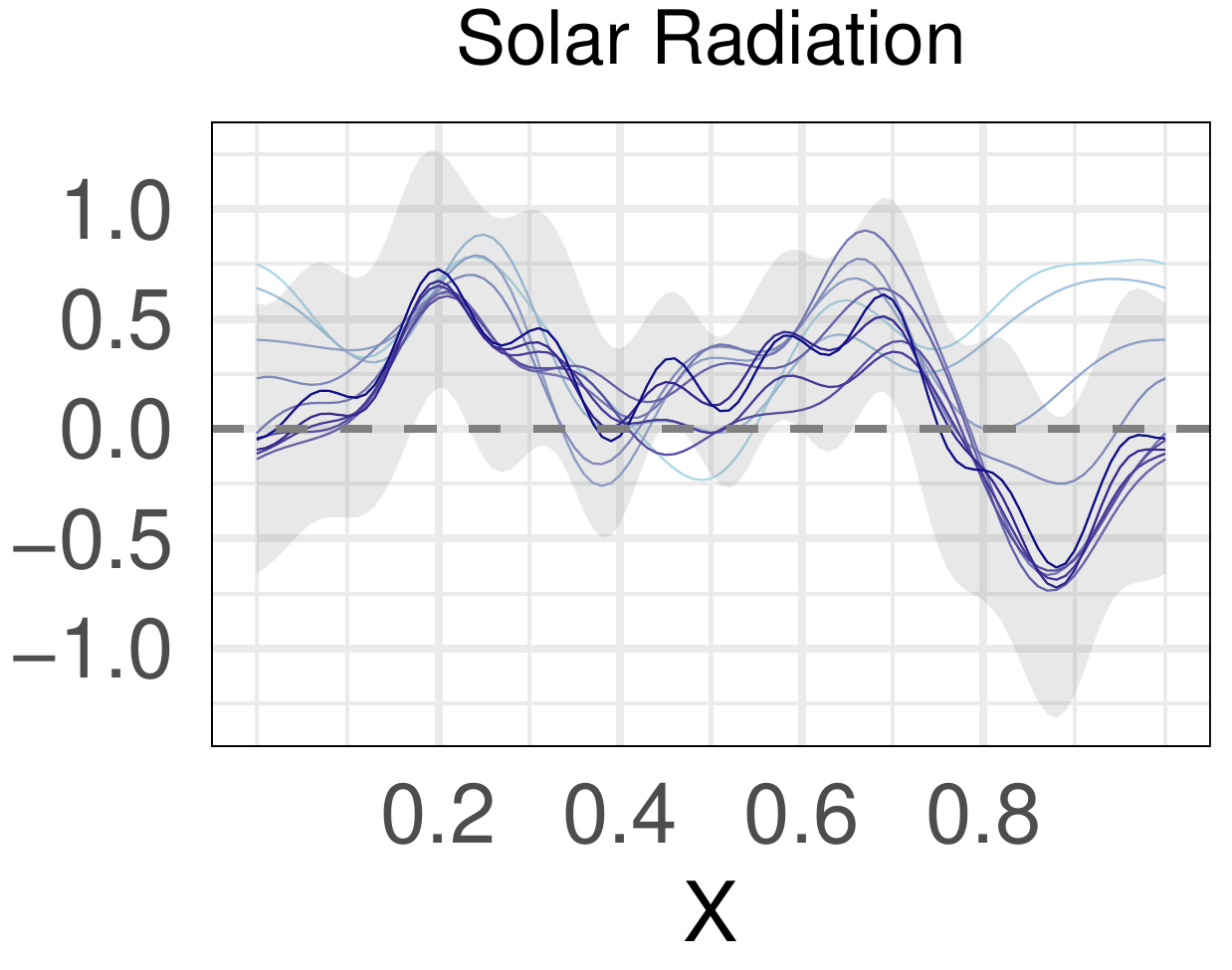}
\end{subfigure}

\smallskip
\begin{subfigure}{0.24\textwidth}
 \includegraphics[width=\textwidth]{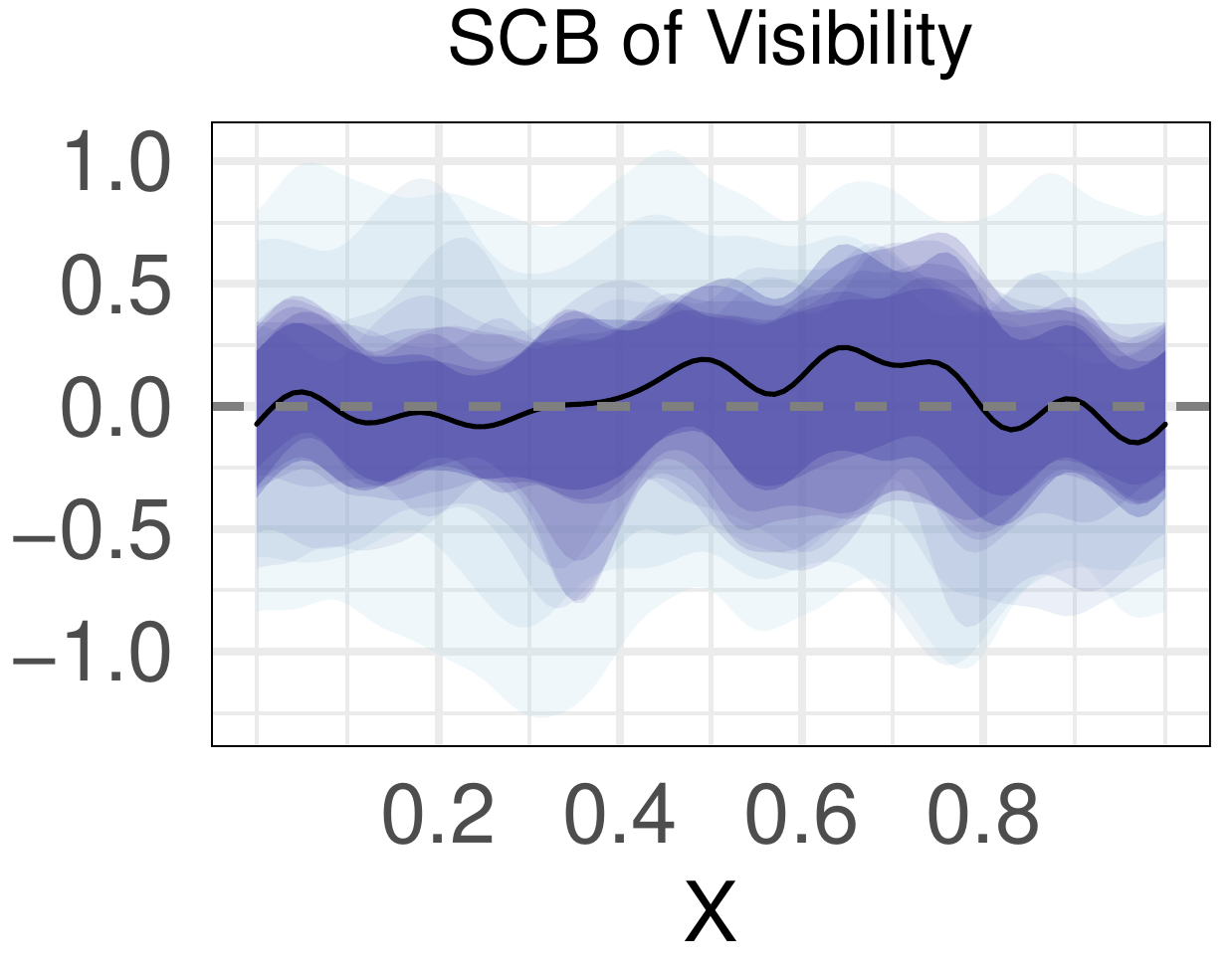}
\end{subfigure}
\begin{subfigure}{0.24\textwidth}
 \includegraphics[width=\textwidth]{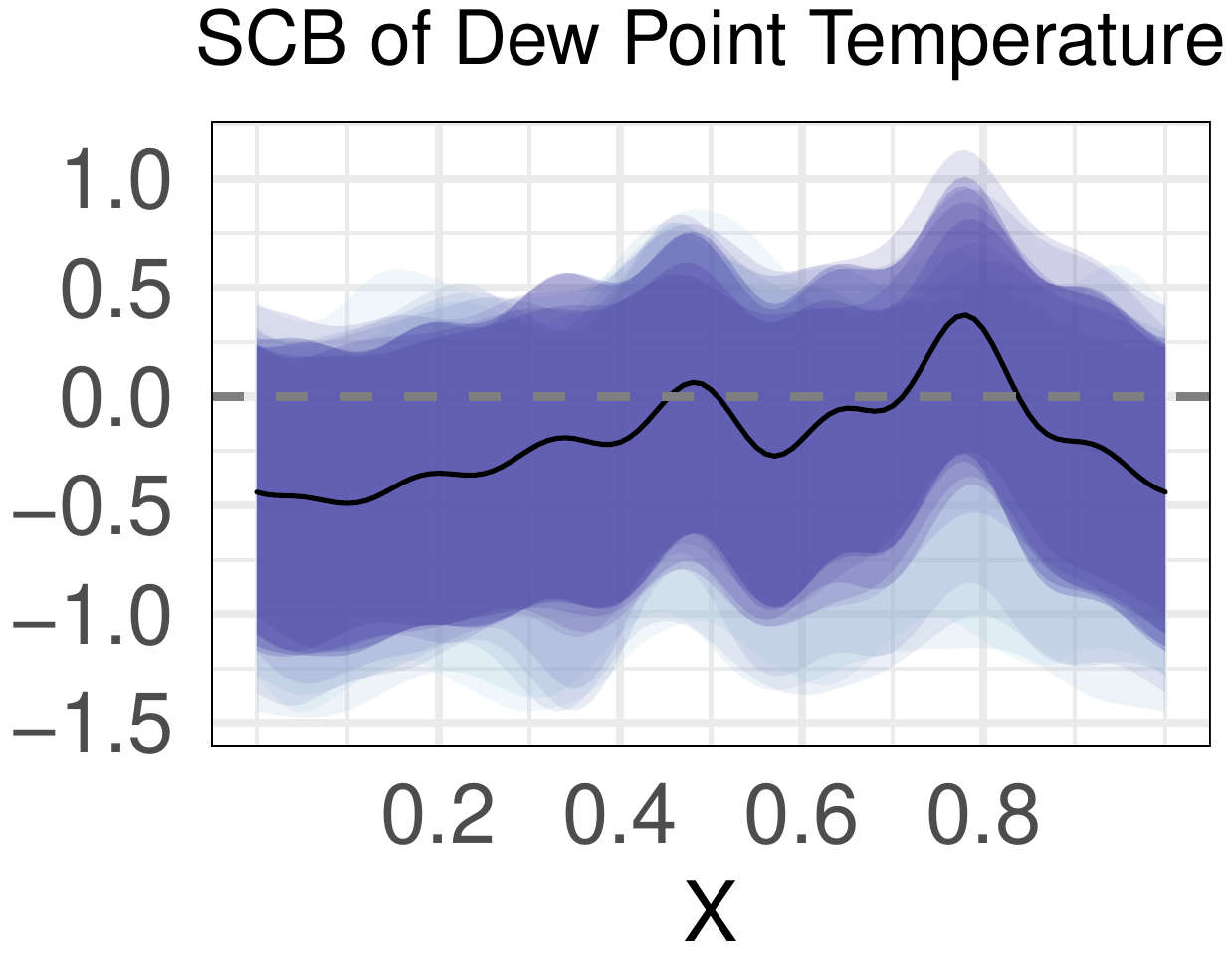}
\end{subfigure}
\begin{subfigure}{0.24\textwidth}
 \includegraphics[width=\textwidth]{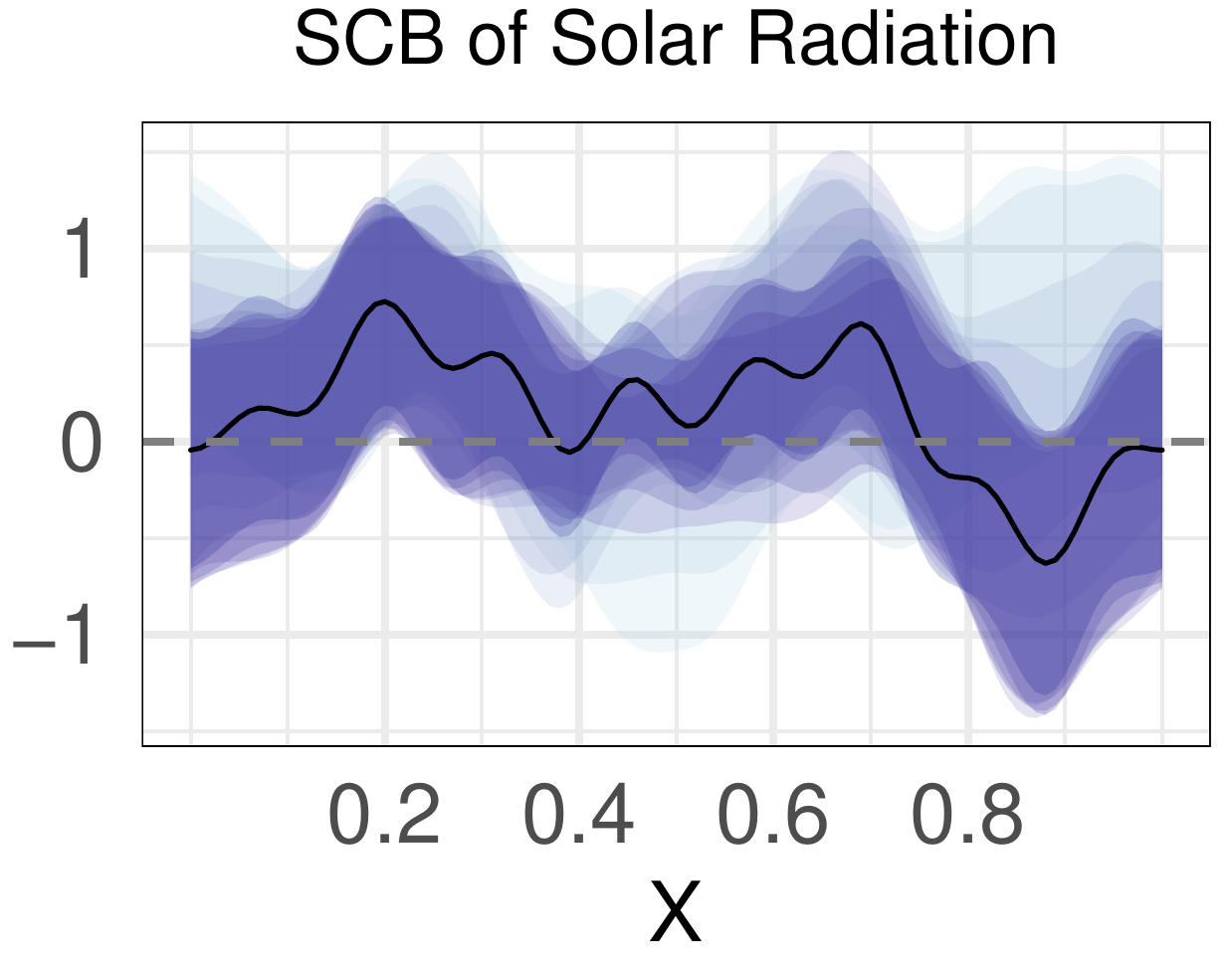}
\end{subfigure}

\medskip
\begin{subfigure}{\textwidth}
 \centering
 \includegraphics[width=0.75\textwidth]{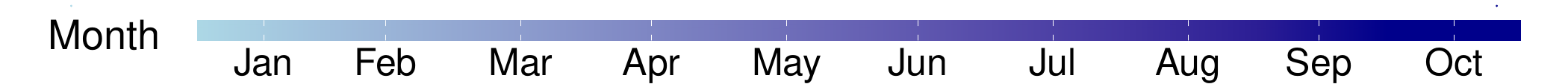}
\end{subfigure}
\caption{Online trajectories of the estimated curves and SCBs of On-PSsGD for the Seoul bike-sharing data at $\tau=0.9$. The gray shaded region represents the final SCB and the black solid line represents the final estimated curve. The colorbar indicates the month associated with each light-to-dark trajectory of the estimated curve/SCB.}
\label{fig:seoul_traj}
\end{figure}

Figure \ref{fig:seoul_traj} shows the estimated upper-tail coefficient functions and their nominal $95\%$ SCBs obtained by On-PSsGD on the ten month-end dates from January through October 2018. The intercept coefficient has a narrow morning peak near 08:00 and a wider evening peak from about 18:00 to 21:30, and both peak intervals become more pronounced as the sample accumulates. These peak intervals are very likely to reflect daily commuting-related demand, although the dataset does not record trip purpose. Among the weather factors, the effects of Temperature and Humidity are the clearest. Temperature generally has a positive effect on bike rentals, while Humidity is negatively correlated with high-demand rental volume; both effects are strongest near the evening peak, indicating that high demand is more sensitive to weather conditions in the evening. Therefore, warm and dry evenings are most conducive to high demand, possibly reflecting leisure cycling after work. Among the other weather factors, Visibility and Dew Point Temperature have positive effects during most daytime and evening periods, but these effects are weaker than those of Temperature and Humidity; Wind Speed shows no consistent directional effect; Solar Radiation is positive during the day and stronger in the late afternoon, then turns negative after nightfall and weakens toward midnight. The local peaks of Visibility, Dew Point Temperature, and Solar Radiation are concentrated during the daytime or early evening, corresponding to favorable cycling conditions. Results for the lower and median quantiles are provided in the supplementary material to compare coefficient patterns across demand levels.

\section{Discussion}\label{S7}

This paper develops an On-PSsGD approach for estimation and inference in varying-coefficient QR with streaming data. We establish a novel theoretical framework for online nonparametric QR covering minimax-optimal estimation and asymptotically valid pointwise and simultaneous inference. Simulations and the Seoul bike-sharing application show that the proposed method is competitive with offline benchmarks in statistical performance while incurring substantially lower computational cost.
%Building on this framework, we establish non-asymptotic bounds for the $L_2$ estimation error and cumulative regret, together with matching lower bounds that imply minimax optimality over Sobolev balls. We further derive a function-valued linearization that yields a functional Bahadur-type representation, establish pointwise asymptotic normality of the resulting bias-corrected error sequence, and obtain a uniform Gaussian approximation to the bias-corrected error process. These distributional results provide the foundation for valid online uncertainty quantification. The proposed multiplier bootstrap propagates randomly perturbed subgradients through the same projected recursion with the On-PSsGD estimator, so the pointwise and simultaneous inference procedures remain fully online and avoid the estimation of the unknown population covariance operator. We prove conditional consistency of the bootstrap approximations and, under the undersmoothing condition, asymptotic coverage of the resulting online PCIs and SCBs. 

Several limitations suggest future directions. First, online learning for high-dimensional nonparametric or semiparametric QR remains open. Although \cite{xie2025statistical} studied variable selection and debiased online inference for high-dimensional linear QR with streaming data, the nonparametric or semiparametric setting is more challenging because the selection target changes from finite-dimensional coefficients to infinite-dimensional functions. The main challenge is therefore to combine variable selection and debiasing in an efficient one-pass online procedure so that selected functional effects admit asymptotically valid confidence regions. Second, the asymptotic theory assumes independent observations. Under serial dependence or nonstationarity, the stochastic subgradient need not be conditionally unbiased, and independent multipliers do not preserve the data dependence structure. Hence the proposed online procedure does not directly extend to these settings, and extending the method to them is an interesting and practically important direction.

\subsection*{Supplementary Material}

The supplementary material contains all technical proofs and additional numerical results.

\bibliographystyle{apalike}
\bibliography{ref}

@article{koenker1978regression,
  title={Regression quantiles},
  author={Koenker, Roger and Bassett, Jr., Gilbert},
  journal={Econometrica},
  volume={46},
  number={1},
  pages={33--50},
  year={1978}
}

@book{koenker2005quantile,
    author = {Koenker, Roger},
    title = {Quantile Regression},
    publisher = {Cambridge University Press},
    year = {2005}
}

@article{robbins1951stochastic,
  title={A stochastic approximation method},
  author={Robbins, Herbert and Monro, Sutton},
  journal={The Annals of Mathematical Statistics},
  volume={22},
  number={3},
  pages={400--407},
  year={1951}
}

@article{volgushev2019distributed,
  title={Distributed inference for quantile regression processes},
  author={Volgushev, Stanislav and Chao, Shih-Kang and Cheng, Guang},
  journal={The Annals of Statistics},
  volume={47},
  number={3},
  pages={1634--1662},
  year={2019}
}

@book{HQR2017,
    editor = {Koenker, Roger and Chernozhukov, Victor and He, Xuming and Peng, Limin},
    title = {Handbook of Quantile Regression},
    publisher = {CRC Press, New York},
    year = {2017}
}

@article{chen2019quantile,
  title={Quantile regression under memory constraint},
  author={Chen, Xi and Liu, Weidong and Zhang, Yichen},
  journal={The Annals of Statistics},
  volume={47},
  number={6},
  pages={3244--3273},
  year={2019}
}

@article{fernandes2021smoothing,
  title={Smoothing quantile regressions},
  author={Fernandes, Marcelo and Guerre, Emmanuel and Horta, Eduardo},
  journal={Journal of Business \& Economic Statistics},
  volume={39},
  number={1},
  pages={338--357},
  year={2021}
}

@article{horowitz1998bootstrap,
  title={Bootstrap methods for median regression models},
  author={Horowitz, Joel L},
  journal={Econometrica},
  volume={66},
  number={6},
  pages={1327--1351},
  year={1998}
}

@article{he2023smoothed,
  title={Smoothed quantile regression with large-scale inference},
  author={He, Xuming and Pan, Xiaoou and Tan, Kean Ming and Zhou, Wen-Xin},
  journal={Journal of Econometrics},
  volume={232},
  number={2},
  pages={367--388},
  year={2023}
}

@article{wang2022renewable,
  title={Renewable quantile regression for streaming datasets},
  author={Wang, Kangning and Wang, Hongwei and Li, Shaomin},
  journal={Knowledge-Based Systems},
  volume={235},
  pages={107675},
  year={2022}
}

@article{wang2025real,
  title={Real-time inference for smoothing quantile regression on streaming datasets with heterogeneity detection},
  author={Wang, Yidan and Zhang, Lingyun and Gai, Yujie},
  journal={Statistics and Computing},
  volume={35},
  number={2},
  pages={37},
  year={2025}
}

@article{jiang2022renewable,
  title={Renewable quantile regression for streaming data sets},
  author={Jiang, Rong and Yu, Keming},
  journal={Neurocomputing},
  volume={508},
  pages={208--224},
  year={2022}
}

@article{xie2025statistical,
  title={Statistical inference for smoothed quantile regression with streaming data},
  author={Xie, Jinhan and Yan, Xiaodong and Jiang, Bei and Kong, Linglong},
  journal={Journal of Econometrics},
  volume={249},
  pages={105924},
  year={2025}
}

@article{fan2025sequential,
  title={Sequential quantile regression for stream data by least squares},
  author={Fan, Ye and Lin, Nan},
  journal={Journal of Econometrics},
  volume={249},
  pages={105791},
  year={2025}
}

@article{shen2025online,
  title={Online quantile regression},
  author={Shen, Yinan and Xia, Dong and Zhou, Wen-Xin},
  journal={Journal of Machine Learning Research},
  volume={26},
  number={231},
  pages={1--55},
  year={2025}
}

@article{sun2023online,
  title={Online renewable smooth quantile regression},
  author={Sun, Xiaofei and Wang, Hongwei and Cai, Chao and Yao, Mei and Wang, Kangning},
  journal={Computational Statistics \& Data Analysis},
  volume={185},
  pages={107781},
  year={2023}
}

@article{dieuleveut2016nonparametric,
  title={Nonparametric stochastic approximation with large step-sizes},
  author={Dieuleveut, Aymeric and Bach, Francis},
  journal={The Annals of Statistics},
  volume={44},
  number={4},
  pages={1363--1399},
  year={2016}
}

@misc{chen2026online,
  title={Online simultaneous inference for quantiles via smoothed stochastic gradient descent},
  author={Chen, Likai and Keilbar, Georg and Wu, Wei Biao},
  year={2026},
  howpublished = {arXiv: 2505.13299}
}

@article{liu2026scalable,
  title={{Scalable inference for nonparametric stochastic approximation in reproducing kernel Hilbert Spaces}},
  author={Liu, Meimei and Shang, Zuofeng and Yang, Yun},
  journal={The Annals of Statistics},
  volume={54},
  number={2},
  pages={771--795},
  year={2026},
  doi={10.1214/25-AOS2587}
}

@article{duchi2011adaptive,
  title={Adaptive subgradient methods for online learning and stochastic optimization},
  author={Duchi, John and Hazan, Elad and Singer, Yoram},
  journal={Journal of Machine Learning Research},
  volume={12},
  pages={2121--2159},
  year={2011}
}

@article{fang2018online,
  title={Online bootstrap confidence intervals for the stochastic gradient descent estimator},
  author={Fang, Yixin and Xu, Jinfeng and Yang, Lei},
  journal={Journal of Machine Learning Research},
  volume={19},
  number={78},
  pages={1--21},
  year={2018}
}

@article{chen2024renewable,
  title={Renewable quantile regression with heterogeneous streaming datasets},
  author={Chen, Xuerong and Yuan, Senlin},
  journal={Journal of Computational and Graphical Statistics},
  volume={33},
  number={4},
  pages={1185--1201},
  year={2024}
}

@article{xie2026scalable,
  title={Scalable inference in functional linear regression with streaming data},
  author={Xie, Jinhan and Shi, Enze and Sang, Peijun and Shang, Zuofeng and Jiang, Bei and Kong, Linglong},
  journal={The Annals of Statistics},
  volume={54},
  number={1},
  pages={120--145},
  year={2026}
}

@misc{zhan2026online,
  title={Online Quantile Regression for Nonparametric Additive Models},
  author={Zhan, Haoran},
  year={2026},
  howpublished = {arXiv: 2604.08969}
}

@article{savage1951theory,
  title={The Theory of Statistical Decision},
  author={Savage, Leonard J.},
  journal={Journal of the American Statistical Association},
  volume={46},
  number={253},
  pages={55--67},
  year={1951},
  doi={10.1080/01621459.1951.10500768}
}

@article{geyer1994asymptotics,
  title={{On the asymptotics of constrained M-estimation}},
  author={Geyer, Charles J.},
  journal={The Annals of Statistics},
  volume={22},
  number={4},
  pages={1993--2010},
  year={1994},
  doi={10.1214/aos/1176325768}
}

@article{belloni2019conditional,
  author  = {Belloni, Alexandre and Chernozhukov, Victor and Chetverikov, Denis and Fern{\'a}ndez-Val, Iv{\'a}n},
  title   = {Conditional Quantile Processes Based on Series or Many Regressors},
  journal = {Journal of Econometrics},
  year    = {2019},
  volume  = {213},
  number  = {1},
  pages   = {4--29},
  doi     = {10.1016/j.jeconom.2019.04.003}
}

@article{cattaneo2026uniform,
  author  = {Cattaneo, Matias D. and Feng, Yingjie and Shigida, Boris},
  title   = {{Uniform estimation and inference for nonparametric partitioning-based M-estimators}},
  journal = {The Annals of Statistics},
  year    = {2026},
  volume  = {54},
  number  = {4},
  pages   = {1740--1767},
  doi     = {10.1214/26-AOS2623}
}

@article{li2007kernel,
  author  = {Li, Youjuan and Liu, Yufeng and Zhu, Ji},
  title   = {{Quantile regression in reproducing kernel Hilbert spaces}},
  journal = {Journal of the American Statistical Association},
  year    = {2007},
  volume  = {102},
  number  = {477},
  pages   = {255--268}
}

@article{kim2007varying,
  author  = {Kim, Mi-Ok},
  title   = {Quantile Regression with Varying Coefficients},
  journal = {The Annals of Statistics},
  year    = {2007},
  volume  = {35},
  number  = {1},
  pages   = {92--108}
}

@article{pan2022distributed,
  author  = {Pan, Rui and Ren, Tunan and Guo, Baishan and Li, Feng and Li, Guodong and Wang, Hansheng},
  title   = {A Note on Distributed Quantile Regression by Pilot Sampling and One-Step Updating},
  journal = {Journal of Business \& Economic Statistics},
  year    = {2022},
  volume  = {40},
  number  = {4},
  pages   = {1691--1700}
}

@article{zhang2022sieve,
  title={{A sieve stochastic gradient descent estimator for online nonparametric regression in Sobolev ellipsoids}},
  author={Zhang, Tianyu and Simon, Noah},
  journal={The Annals of Statistics},
  volume={50},
  number={5},
  pages={2848--2871},
  year={2022}
}

\end{document}